\documentclass[journal,twoside,web]{ieeecolor}
\usepackage{generic}
\usepackage{cite}
\usepackage{amsmath,amssymb,mathrsfs,mathtools}
\usepackage{algorithmic}
\usepackage{graphicx}
\usepackage{subfigure}
\usepackage{algorithm,algorithmic}
\usepackage{textcomp}
\usepackage{xcolor}
\usepackage{hyperref}
\hypersetup{hidelinks=true}

\usepackage{booktabs}

\allowdisplaybreaks[4]

\def\BibTeX{{\rm B\kern-.05em{\sc i\kern-.025em b}\kern-.08em
    T\kern-.1667em\lower.7ex\hbox{E}\kern-.125emX}}
\newtheorem{asmp}{\bf\emph{Assumption}}
\newtheorem{lem}{\bf\emph{Lemma}}
\newtheorem{prop}{\bf\emph{Proposition}}
\newtheorem{thm}{\bf\emph{Theorem}}
\newtheorem{exmp}{\bf\emph{Example}}
\newtheorem{rmk}{\bf\emph{Remark}}
\newtheorem{defn}{\bf\emph{Definition}}

\newcommand{\RR}{\mathbb{R}}

\newcommand{\II}{\mathbb{I}}

\newcommand{\PP}{\mathbb{P}}
\newcommand{\NN}{\mathbb{N}}

\newcommand{\eps}{\varepsilon}

\newcommand{\mtcb}{\mathcal{B}}

\newcommand{\mtcd}{\mathcal{D}}
\newcommand{\mtce}{\mathcal{E}}

\newcommand{\mtcg}{\mathcal{G}}

\newcommand{\mtci}{\mathcal{I}}
\newcommand{\mtcj}{\mathcal{J}}
\newcommand{\mtck}{\mathcal{K}}

\newcommand{\mtcm}{\mathcal{M}}
\newcommand{\mtcn}{\mathcal{N}}

\newcommand{\mtcs}{\mathcal{S}}

\newcommand{\mtcv}{\mathcal{V}}

\newcommand{\mtcx}{\mathcal{X}}
\newcommand{\mtcy}{\mathcal{Y}}

\newcommand{\mtsx}{\mathscr{X}}
\newcommand{\mtsy}{\mathscr{Y}}

\newcommand{\Let}{\coloneqq}
\newcommand{\teL}{\eqqcolon}
\newcommand{\sgn}{\textup{sgn}}

\newcommand{\bfb}{\mathbf{b}}

\newcommand{\bfg}{\mathbf{g}}
\newcommand{\bfh}{\mathbf{h}}

\newcommand{\bfl}{\mathbf{1}}
\newcommand{\bfo}{\mathbf{0}}
\newcommand{\bfv}{\mathbf{v}}
\newcommand{\bfx}{\mathbf{x}}
\newcommand{\bfS}{\mathbf{S}}

\newcommand{\tx}{\textup}
\newcommand{\tp}{\top}

\newcommand{\codim}{\operatorname{codim}}
\newcommand{\diag}{\operatorname{diag}}
\newcommand{\range}{\operatorname{range}}

\newcommand{\BN}{\mtcb^{(N)}} 
\newcommand{\GW}{W} 
\newcommand{\TW}{T_{\GW}}
\newcommand{\TtW}{\tilde{T}_{\GW}}
\newcommand{\Tint}{T_{\tx{int}}}

\newcommand{\PCspace}{\tx{PC}(\mtci)}

\newcommand{\phis}{\varphi^{*}}

\newcommand{\barAN}{\bar{A}^{(N)}} 
\newcommand{\barA}{\bar{A}} 
\newcommand{\hatphi}{\hat{\varphi}}
\newcommand{\hatAN}{\hat{A}^{(N)}} 
\newcommand{\hatA}{\hat{A}} 
\newcommand{\hatWN}{\hat{W}^{(N)}} 
\newcommand{\hatTWN}{\hat{T}_{\GW}^{(N)}} 

\begin{document}
\title{Nonlinear Opinion Dynamics over Graphons}
\author{Yu Xing, Anastasia Bizyaeva, Michael T. Schaub, and Karl H. Johansson, \IEEEmembership{Fellow, IEEE}
\thanks{This work was supported by the Alexander von Humboldt Foundation, the Knut and Alice Wallenberg Foundation (Wallenberg Scholar grant), the Swedish Research Council (Distinguished Professor grant 2017-01078), and the Swedish Foundation for Strategic Research (SUCCESS FUS21-0026). Corresponding author: Anastasia Bizyaeva.}
\thanks{Yu Xing is with the Faculty of Computer Science, RWTH Aachen University, Aachen D-52074, Germany (e-mail: yu.xing@rwth-aachen.de).}
\thanks{Anastasia Bizyaeva is with the Sibley School of Mechanical and Aerospace Engineering, Cornell University, Ithaca, NY 14853, USA (e-mail: anastasiab@cornell.edu).}
\thanks{Michael T. Schaub is with the Faculty of Computer Science and the Department of Biology, RWTH Aachen University, Aachen D-52074, Germany (e-mail: schaub@cs.rwth-aachen.de).}
\thanks{Karl H. Johansson is with the Division of Decision and Control Systems, School of Electrical Engineering and Computer Science, KTH Royal Institute of Technology, and also with the Digital Futures, Stockholm SE-10044, Sweden (e-mail:  kallej@kth.se).}
}

\maketitle

\begin{abstract}
    Opinion dynamics models are crucial for describing complex social phenomena such as echo chambers and opinion cascades, where new equilibria can emerge through bifurcation as system parameters change. 
    The dynamics of large networks have recently been studied through graphon-based limits, but existing methods provide limited pointwise information about equilibria.
    This paper develops bifurcation results for opinion dynamics over graphons, leading to new insights into how collective behavior evolves.
    We quantify the pointwise behavior of equilibria and derive node-level approximation guarantees for large graphs.
    A recently proposed class of nonlinear opinion dynamics is investigated, where agents update opinions according to a saturation-type interaction rule weighted by an attention parameter.
    We characterize a pitchfork bifurcation and its unfolding within the continuum dynamics, and show that the emerging equilibria depend on the graphon's eigenvector centrality function and have a constant sign.
    We further prove that the bifurcation behavior of finite-dimensional systems on graphs sampled from the graphon can be approximated by that of the continuum dynamics.
\end{abstract}


\section{Introduction}
\label{sec:introduction}
\IEEEPARstart{O}{pinion} dynamics describe how individuals form and change their opinions through social interactions over time~\cite{proskurnikov2017tutorial,starnini2026opinion}.
Models for such social processes are central to understanding the emergence of collective behavior such as consensus formation and polarization~\cite{proskurnikov2017tutorial}, and to informing the design of decision-making strategies~\cite{zha2020opinion}.
As a result, the study of opinion dynamics has attracted extensive research interest over the last decades across multiple disciplines such as physics and applied mathematics~\cite{starnini2026opinion,proskurnikov2017tutorial}.

The increasing availability of online social platforms has enabled the study of social behavior at a previously unattainable scale~\cite{effrosynidis2022climate,garimella2018political}, but has also raised new theoretical questions.
Phenomena, such as echo chambers and opinion cascades, cannot be fully explained by classical linear averaging models, because they often arise from nonlinear interactions and transitions between qualitatively different opinion patterns~\cite{baumann2020modeling,bizyaeva2022nonlinear,cinelli2021echo,bizyaeva2025multi}.
To understand how such collective dynamical behavior depends on system parameters, recent work has therefore focused on nonlinear models~\cite{baumann2020modeling,fontan2017multiequilibria,macy2019opinion}.
These models exhibit bifurcation phenomena, in which small changes in parameters can trigger the emergence of new collective behaviors.
Bifurcations can be analyzed rigorously through bifurcation theory~\cite{golubitsky1985singularities}.
Yet, large networks exhibit noisy and heterogeneous structures, making it difficult to isolate precise mechanisms that drive transitions between opinion patterns.

A common way to account for inherently noisy and heterogeneous networks is random graph models~\cite{van2017random}.
Many real-world networks can be approximated by simple generative rules, such as the stochastic block model (SBM)~\cite{holland1983stochastic} and scale-free models~\cite{barabasi1999emergence}.
Graphons provide a unified continuum description of a large class of these models, arising as the limiting object of convergent sequences of graphs~\cite{lovasz2006limits,borgs2008convergent}.
Their growing appeal lies in the fact that they can reduce the combinatorial complexity of large discrete graphs while preserving the structural information needed for analysis and optimization~\cite{lovasz2012large,kohler2025exploiting}.

This perspective has also been extended to dynamical systems through mean-field and graphon-based limits~\cite{medvedev2014nonlineara}, and it has recently been applied to opinion dynamics~\cite{bonnet2022consensus,prisant2025asymptotic,nagpal2024synchronization}.
Nevertheless, existing results do not yet provide the analytical tools needed for bifurcation analysis over graphons.
Specifically, \emph{node-level} approximation guarantees for large graphs sampled from a graphon are still missing.
Addressing these gaps would yield a sharper understanding of how network structure shapes complex behaviors~\cite{xing2024concentration} and would inform the design of control and intervention strategies for large-scale social systems~\cite{kohler2025exploiting,caines2021graphon}.
This paper develops a graphon-based framework for nonlinear opinion dynamics that aims to make these problems tractable.

\subsection{Related Work}\label{subsec:related_work}
In this subsection, we review related work on opinion dynamics and graphons.
\subsubsection*{Opinion dynamics}
Opinion dynamics studies the evolution of opinions over time as a result of interactions among individuals within a social network. 
Opinions in this context are meant to reflect individuals' attitudes concerning, e.g., topics, events, or people, and are typically modeled by scalar or vector quantities~\cite{proskurnikov2017tutorial}. 
Opinion dynamics can involve either discrete or continuous states~\cite{starnini2026opinion}, and can have linear or nonlinear update rules. 
This paper focuses on the continuous-state setting. 
The DeGroot model~\cite{degroot1974reaching} assumes that agents update their opinions based on the average of their neighbors, which can lead to group consensus.
The Friedkin--Johnsen model~\cite{friedkin1990social} generalizes this mechanism and can produce long-term disagreement, as agents remain affected by their initial opinions.
Other types of models include bounded confidence models~\cite{hegselmann2002opinion} and dynamics with antagonistic interactions~\cite{shi2019dynamics}.
In contrast, a number of nonlinear models incorporate a saturation-based update mechanism~\cite{gray2018multiagent,fontan2017multiequilibria,bizyaeva2022nonlinear,baumann2020modeling}, which is also observed in biological systems~\cite{eldar2013effects,bogacz2007extending}.
These models can capture parametrized transitions from consensus to disagreement even in the absence of external inputs, and are used for explaining political polarization~\cite{leonard2021nonlinear},  echo chambers on social media~\cite{baumann2020modeling}, and multiparty parliament negotiations \cite{fontan2021signed}.

\subsubsection*{Graphons and dynamics over graphons}
Graphons have been introduced as limits for dense graph sequences to study large graphs~\cite{lovasz2006limits,borgs2008convergent}.
They can be viewed as weighted graphs defined on a continuum of nodes.
The theory has been generalized to sparse regimes, motivated by connections to random graphs and applications in statistical physics and network science~\cite{borgs2017convergent,borgs2019theory}.
Various concepts have been extended to the graphon setting, such as the Cheeger constant~\cite{khetan2024cheeger} and Hamiltonian decomposition~\cite{belabbas2023geometric}.
Connections between graphons and associated random graphs have also been established for centrality measures~\cite{avella2018centrality} and the Laplacian spectrum~\cite{vizuete2021laplacian}.

Taking continuum limits of large dynamical systems is a common approach to study pattern formation~\cite{wiley2006size}. 
Graphon theory formalizes this approach: Medvedev~\cite{medvedev2014nonlineara,medvedev2014nonlinear} proved that, for convergent sequences of simple or weighted graphs, the finite-dimensional nonlinear heat dynamics converge to a continuum (graphon) limit. 
For stochastic interacting particle systems, Bayraktar et al. established convergence to graphon particle systems and studied ergodicity~\cite{bayraktar2022stationarity}, and derived concentration bounds for the approximation~\cite{bayraktar2023graphon}. 
The graphon framework extends to state-dependent (coevolutionary) networks, such as adaptive Kuramoto models~\cite{gkogkas2022continuum}, and to processes such as random walks~\cite{petit2021random}, epidemic models~\cite{delmas2024individual}, or games~\cite{caines2021graphon}.

Just like understanding their finite-dimensional counterparts, analyzing the long-time behavior of continuum dynamics is of fundamental importance.
For several classes of opinion dynamics over graphons, consensus and bipartite consensus have been studied in~\cite{bonnet2022consensus,qiao2025consensus,prisant2025asymptotic}, and synchronization in graphon oscillators has been investigated in~\cite{nagpal2024synchronization}.
Bifurcations in continuum dynamics have been widely studied, for example, neural field equations~\cite{bressloff2012spatiotemporal}.
The use of convergent graph sequences further facilitates establishing connections between the bifurcation structure of finite-dimensional systems and that of the continuum limit, as has been demonstrated for Kuramoto models~\cite{chiba2019mean} and the Swift--Hohenberg equation~\cite{bramburger2023pattern}.
However, node-level approximation guarantees for finite graphs still require further investigation, which is important for understanding how collective behaviors evolve over large complex networks.

\subsection{Contribution}\label{subsec:contribution}
In this paper we study bifurcations in continuum nonlinear opinion dynamics over graphons and their approximation in finite graphs.
The nonlinear continuum model follows a saturation-type interaction rule that is widely used in social and biological modeling~\cite{baumann2020modeling,bogacz2007extending,eldar2013effects}.
The continuum process evolves over a piecewise Lipschitz graphon, a class that includes commonly studied examples such as the SBM graphon~\cite{avella2018centrality}.
The finite graphs are assumed to be randomly generated from the graphon, and the finite-dimensional dynamics are defined over these graphs.

We show that the continuum dynamics undergo a pitchfork bifurcation from the consensus at the origin, as agents' attention to nonlinear interactions increases (Theorem~\ref{thm:pitchfork}).
The bifurcation follows from the spectral properties of the linearized operator at the origin, which possesses a unique largest eigenvalue with a corresponding strictly positive eigenfunction (Theorem~\ref{thm:perron}).
The emerging equilibria can then be approximated by a multiple of the eigenvector centrality function, indicating that agents hold distinct opinions but share the same sign.
The unfolding of the bifurcation, i.e., how the equilibria change in the presence of bias or external inputs, is also studied (Theorem~\ref{thm:unfolding}).
For the finite-dimensional dynamics, the bifurcation thresholds and equilibria are shown to be well approximated by those of the continuum dynamics (Theorem~\ref{thm:approximation}).

The bifurcation results nontrivially extend those for finite-dimensional systems~\cite{bizyaeva2022nonlinear,bizyaeva2021patterns} to the continuum setting.
This is achieved by considering a space consisting of piecewise-continuous functions, rather than the commonly used $L^{2}$ space, and by establishing a Perron--Frobenius-type result for graphon operators (Lemma~\ref{lem:perron}), analogous to the Krein--Rutman theorem~\cite[Theorem 19.2]{deimling1985nonlinear} but guaranteeing the uniqueness of the dominant eigenvalue.
The analysis provides insight into how large networks, whose complex structures can be compactly captured by graphon models, influence the formation of opinion patterns.
The approximation is characterized by node-level error bounds on equilibria, rather than average error bounds (e.g., in the $L^{2}$-norm) considered in most existing work~\cite{medvedev2014nonlinear,bramburger2023pattern,xing2024concentration,xing2024transient,prisant2025opiniona,prisant2025asymptotic}. 
Such bounds are crucial for analyzing the eigenvector centrality studied in this paper, as average error bounds are insufficient to quantify heterogeneous behaviors of nodes with different degrees.

Our findings have several applications:
The derived bounds enable a precise characterization of opinion patterns for random graphs induced by an ideal network model.
Since most random graph realizations are close to their graphon limits, the study of continuum dynamics can also shed light on the design of optimization and control strategies for finite-dimensional systems, as illustrated by a numerical example in Section~\ref{sec:simulation}.

\subsection{Outline}\label{subsec:outline}
The paper is organized as follows. 
We introduce graphons, random graphs, and nonlinear opinion dynamics, and formulate our problem setup in Section~\ref{sec:preliminary}.
Section~\ref{sec:results} then provides our main theoretical results, and Section~\ref{sec:simulation} presents associated numerical experiments. 
Section~\ref{sec:conclusion} concludes the paper.
Proofs are provided in the Appendix.

\subsubsection*{Notation} Denote the set of real numbers by $\RR$ and the set of nonnegative integers by $\NN$.
Write the set of positive real numbers as $\RR_{+}$ and the set of positive integers as $\NN_{+}$.
For $a, b \in \RR$, let $a \vee b \Let \max\{a, b\}$ and $a \wedge b \Let \min\{a, b\}$. 
For a positive integer $m\in \NN_+$, let $[m] \Let \{1, \dots, m\}$. 
The unit interval is denoted by $\mtci \Let [0,1]$.
For a matrix $A\in \RR^{n\times m}$, its $(i,j)$-th entry is represented by $a_{ij}$ or $[A]_{ij}$, its transpose $A^{\tp}$, and its spectral radius $\rho(A)$. 
A vector is denoted by a boldface letter, e.g., $\bfx \in \RR^{n}$, and its $i$-th entry by $x_{i}$.
A vector $\bfx$ is positive (nonnegative), written as $\bfx > 0$ ($\bfx \geq 0$), if $x_{i} > 0$ ($x_{i} \geq 0$) for all $i$.
$I_{n}$ is the $n$-dimensional identity matrix.
For a set $\mtcs$, $\II_{\mtcs}(x)$ is the indicator function such that $\II_{\mtcs}(x) = 1$ ($\II_{\mtcs}(x) = 0$) if $x\in \mtcs$ ($x\notin \mtcs$).  
By $\|\cdot\|_{2}$ we denote the Euclidean norm of vectors and spectral norm of matrices.
An undirected graph is denoted by $\mtcg = (\mtcv, \mtce, A)$, where $\mtcv$ is the agent set, $\mtce$ the edge set, and $A = [a_{ij}]$ the adjacency matrix such that $a_{ij} = 1$ ($a_{ij} = 0$) if $\{i, j\} \in \mtce$ ($\{i, j\} \notin \mtce$).

\section{Preliminaries and Problem Formulation}\label{sec:preliminary}
In this section, we introduce preliminary knowledge about graphons, random graphs, and nonlinear opinion dynamics, and then formulate our problem setup.

\subsection{Graphons and Random Graphs}\label{subsec:pre_graphon}
Graphons arise as limiting objects of convergent graph sequences~\cite{lovasz2012large}. 
Formally, a graphon is a bounded symmetric measurable function $\GW \colon \mtci^2 \to \mtci$.
It generalizes a weighted graph in the way that each point $y \in \mtci$ can be viewed as a node and $W(y, z)$ is the weight of edge $\{y, z\}$ for $y, z \in \mtci$.
The value of $W(y, z)$ can also be interpreted as the probability that $y$ and $z$ are connected by an edge.

Each graphon $\GW$ defines an associated graphon operator $\TW\colon L^{2}(\mtci) \to L^{2}(\mtci)$, where $L^{2}(\mtci)$ is the $L^{2}$ space on the unit interval $\mtci$.
$\TW$ is a linear integral operator satisfying
\begin{align*}
    (\TW f) (y) = \int_{\mtci} \GW(y,z) f(z) dz,~\tx{for } f \in L^2(\mtci).
\end{align*}
This operator generalizes the weighted adjacency matrix $A \in \RR^{n\times n}$ of a graph, and the integral extends the matrix multiplication $Ax$ for any vector $x \in \RR^{n}$ to functions.
For $f \in L^{2}(\mtci)$, define its $L^{2}$-norm $\|f\|_{2} \Let (\int_{\mtci} f(y)^2 dy)^{1/2}$, and for operator $\TW$, define its induced operator norm $\|\TW\|_{2} \Let \sup_{\|f\|_{2} = 1, f \in L^{2}(\mtci)} \| \TW f \|_{2}$.
The linear integral operator has the following properties (see~\cite[Lemma 1]{avella2018centrality} and~\cite[Chapter II]{conway1994course}), similar to symmetric adjacency matrices.

\begin{lem}\label{lem:graphon_compact}
    Graphon operator $\TW$ is a compact self-adjoint linear operator. 
    It has at most countably many eigenvalues that are real, and the positive eigenvalues can be ordered decreasingly as $\lambda_1 \geq \lambda_2 \geq \cdots$.
    Additionally, $\lambda_{1} = \|\TW\|_{2}$.
\end{lem}

Analogously to matrix products, define the composition of two graphons $\GW_1$ and $\GW_2$ as $(\GW_1 \circ \GW_2)(y,z) \Let \int_{\mtci} \GW_1(y,u)$ $\GW_2(u,z) du$, and write the $m$-fold composition of $W$ as
\[\GW^{\circ m} \Let \underbrace{\GW  \circ\cdots\circ \GW}_{\tx{$m$ times}}.\]

\begin{figure*}
    \centering
    \subfigure[\label{fig:graphon_exmp}A graphon with three blocks.]{~~~
        \includegraphics[width=0.24\textwidth]{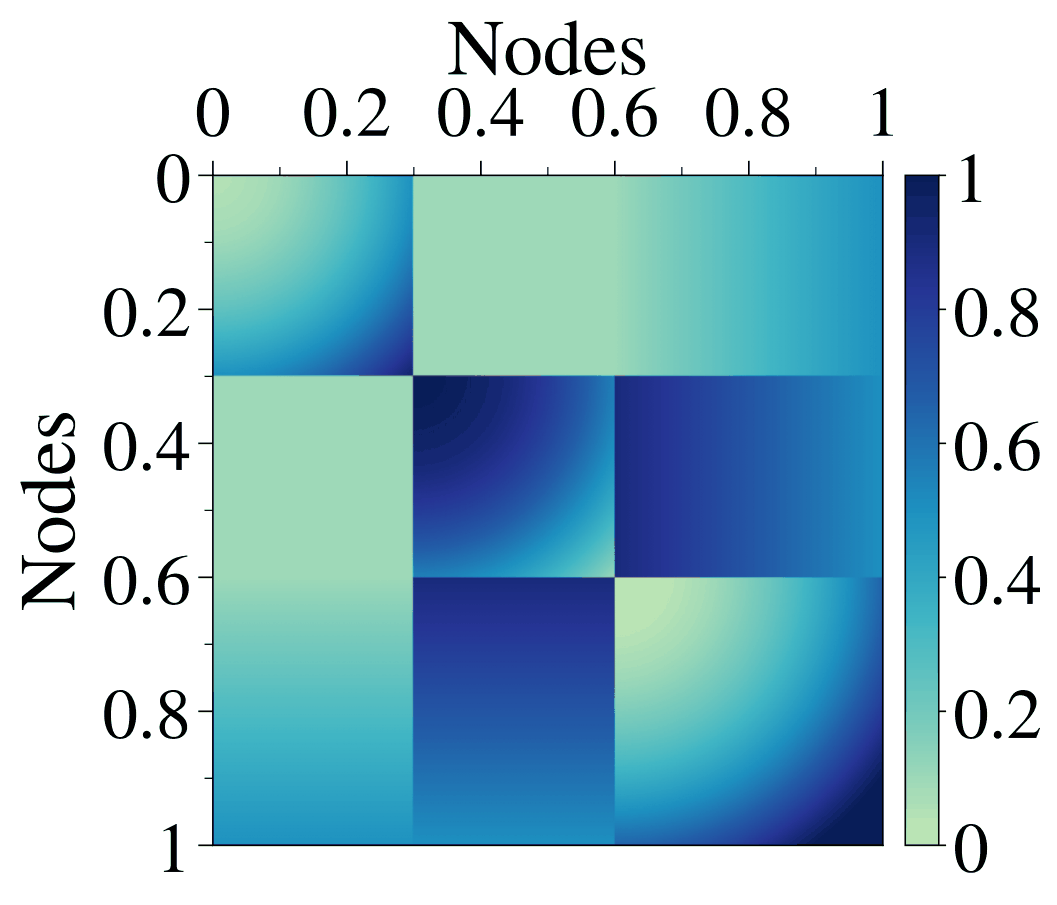}~~~ 
    }\hfill
    \subfigure[\label{fig:averaged_graph_exmp}The weighted adjacency matrix of the averaged graph with $N = 25$.]{ ~~~
        \includegraphics[width=0.21\textwidth]{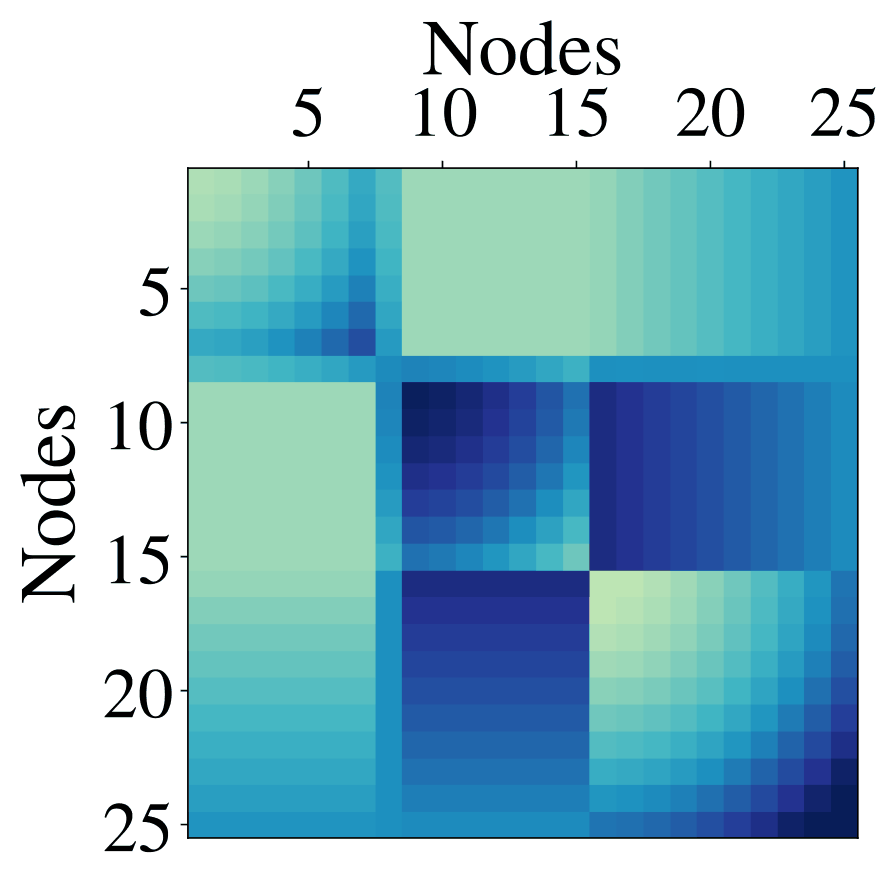}  ~~~
    }\hfill
    \subfigure[\label{fig:error_EW}The adjacency matrix of a random graph, where black squares represent edges.]{ ~~~
        \includegraphics[width=0.21\textwidth]{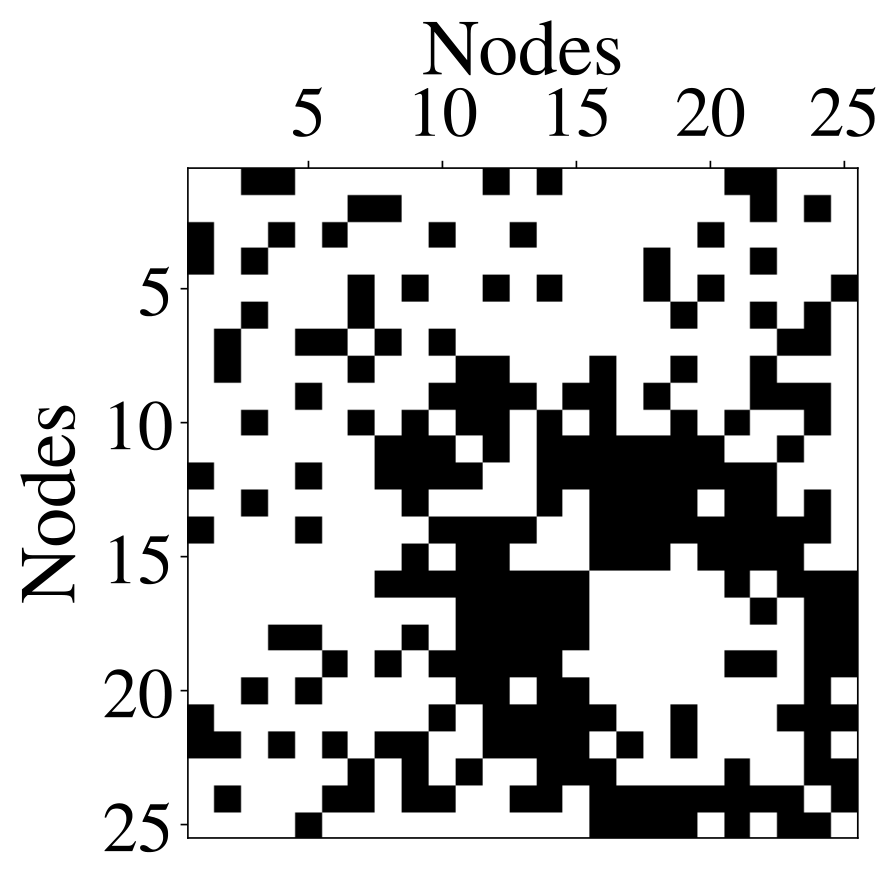}  ~~~
    }
    \caption{\label{fig:graphon_illus}An illustration of a graphon and the corresponding averaged and random graphs.}
\end{figure*}

A graphon can generate a finite graph as follows:
First, given network size $N \in \NN_{+}$, the graphon is partitioned into $N^{2}$ blocks, and an $N$-dimensional averaged graph is constructed according to the average of $W$ on each block.
Then a random graph is generated by the averaged graph with a scaling factor controlling its expected degree (see Fig.~\ref{fig:graphon_illus} for an illustration).
\begin{defn}[Random Graph Model]\label{defn:random_graph}
    Given a graphon $\GW$, network size $N\in \NN_+$, and a scaling factor $\kappa_{N} \in (0,1]$, the random graph model $\tx{RG}(\GW, N, \kappa_{N})$ constructs a simple graph $\mtcg = (\mtcv, \mtce, A)$ with $\mtcv = \{ 1, \dots, N\}$ according to the following procedure:
    \begin{enumerate}
        \item Construct an averaged graph with weighted adjacency matrix $\hatAN \in \mtci^{N\times N}$, whose entries are the averages of $\GW$ over the blocks $\BN_{i} \times \BN_{j}$
        \begin{align*}
            \hatAN_{ij} \Let N^2 \int_{\BN_{i} \times \BN_{j}} W(y,z) dy dz, 
        \end{align*}
        where $\BN_{i} \Let ((i-1)/N, i/N]$ for $1 \leq i \leq N$.
        \item Define the probability matrix $\barAN \in \mtci^{N\times N}$ by 
        \begin{align*}
            \barAN_{ij} = 
            \begin{cases}
                \kappa_{N} \hatAN_{ij}, &  i \neq j,\\
                0, & i = j,
            \end{cases}
        \end{align*}
        where the scaling factor $\kappa_{N}$ controls the expected average degree of the random graph. 
        
        \item Add the edge $\{i,j\}$ to $\mtce$ with probability $\barAN_{ij}$ independently of other edges.
    \end{enumerate}
    The superscript $(N)$ is omitted from $\hatAN$ and $\barAN$ for simplicity when no ambiguity arises.
\end{defn}

\begin{rmk}
    The definition is a version of $W$-random graphs used in the literature, e.g.~\cite{medvedev2019continuum,nagpal2024synchronization}.
    In the classic definition of $W$-random graphs~\cite{lovasz2012large}, $\hatA_{ij}$ is obtained by taking the value of $W(y, z)$ for a pair of independently sampled nodes $y, z \in \mtci$.
    The averaging procedure is adopted for simplicity of presentation, and a similar analysis can be conducted for the random sampling setting~\cite{avella2018centrality}.
\end{rmk}

\subsection{Nonlinear Opinion Dynamics}\label{subsec:opinion_dynamics}
Bifurcation analysis studies parametrized transitions between different operating regimes
in nonlinear systems, such as changes in the number and stability of available equilibria~\cite{baumann2020modeling,bizyaeva2022nonlinear,fontan2017multiequilibria,bressloff2012spatiotemporal}.
We consider a nonlinear opinion dynamics model that captures how individuals are influenced by both nonlinear interactions and their attention to the outcome of such interactions~\cite{bizyaeva2022nonlinear}. 
Suppose that agents exchange their opinions with their neighbors in a random graph $\mtcg = (\mtcv, \mtce, A)$ following Definition~\ref{defn:random_graph}, and each agent~$i$ holds an opinion $x_i(t) \in \RR$ at time $t \geq 0$.
Opinions update dynamically as
\begin{align}\label{eq:opinion_component}
   \dot{x}_i = -\bar{d} x_i + u S \Big( \alpha x_i + \frac{\gamma}{N \kappa_N } \sum_{k\in\mtcv} a_{ik} x_k \Big) + b_i, 
\end{align}
where $\bar{d} > 0$ is a damping coefficient, $u > 0$ is an attention parameter for the nonlinear network interactions, and $S$ is an odd saturating function satisfying $S(0) = 0$, $S^{\prime}(0) = 1$, and $\sgn (S^{\prime\prime} (z)) = -\sgn (z)$. 
We let $S = \tanh$ here for simplicity. 
In the argument of $S$, $\alpha \geq 0$ is the self weight and $\gamma > 0$ is the influence weight
of other agents. 
$N\kappa_N$ is a rescaling coefficient, with scaling factor $\kappa_N$ given in Definition~\ref{defn:random_graph}. 
Lastly, $b_i \in \RR$ is an additive input, which
can be seen as individual prejudice or external influence.

Equation~\eqref{eq:opinion_component} can be written in compact form as
\begin{align}\label{eq:opinion_compact}
    \dot{\bfx} = - \bar{d} \bfx + u \bfS \Big(\alpha \bfx + \frac{\gamma}{N \kappa_N } A \bfx \Big) + \bfb,
\end{align}
where $\bfS(\bfx) \Let [S(x_1), \dots, S(x_N)]^\tp$ for $\bfx \in \RR^N$.
The attention $u$ influences the asymptotic opinion patterns of the dynamics.
If the graph is connected, $u$ is small, and $\bfb = \bfo$, the agents eventually reach a consensus at the origin.
When $u$ exceeds a threshold $u_{0}$, depending on system parameters and the network structure, two new locally stable equilibria will emerge.
This pattern can be characterized by a pitchfork bifurcation~\cite{bizyaeva2021patterns,bizyaeva2022nonlinear}, and it results from the change in eigenvalues of the system's Jacobian at the origin. 
The spectrum of the adjacency matrix $A$ thus determines the value of the threshold $u_{0}$, and the emerging equilibria are close to the associated eigenvector of $A$ (see e.g.,~\cite[Theorem 1]{bizyaeva2021patterns}). 

We are interested in the behavior of opinion dynamics over graph $\mtcg$ that is generated by graphon $\GW$. 
In the graphon limit, the opinion dynamics model \eqref{eq:opinion_compact} becomes an integro-differential equation similar in its form to neural field models,
\begin{multline}\label{eq:opinion_continuum}
    \frac{\partial \theta(y,t)}{\partial t} = - \bar{d} \theta(y,t) \\
    + u S \Big ( \alpha \theta(y,t) +  \gamma  \int_{\mtci} \GW(y, z) \theta(z, t) d z \Big ) + b(y),
\end{multline}
where $y\in \mtci$ is a continuous agent index, $\theta(\cdot, t) \in L^2(\mtci)$ is the opinion of agent $y$ at time $t$, and $b \in L^2(\mtci)$ is the input. 
In the presented work, we study the bifurcation behavior of the continuum opinion dynamics model~\eqref{eq:opinion_compact} over the graphon $\GW$. Furthermore we will consider how well the behavior of~\eqref{eq:opinion_continuum} approximates that of~\eqref{eq:opinion_compact} for large networks.

\subsection{Problem Formulation}\label{sec:problem}
As discussed in the previous section, graphons can capture specific topological structures, and finite graphs can be viewed as samples from an underlying graphon model.
It is therefore natural to expect that the emergence of opinion patterns shaped by particular network structures can be understood by studying continuum dynamics over graphons.
To this end, the bifurcation behavior of the continuum dynamics needs first to be investigated, as well as how internal bias and external disturbance influence the pattern formation process.
The first problem addressed in the paper is thus as follows:

\textbf{\emph{Problem} 1:} Establish conditions under which the continuum system~\eqref{eq:opinion_continuum} exhibits a pitchfork bifurcation, and characterize the associated unfolding behavior.

This problem is approached by analyzing the spectrum of a graphon operator and its relation to the continuum dynamics (Lemma~\ref{lem:perron} and Theorem~\ref{thm:perron}), and is then resolved via the Lyapunov--Schmidt reduction (Theorems~\ref{thm:pitchfork} and~\ref{thm:unfolding}). 

The bifurcation behavior of the continuum dynamics can provide intuition regarding that of the finite-dimensional dynamics.
This connection can be quantified by relating the bifurcation thresholds and emerging equilibria of the two systems, which motivates the following problem:

\textbf{\emph{Problem} 2:} Establish error bounds on the discrepancy between the bifurcation threshold and emerging equilibria of the finite-dimensional dynamics~\eqref{eq:opinion_compact} and those of the corresponding continuum dynamics~\eqref{eq:opinion_continuum}. 

The problem is addressed in Theorem~\ref{thm:approximation}, using matrix concentration results.
The resulting bound enables a precise characterization of the finite-dimensional opinion dynamics for most sampled graphs induced by an idealized graphon model. 
The approximation of the actual dynamical behavior can also be studied~\cite{xing2026behavior}, but this is beyond the scope of this paper.

\section{Main Results}\label{sec:results}
This section presents theoretical results of the paper.
Section~\ref{subsec:analysis_continuum_dynamics} analyzes the bifurcation behavior of the continuum opinion dynamics. 
The approximation of the finite-dimensional dynamics is then studied in Section~\ref{subsec:approximation_finite_dimensional}.

\subsection{Bifurcation Analysis of Continuum Dynamics}\label{subsec:analysis_continuum_dynamics}
This subsection studies the bifurcation of the continuum dynamics and its unfolding.
To start with, properties of piecewise Lipschitz graphons are investigated (Lemma~\ref{lem:graphon_basic_properties}), and the existence and uniqueness of the solution to~\eqref{eq:opinion_continuum} is established (Theorem~\ref{thm:existence_uniqueness}).
We then prove a result that ensures that a connected piecewise Lipschitz graphon admits a unique real eigenvalue of largest magnitude (Lemma~\ref{lem:perron}), ensuring similar properties for the linearized operator of the dynamics at the origin (Theorem~\ref{thm:perron}).
The pitchfork bifurcation of the continuum dynamics and its unfolding are then characterized in Theorems~\ref{thm:pitchfork} and~\ref{thm:unfolding}. 

\subsubsection{Well-Posedness of the Initial Value Problem~\eqref{eq:opinion_continuum}}\label{subsec:wellposedness}~

This subsection provides basic properties of the graphon operator and the continuum dynamics. 
The following assumptions for graphon $\GW$ are used in this paper.
\begin{asmp}\label{asmp:graphon_piecewise+positive}~
    \begin{enumerate}
        \item (Piecewise Lipschitz) Let $\tx{Lip}_{W}>0$ be a constant, $k_{W} \in \NN_+$ be the number of partition intervals, and $0 = \iota_{0} < \cdots < \iota_{k_{W}}=1$ be fixed partition points. 
        Define intervals $\mtci_{i} \Let (\iota_{i-1}, \iota_{i}]$, $i \in [k_{W}]$, forming a partition of $\mtci$. 
        Denote the induced partition blocks by $\mtci_{ij} \Let \mtci_{i} \times \mtci_{j}$, $i, j \in [k_{W}]$.
        It holds that, for any $i, j$ and point pairs $(y,z), (y^{\prime}, z^{\prime}) \in \mtci_{ij}$, 
        \begin{align*}
            |\GW(y,z) - \GW(y^{\prime},z^{\prime})| \leq \tx{Lip}_{W}(|y - y^{\prime}| + |z-z^{\prime}|).
        \end{align*}
        \item (Positivity) There exist $\eps_{W} > 0$ and $m \in \NN_+$ such that $\inf_{(y, z) \in \mtci^{2}} \GW^{\circ m}(y,z) \geq \eps_{W}$.
    \end{enumerate}
\end{asmp}

\begin{rmk}
    The Lipschitz condition of the graphon $W$ on each block $\mtci_{ij} = (\iota_{i-1}, \iota_{i}] \times (\iota_{j-1}, \iota_{j}]$ implies that $W$ admits a unique continuous extension to the closed block $[\iota_{i-1}, \iota_{i}] \times [\iota_{j-1}, \iota_{j}]$.
    However, the actual value of $W$ on the left and bottom boundaries ($y = \iota_{i-1}$ and $z = \iota_{j-1}$) may differ from the interior limits.
    That is, the graphon can have jump discontinuities across the partition boundaries.
    Without loss of generality, assume $W(0, z) = \lim_{y \to 0+} W(y, z)$ and $W(y, 0) = \lim_{z \to 0+} W(y, z)$ for all $y, z \in \mtci$.
    Assumption~\ref{asmp:graphon_piecewise+positive}~(ii) implies the connectivity of $\GW$~\cite{garin2026some}.
    The stronger assumption ensures that the principal eigenfunction of the graphon operator is bounded away from zero (see Remark~\ref{rmk:perron}).
\end{rmk}

Fig.~\ref{fig:graphon_exmp} illustrates a graphon satisfying the previous assumption with $k_{W} = 3$. 
The following widely used graphons provide more examples illustrating the assumption.
\begin{exmp}~
    \begin{enumerate}
        \item The SBM graphon is a class of piecewise constant graphons, defined by 
        \begin{align*}
            \GW_{\tx{SBM}} \Let \sum_{i=1}^{M} \sum_{j=1}^{M} \Psi_{ij} \II_{\mtcb_i}(y) \II_{\mtcb_j}(z),
        \end{align*}
        where $\Psi_{ij} \in \mtci$, $\Psi^{\tp} =   \Psi$, $\cup_{i=1}^{M} \mtcb_i = \mtci$, $\mtcb_i \cap \mtcb_j = \emptyset$ for $i\neq j$, and $\mtcb_i$ are intervals of the form $(a, b]$ with $a, b \in \mtci$. 
        Assumption~\ref{asmp:graphon_piecewise+positive} holds if $\Psi$ is primitive.
        \item Define a finite-rank graphon $\GW_{\tx{FR}}(y, z) \Let \bfg(y)^{\tp}\bfh(z)$, where $\bfg(y) = [g_1(y), \dots, g_{\ell}(y)]^{\tp}$ and $\bfh(z) = [h_1(z), \dots,$ $h_{\ell}(z)]^{\tp}$ with $\ell \in \NN_+$, $g_i, h_j \in L^2(\mtci)$ are piecewise Lipschitz, and $\bfg$ and $\bfh$ satisfy that $\GW_{\tx{FR}}$ is symmetric and $\GW_{\tx{FR}} \in \mtci$. 
        A sufficient condition for Assumption~\ref{asmp:graphon_piecewise+positive}~(ii) to hold is that $g_i(y), h_j(z) \geq \eps > 0$ for all $y, z\in\mtci$, $i,j\in[\ell]$.
    \end{enumerate}
\end{exmp}

For a piecewise Lipschitz graphon $\GW$ with partition points $\iota_{0}, \dots, \iota_{k_{W}}$ given in Assumption~\ref{asmp:graphon_piecewise+positive}~(i), we define the space of piecewise continuous functions on $\mtci$ by
\begin{multline*}
    \PCspace \Let \{f: \mtci \to \RR ~|~  \\ 
    f(y) \tx{ is continuous} \tx{ on } y\in \mtci \setminus \{\iota_{1}, \dots, \iota_{k_{W}-1}\} \tx{, and }\\
    \tx{ there exist } f(\iota_{i} -) = f(\iota_{i}) \tx{ for } i = 1, \dots, k_{W}, \tx{ and the} \\
    \tx{limit } f(\iota_{j}+) \tx{ exists and is finite for } j = 1, \dots, k_{W} - 1
    \},
\end{multline*}
where $f(y -)$ and $f(y +)$ are the left- and right-hand limits of $f$ at $y$. 
For a function $f$ with domain $\mtcs \subset \mtci$, define the supremum norm $\|f\|_{\infty} \Let \sup_{y \in \mtcs} |f(y)|$. 
As stated in the following lemma, $\PCspace$ equipped with the supremum norm is a Banach space. 
Moreover, graphon operator $\TW$ maps $L^{2}$ functions to piecewise continuous functions, and eigenfunctions of $T_{\GW}$ corresponding to nonzero eigenvalues are piecewise continuous. 
The proofs of the lemma and other results in this section are given in Appendix~\ref{sec:proof_subsec:wellposedness}.

\begin{lem}\label{lem:graphon_basic_properties}
    Under Assumption~\ref{asmp:graphon_piecewise+positive}~(i), $(\PCspace, \|\cdot\|_{\infty})$ is a Banach space. 
    Furthermore, $\TW$ maps $L^2(\mtci)$ into $\PCspace$, and any nonzero eigenvalue of $\TW$ on $L^2(\mtci)$ having eigenfunction $\varphi \in L^2(\mtci)$ is also an eigenvalue of $\TW$ on $\PCspace$, with the corresponding eigenfunction $\varphi \in \PCspace$.
\end{lem}

The preceding result indicates that the linear averaging rule $\TW \theta$, for $\theta \in L^2(\mtci)$, generates an opinion function with a block structure  corresponding to the partition of $\GW$.
The agents may hold opinions $\theta(\cdot,0)$ (or have input $b$) with a partition structure different from the graphon, for example, each network community having several opinion clusters.
As long as $\theta(\cdot,0)$ and $b$ have only a finite number of simple discontinuities (at which both left- and right-hand limits exist), we can add those points to the partition point set of the graphon and assume $\theta(\cdot,0), b \in \PCspace$.
The well-posedness of the initial value problem~\eqref{eq:opinion_continuum} is established as follows, implying that there exists a unique solution that remains in $\PCspace$.

\begin{thm}[Existence and uniqueness]\label{thm:existence_uniqueness}
    Suppose that Assumption~\ref{asmp:graphon_piecewise+positive}~(i) holds, and $\theta(\cdot,0)$, $b \in \PCspace$. 
    Then system~\eqref{eq:opinion_continuum} admits a unique solution $\theta \in C^1([0,+\infty); \PCspace)$, which means that $\theta(\cdot, t)$ and its time derivative $\partial \theta / \partial t$ belong to $\PCspace$ for any given time $t$, and the derivative changes continuously with respect to $t$.
\end{thm}

The theorem implies that agent opinions can keep the piecewise structure (for instance, communities in the graphon or opinion clusters at the beginning) throughout the evolution. 
Particularly, we are interested in how the interaction between graphon structure and the nonlinear attention parameter influences the asymptotic behavior of continuum dynamics~\eqref{eq:opinion_continuum}.
We begin with the case of zero input in the next subsection.

\subsubsection{Pitchfork Bifurcation with Zero Input $b(y) \equiv 0$}\label{subsec:bifurcation}~

In this subsection $b(y) \equiv 0$ is assumed to hold. 
Under this condition, $g_0 \equiv 0$ is an equilibrium of~\eqref{eq:opinion_continuum}. 
Define an operator acting on $g \in L^{2}(\mtci)$ as follows
\begin{align}\notag
    \Phi(g,u) &\Let - \bar{d} g + u S \Big ( \alpha g + \gamma  \int_{\mtci} \GW(\cdot, z) g(z) d z \Big ) \\\label{eq:bigphi}
    &= - \bar{d} g + u S(\alpha g + \gamma \TW g),
\end{align}
where $\TW$ is the graphon operator.
To study the stability of $g_0$, compute the linearized operator $\TtW$ at $(0, u)$: 
\begin{align*}
    \TtW g \Let \lim_{h\to 0} \frac{\Phi(hg,u) - \Phi(0,u)}{h}
    = ((u\alpha - \bar{d}) I + u\gamma \TW) g,
\end{align*}
where $I$ is the identity operator.
Hence, the spectral property of $\TtW$ depends on that of $\TW$. 
The following lemma provides a result analogous to the Perron--Frobenius theorem for matrices, stating that $\TW$ has a unique dominant eigenvalue and its corresponding eigenfunction is positive.
The proofs of this lemma and the other results in this section are given in Appendix~\ref{sec:proof_subsec:bifurcation}.

\begin{lem}\label{lem:perron}
    Suppose Assumption~\ref{asmp:graphon_piecewise+positive} holds. 
    Then for graphon operator $\TW$ on $\PCspace$, its spectral radius $\rho(\TW) > 0$ is a simple eigenvalue with an eigenfunction $\phis$ such that $\inf_{\mtci} \phis > 0$. 
    For any eigenvalue $\lambda \neq \rho(\TW)$, it holds that $|\lambda| < \rho(\TW)$.
    The same conclusion holds for $\TW$ on $L^{2}(\mtci)$.
\end{lem}

\begin{rmk}\label{rmk:perron}
    The lemma is similar to the Krein--Rutman theorem~\cite[Theorem 19.2]{deimling1985nonlinear} but further guarantees the uniqueness of the largest eigenvalue $\lambda_{1}(\TW)$ for the graphon operator.
    The result ensures that a small uniform perturbation of the principal eigenfunction $\phis$ remains positive, which is useful in the bifurcation analysis.
    The proof relies on the theory of positive operators (Proposition~\ref{prop:operator_positive} in Appendix~\ref{sec:proof_subsec:bifurcation}).
    A continuous graphon that is positive a.e. can be shown to have a unique largest eigenvalue with an eigenfunction positive a.e. (see~\cite[Theorem 19.3]{deimling1985nonlinear} and the subsequent discussion), but not necessarily positive everywhere.
    For example, consider $W(y, z) = yz$, which has rank $1$ with nonzero eigenvalue $1/3$ and the associated eigenfunction $\phis(y) = y$.
    Then $\TW^{m} = (1/3)^{m - 1} \TW$, but $\inf \GW^{\circ m} = 0$, for all $m$, and $\phis(0) = 0$.
\end{rmk}

As a consequence of the previous lemma, the next theorem shows that $\TtW$ has a simple zero eigenvalue with an associated eigenfunction bounded away from zero.

\begin{thm}[Simplicity of the zero eigenvalue]\label{thm:perron}
    Suppose Assumption~\ref{asmp:graphon_piecewise+positive} holds. 
    Then $\TtW$ at $u^* \Let \bar{d}/(\alpha + \gamma \lambda_1(\TW))$ has a simple zero eigenvalue with an eigenfunction $\phis$ given in Lemma~\ref{lem:perron}. 
    When $u<u^*$, all eigenvalues of $\TtW$ are negative.
\end{thm}

Theorem~\ref{thm:perron} enables us to show that the continuum dynamics~\eqref{eq:opinion_continuum} exhibits a pitchfork bifurcation at $u = u^*$ as follows, when there is no external input ($b(y) \equiv 0$).

\begin{thm}[Pitchfork bifurcation]\label{thm:pitchfork}
    Suppose that $b(y)\equiv 0$ and Assumption~\ref{asmp:graphon_piecewise+positive} hold. 
    Then $g_0 \equiv 0$ is a locally exponentially stable equilibrium for $0 < u < u^*$, where $u^*$ is given in Theorem~\ref{thm:perron}. 
    At $u = u^*$, branches of equilibria $\tilde{g} \neq 0$ of the system~\eqref{eq:opinion_continuum} emerge in a steady-state pitchfork bifurcation off of $g_0 \equiv 0$ along a manifold tangent to the eigenfunction $\phis$ corresponding to $\lambda_1(\TW)$ at $(g,u) = (0,u^*)$, where $\phis$ is given in Lemma~\ref{lem:perron}. 
    For $|u-u^*|$ sufficiently small, $\tilde{g} \in \PCspace$ has constant sign and $\inf_{\mtci} |\tilde{g}| > 0$.
\end{thm}

\begin{rmk}
    The theorem demonstrates that the continuum system exhibits behaviors different from consensus as agent attention to nonlinear interactions increases.
    Agents at the emerging equilibria can hold opinions with a constant sign but distinct values, resulting from the positive (cooperative) influence weight $\gamma$.
    The equilibria $\tilde{g}$ can be approximated by the eigenvector centrality function $\phis$, when the difference $u-u^{*}$ is small.
    The result generalizes bifurcation behaviors observed in finite-dimensional dynamics~\cite{bizyaeva2022nonlinear} to the graphon setting.
    Note that the bifurcation threshold can be obtained by directly analyzing the graphon operator in $L^{2}(\mtci)$, but small perturbations of $\phis$ in $L^{2}(\mtci)$ do not necessarily have a constant sign. 
    In contrast, the property can be guaranteed by the supremum norm.
    To implement the Lyapunov--Schmidt reduction for bifurcation analysis, the compactness of graphon operator $\TW$ is established (see Appendix~\ref{sec:proof_subsec:bifurcation}).
    When $\gamma < 0$, agents may hold opinions with different signs~\cite{bizyaeva2022nonlinear}, a case that will be investigated in future work.    
\end{rmk}

\subsubsection{Pitchfork Unfolding with Stationary Input $b(y) \neq 0$}~

Next, we study the effect of stationary input $b(y)$ being a small perturbation. 
For notational convenience in the derivation, let $b(y) = B \psi_{b}(y)$  where $\|\psi_b(y)\|_{\infty} = 1$ and $B \in \mathbb{R}$ is a small constant scaling parameter. 
In this decomposition $\psi_b(y)$ captures the functional shape of the input and $B$ captures its strength. 
We define the nonlinear operator acting on $g$ as
\begin{align}\label{eq:bigphi_b}
    \Phi^b(g,u,B) \Let -\bar{d} g + u S(\alpha g + \gamma \TW g) + B \psi_b(y).
\end{align}
Observe that $\Phi^b(g,u,B) = 0$ describes stationary solutions to the continuum model~\eqref{eq:opinion_continuum} and that $\Phi^b(g,u,0) = \Phi(g,u)$. 
For small $B \neq 0$, \eqref{eq:bigphi_b} can be studied as a perturbation of \eqref{eq:bigphi}, with the bifurcation diagram $\Phi^b(g,u,B) = 0$ being an unfolding of the bifurcation diagram $\Phi(g,u)=0$. 
Using unfolding analysis~\cite{golubitsky1985singularities}, in the following theorem we show that small input $b(y)$ removes the bistability described in Theorem~\ref{thm:pitchfork} in a small neighborhood of the bifurcation point $(g,u) = (0, u^*)$, selecting a solution based on the input's alignment with the principal eigenfunction of the graphon operator $\TW$.

\begin{thm}[Unfolding] \label{thm:unfolding}
    Suppose that Assumption~\ref{asmp:graphon_piecewise+positive} holds and $b(y) = B \psi_{b} \in \PCspace$. 
    Let $\phis$ be the positive eigenfunction of $\TW$ corresponding to $\lambda_1(\TW)$. 
    If $\int_{\mtci} \phis(y) b(y) dy > 0 (< 0)$ then for $u > u^*$ with $|u - u^*|$ sufficiently small, on a neighborhood of $g \equiv 0$ the system \eqref{eq:opinion_continuum} has a unique equilibrium $\tilde{g} \neq 0$ satisfying $\int_{\mtci} \phis(y)\tilde{g}(y) dy > 0 (< 0)$. 
    Furthermore, for sufficiently small $\|b\|_{\infty}$ and $|u-u^*|$, $\tilde{g}$ has constant sign.
\end{thm}

\begin{proof}
    See Appendix~\ref{sec:proof_thm:unfolding}.
\end{proof}

The unfolding result describes how the presence of inputs changes the bifurcation diagram of the system. 
In particular, it shows that there is only one equilibrium near the bifurcation point, along $\phis$ and with the same sign as the input.

\subsection{Approximation of Finite-Dimensional Dynamics}\label{subsec:approximation_finite_dimensional}
In this section we analyze the bifurcation behavior of finite-dimensional dynamics~\eqref{eq:opinion_compact}.

For the weighted adjacency matrix $\hatA \in \RR^{N\times N}$ given in Definition~\ref{defn:random_graph}, define the following step graphon
\begin{align}\label{eq:step_graphon}
    \hatWN(y,z) \Let \sum_{i=1}^{N} \sum_{j=1}^{N} \hatA_{ij} \II_{\BN_{i}}(y) \II_{\BN_{j}}(z),
\end{align}
where $\BN_{i} \Let ((i-1)/N, i/N]$, $i \in [N]$. 
Our first result compares $\hatWN$ with graphon $W$ in terms of the distances between their respective eigenvalues and eigenfunctions.
Intuitively, $\hatWN$ can approximate $\GW$ well on blocks $\BN_{i} \times \BN_{j}$ with $\BN_{i} \subset \mtci_{k}$ and $\BN_{j} \subset \mtci_{\ell}$ for some $k, \ell \in [k_{W}]$.
For $\BN_{i} \not \subset \mtci_{k}$ for any $k \in [k_{W}]$, the value of $\hatWN$ on $\BN_{i} \times \BN_{j}$ is an average of the values of $W$ on two distinct partition blocks, and this average may be far away from both values.
Denote the set consisting of the indices of all ``good'' intervals and the union of such intervals by
\begin{equation}\label{eq:mtcd}
    \begin{aligned}
        \mtcj_{N} &\Let \{i \in [N] \colon \exists k \in [k_{W}], \tx{ s.t. } \BN_{i} \subset \mtci_{k}\}, \\
        \mtcd_{N} &\Let \bigcup_{i \in \mtcj_{N}} \BN_{i},
    \end{aligned}
\end{equation}
respectively.
For graphon operator $\TW$, write its largest eigenvalue as $\lambda^{*}_{1} \Let \lambda_1(\TW)$ with corresponding eigenfunction $\phis > 0$, and its spectral gap by $\zeta^{*} \Let \lambda_1(\TW) - \lambda_2(\TW)$.
Let $\hat{\lambda}_{1} \Let \rho(\hatTWN)$.
In this section we assume $\|\phis\|_{2} = 1$.
The following result states that $\hatTWN$ can approximate $\TW$, and their principal eigenfunctions are close pointwise on $\mtcd_{N}$. 

\begin{lem}\label{lem:TNapproximation}~
    \begin{enumerate}
        \item Suppose that Assumption~\ref{asmp:graphon_piecewise+positive}~(i) holds.
        Then 
        \begin{align*}
            \|\hatTWN - \TW\|_2 \leq \frac{c_{W}}{\sqrt{N}},
        \end{align*}
        where $c_{W} \Let \sqrt{2k_{W} + 4 \tx{Lip}_{W}^2}$.
        \item Suppose that Assumption~\ref{asmp:graphon_piecewise+positive} holds. 
        Then $\hat{\lambda}_{1} > 0$ is a simple eigenvalue of $\hatTWN$, and
        \begin{align*}
            |\hat{\lambda}_{1} - \lambda^{*}_{1}| \leq \frac{c_{W}}{\sqrt{N}}.
        \end{align*}  
        Let $\hatphi_{N} > 0$ be the eigenfunction of $\hatTWN$ corresponding to $\hat{\lambda}_{1}$ with $\|\hatphi_{N}\|_{2} = 1$.
        Then for $N > 4 c_{W}^{2} / (\lambda^{*}_{1} \wedge \zeta^{*})^{2}$,
        \begin{align*}
            &\| ( \hatphi_{N} - \phis )|_{\mtcd_{N}} \|_{\infty} \\
            &\leq \Big(1 + \|\phis\|_{\infty} + \frac{2 \sqrt{2}}{\zeta^{*}} \Big( 1 + \frac{c_{W}}{\sqrt{N}} \Big) \Big) \frac{2 c_{W}}{\lambda^{*}_{1} \sqrt{N}},
        \end{align*}
        where $f|_{\mtcs}$ denotes the restriction of $f$ to $\mtcs$ for a function $f \in L^{2}(\mtci)$ and a set $\mtcs \subset \mtci$. 
    \end{enumerate}   
\end{lem}

\begin{proof}
    See Appendix~\ref{sec:proof_lem:TNapproximation}.
\end{proof}

\begin{rmk}
    The first result indicates a standard operator norm bound on the difference between $\TW$ and $\hatTWN$, ensuring that their eigenvalues are not far away and $\|\hatphi_{N} - \phis\|_{2}$ is small.
    Lemma~\ref{lem:TNapproximation}~(ii) improves the latter to a uniform bound $\| ( \hatphi_{N} - \phis )|_{\mtcd_{N}} \|_{\infty}$.
    Note that $\mu(\mtcd_{N}) \to 1$ as $N \to \infty$, where $\mu$ is the Lebesgue measure.
    Hence, the value of $\hatphi_{N}$ is close to that of $\phis$ at all points except for a vanishing set.
\end{rmk}

Before proceeding, we recall basic facts concerning the relation between adjacency matrices and the step graphon operators induced by them.
Let $\hat{\lambda}^{\prime}_{1}$ be the unique largest eigenvalue of $\hatA$ with corresponding positive eigenvector $\hat{\bfv}$ with $\|\hat{\bfv}\|_{2} = 1$, and define $\hatphi_{N} = \sqrt{N} \bfl_{N}^{\tp} \hat{\bfv}$, where $\bfl_{N}(y) \Let [\bfl_{\BN_{1}}(y), \cdots, \bfl_{\BN_{N}}(y)]^{\tp}$, $y \in \mtci$.
Then the principal eigenvalue of step graphon operator $\hatTWN$ satisfies $\hat{\lambda}_{1} = \hat{\lambda}^{\prime}_{1} / N$, and $\hatphi_{N}$ is an eigenfunction corresponding to $\hat{\lambda}_{1}$, i.e., $\hatTWN \hatphi_{N} = \hat{\lambda}_{1} \hatphi_{N}$ with $\|\hatphi_{N}\|_{2} = 1$ (see~\cite{avella2018centrality}).
The relevant notation and relations are summarized in Table~\ref{tab1} for convenience.

Lemma~\ref{lem:TNapproximation}, together with the facts mentioned previously, connects the graphon to the finite graph with adjacency matrix $\hatA$.
Definition~\ref{defn:random_graph} implies $\barA = \kappa_{N} (\hatA - \diag(\hatA))$, where $\diag(\hatA)$ is the diagonal part of $\hatA$, so $\barA$ is a rescaled version of $\hatA$ with diagonal entries removed, and $\bar{\lambda}^{\prime}_{1} \approx \kappa_{N} \hat{\lambda}^{\prime}_{1}$.
Let $\|\bfx\|_{\infty}$ be the infinity norm of a vector $\bfx \in \RR^{N}$. 
The next result characterizes the difference between $A$ and its expectation $\barA$.

\begin{lem}\label{lem:matrix_concentration}
    Suppose that Assumption~\ref{asmp:graphon_piecewise+positive} holds, graph $\mtcg$ is constructed by $\tx{RG}(\GW, N, \kappa_{N})$, and $\kappa_{N} \geq c \log N / N$ with $c > 1 / \eps_{W}$. 
    \begin{enumerate}
        \item For any $r_{1} > 0$, there exists a constant $C_{1} = C_{1}(r_{1},c)$ such that with probability at least $1 - N^{-r_{1}}$
            \begin{align}\label{eq:eigenvalue_perturb}
                |\lambda^{\prime}_{1} - \bar{\lambda}^{\prime}_{1}| \leq C_{1} \sqrt{\kappa_{N} N}.
            \end{align}
            If $\sqrt{\kappa_{N}} (\zeta^{*} \sqrt{N} - 4 (c_{W} \vee 1)) > 2 C_{1}$, then $A$~and $\barA$ have simple largest eigenvalues.
            The principal eigenvector $\bfv$ of $A$ can be chosen to be strictly positive, i.e., $\bfv > 0$.
        \item It holds with probability at least $1 - O(N^{-r_{2}})$
            \begin{align}\label{eq:bound_eigenvector_finite}
                \Big \|\bfv - \frac{A \bar{\bfv}}{\bar{\lambda}^{\prime}_{1}} \Big \|_{\infty} = O\Big( \frac{1}{\sqrt{N} \log (\kappa_{N} N)} \Big),
            \end{align}
            where constant $r_{2} > 0$ depends on $r_{1}$.
    \end{enumerate}    
\end{lem}
\begin{proof}
    See Appendix~\ref{sec:proof_lem:matrix_concentration}.
\end{proof}

\begin{rmk}
    Lemma~\ref{lem:matrix_concentration}~(i) follows from standard concentration results of random matrices~\cite{lei2015consistency}, implying a bound on $\|\bfv - \bar{\bfv}\|_{2}$.
    However, this bound is insufficient to characterize entrywise error.
    Lemma~\ref{lem:matrix_concentration}~(ii), following from a recent concentration result~\cite{abbe2020entrywise}, indicates that the random vector $A \bar{\bfv} / \bar{\lambda}^{\prime}_{1}$ provides a good entrywise approximation of $\bfv$.
    The entries of $\bfv$ are of order $O(1/\sqrt{N})$, so~\eqref{eq:bound_eigenvector_finite} implies diminishing relative error $O(1/\log(N \kappa_{N}))$.
    The bound can potentially be improved (see Fig.~\ref{fig:eigen_error_random}), which is left for future work.
\end{rmk}

\begin{table}[t]
    \centering
    \caption{\label{tab1}Notation for Graph Models}
    \label{table}
    \setlength{\tabcolsep}{3pt}
    \begin{tabular}{p{67pt}|p{59pt}|p{105pt}}
        \hline
            Model&
            Graphon operator/\newline
            adjacency matrix&
            Principal eigenpair 
        \\\hline
            Graphon $W$ &
            $\TW$ \rule[-1ex]{0pt}{3.2ex}&
            $(\lambda^{*}_{1}, \phis)$ with $\|\phis\|_{2} = 1$
        \\\hline
            Step graphon $\hatWN$ &
            $\hatTWN$ \rule[-1ex]{0pt}{3.2ex} &
            $(\hat{\lambda}_{1}, \hatphi_{N})$ 
        \\\hline
            Weighted graph &
            $\hatA$ \rule[-3.8ex]{0pt}{3.2ex} &
            $(\hat{\lambda}^{\prime}_{1}, \hat{\bfv})$ with $\|\hat{\bfv}\|_{2} = 1$, $\hat{\bfv} > 0$, \newline
            $\hat{\lambda}^{\prime}_{1} = \hat{\lambda}_{1} N$, $\hatphi_{N} = \sqrt{N} \bfl_{N}^{\tp} \hat{\bfv}$ 
        \\\hline
            Expected graph &
            $\barA$ \rule[-1ex]{0pt}{3.2ex} &
            $(\bar{\lambda}^{\prime}_{1}, \bar{\bfv})$ with $\|\bar{\bfv}\|_{2} = 1$, $\bar{\bfv} > 0$ 
        \\\hline
            Random graph &
            $A$ \rule[-1ex]{0pt}{3.2ex} &
            $(\lambda^{\prime}_{1}, \bfv)$ with $\|\bfv\|_{2} = 1$, $\bfv \geq 0$ 
        \\\hline
    \end{tabular}
\end{table}

Combining Lemmas~\ref{lem:TNapproximation} and~\ref{lem:matrix_concentration}, the following theorem links the bifurcation behavior of finite-dimensional dynamics~\eqref{eq:opinion_compact} to that of continuum dynamics~\eqref{eq:opinion_continuum}, in terms of the bifurcation threshold and emerging equilibria.

\begin{figure*}[!t]
    \centering
        \subfigure[\label{fig:sbm_graphon}A piecewise constant SBM graphon with two blocks.]{
            \raisebox{0.45cm}{
                \includegraphics[width=0.25\textwidth]{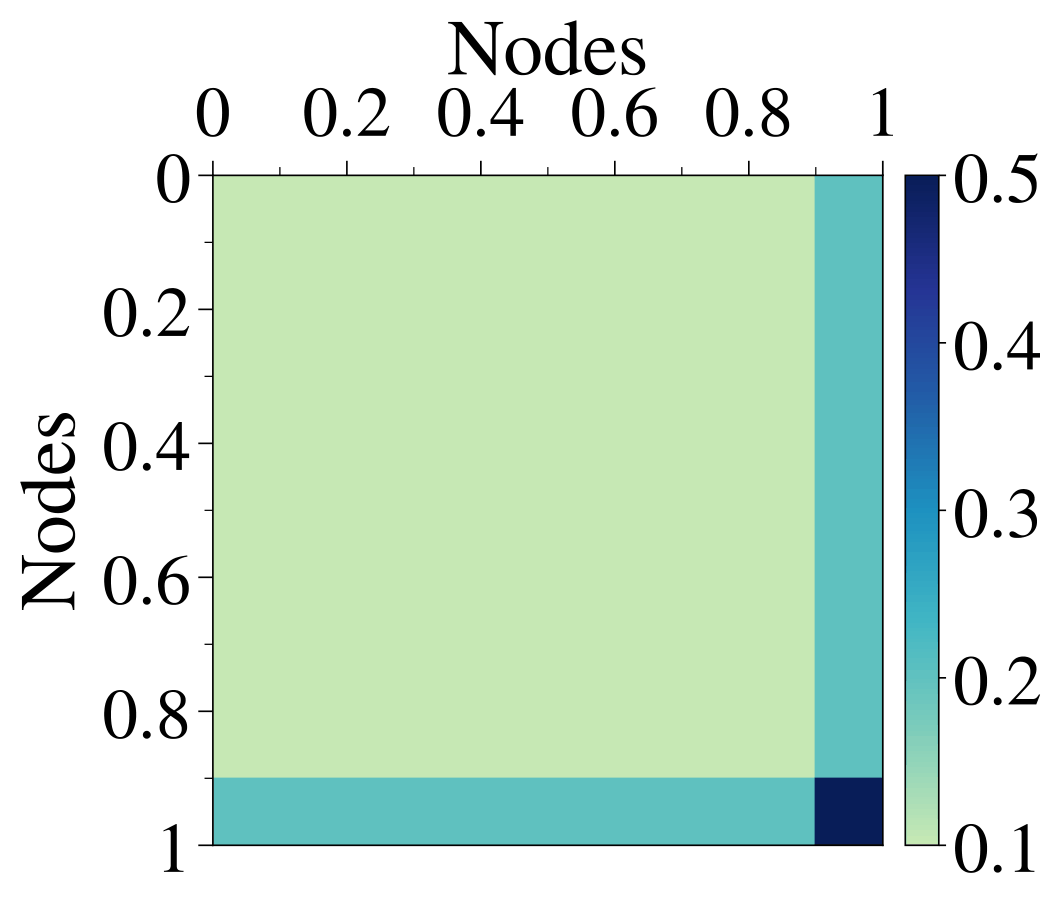}
            }
        } \hfill
        \subfigure[\label{fig:pde_evol}Evolution of continuum dynamics~\eqref{eq:opinion_continuum}. The nodes form two clusters in the end.]{
            ~~\includegraphics[width=0.25\textwidth]{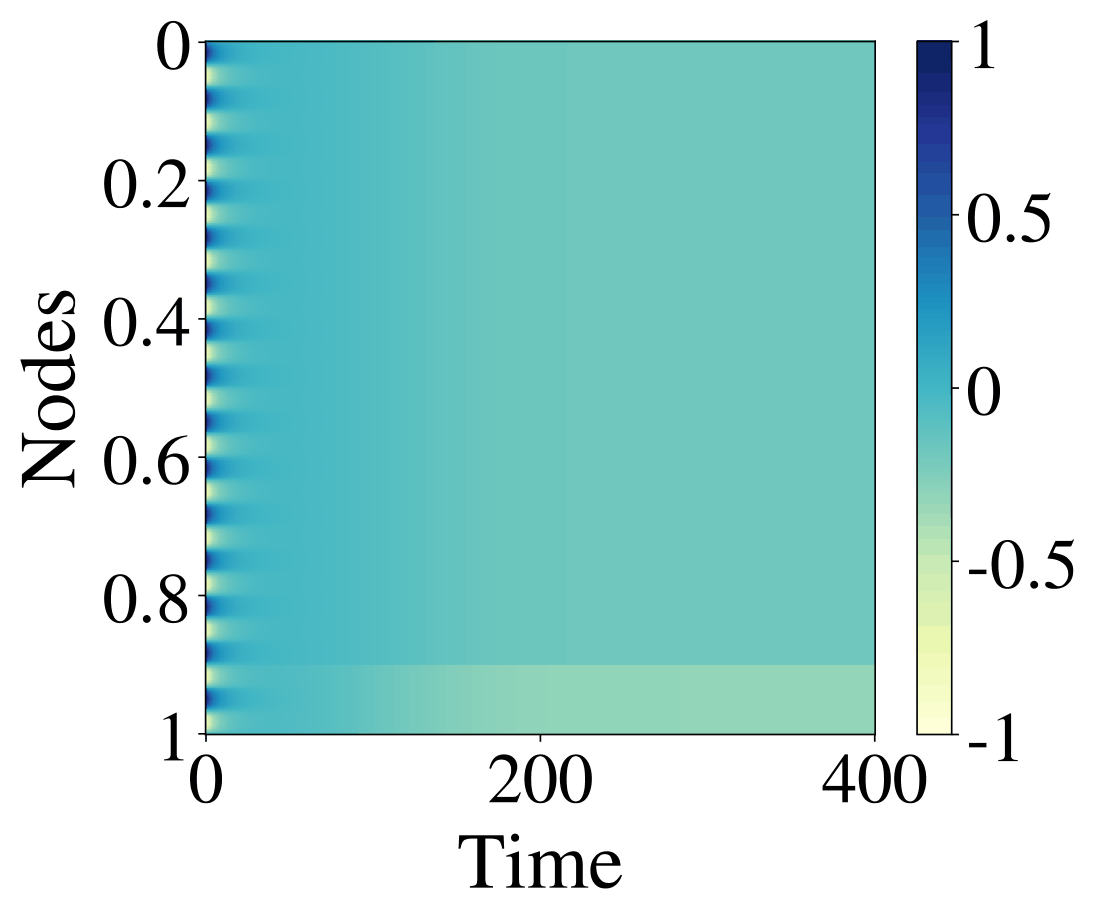}~~
        } \hfill
        \subfigure[\label{fig:pde_sample}Evolution of $500$ nodes in the continuum dynamics shown in~(b), evenly sampled from $\mtci$.]{
            ~~~~\includegraphics[width=0.24\textwidth]{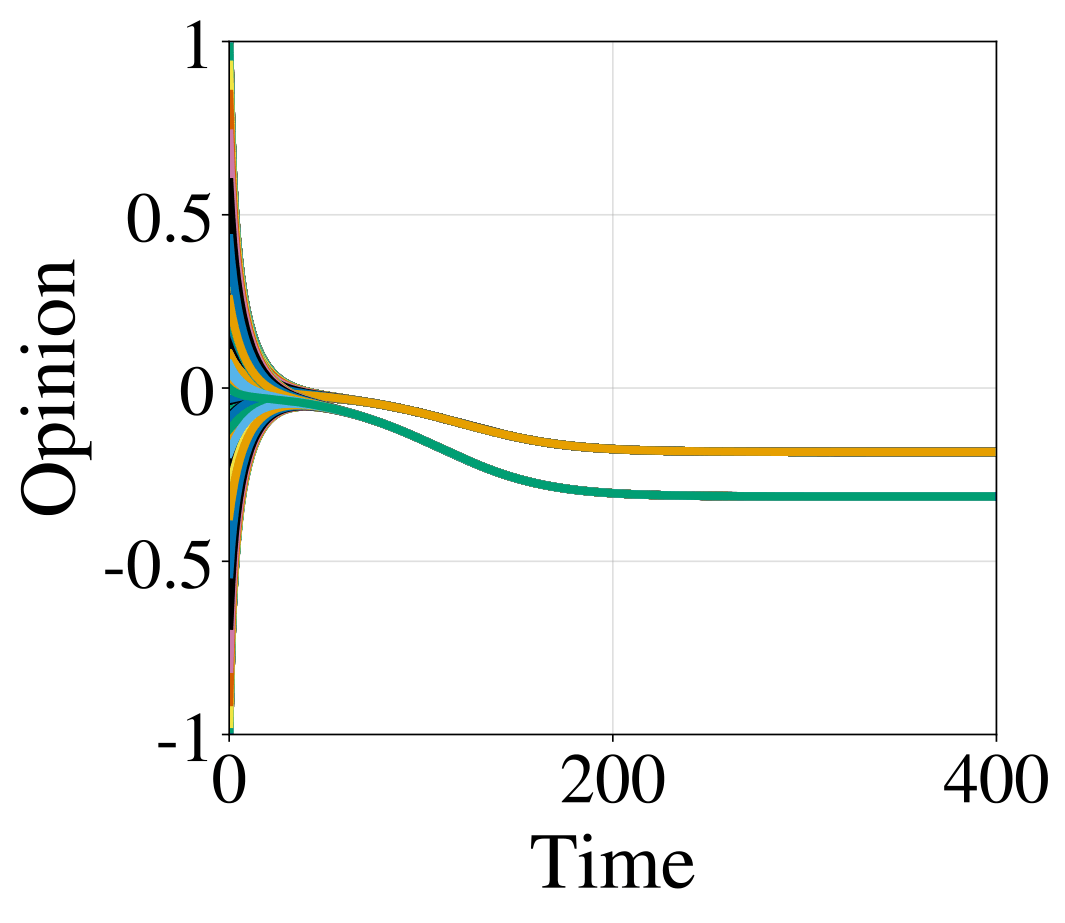}~~~~
        }  \\
        \subfigure[\label{fig:sbm_graph}A realization of the random graph defined by the graphon in~(a). The network has two communities, indicated by blue and red.]{\centering
                ~~~~~~~~~~~\includegraphics[width=0.3\textwidth]{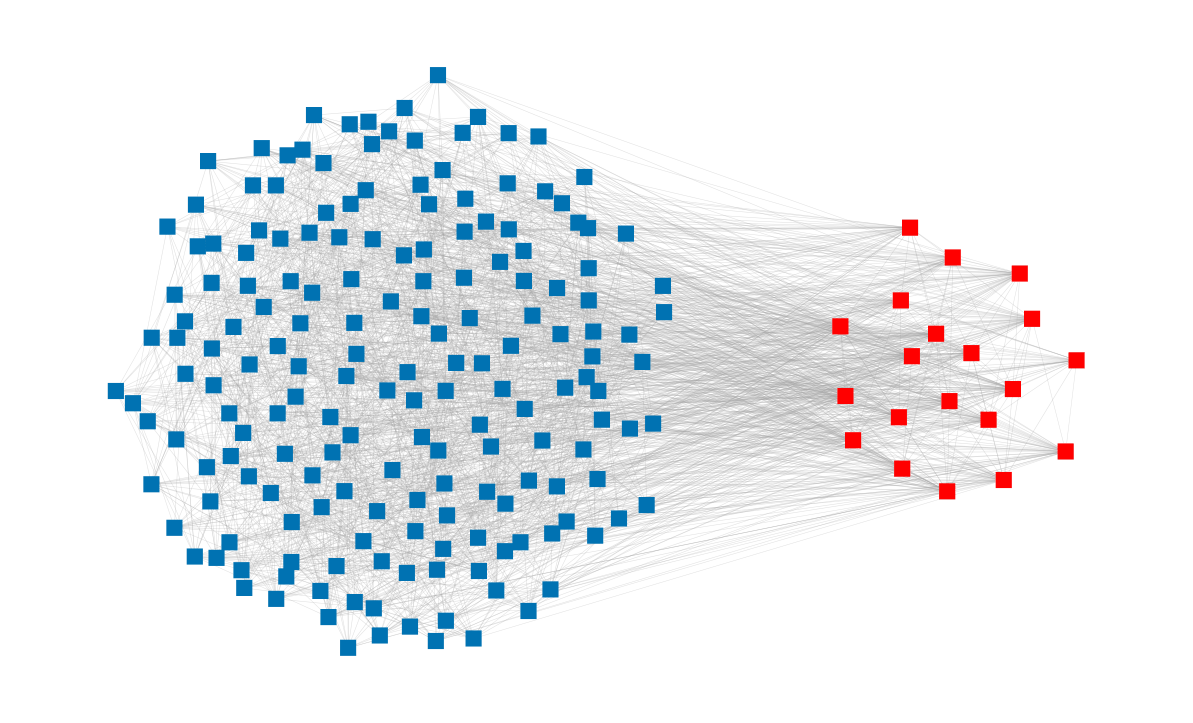} ~~~~~~~~~~~
        }    \hfill
        \subfigure[\label{fig:ode_evol}Dynamics~\eqref{eq:opinion_compact} over the graph given in~(d). Blue and red indicate community labels. Yellow and black dotted lines show the opinion average in each community.]{
            ~~~~~~~~~~~~~~~~~~~ \includegraphics[width=0.24\textwidth]{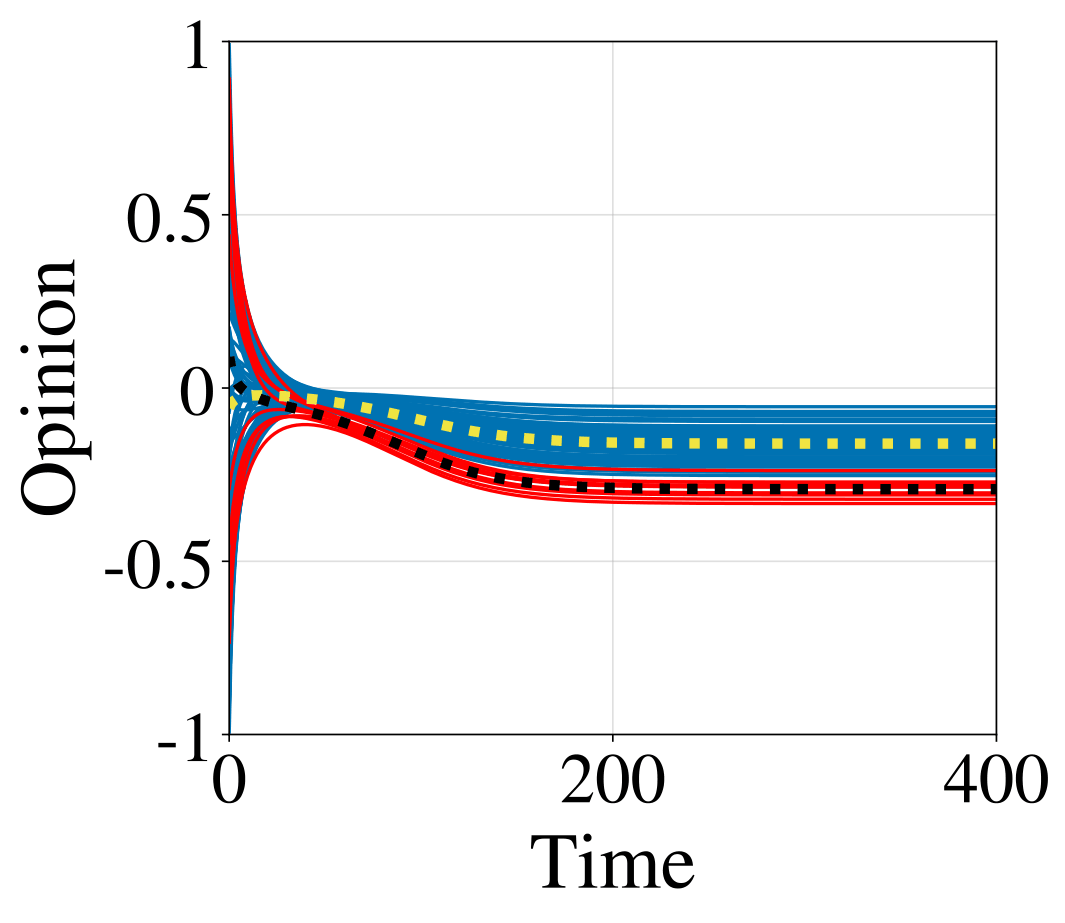}~~~~~~~~~~~~~~~~~~~
        }   
    \caption{\label{fig:pde_and_ode}Illustration of an SBM graphon, the corresponding random graph, and the associated dynamics.}
\end{figure*}

\begin{thm}[Finite-dimensional approximation]\label{thm:approximation}~\\\indent
    Suppose that Assumption~\ref{asmp:graphon_piecewise+positive} holds, graph $\mtcg$ is constructed by $\tx{RG}$ $(\GW, N, \kappa_{N})$, and $\kappa_{N} > c \log N / N$ with $c > (1 / \eps_{W}) \vee 4$.
    Then for system~\eqref{eq:opinion_compact} with $\bfb = 0$, there exists $u_{N}$ such that, with probability $1 - O(N^{-r})$ for some $r > 0$, the origin is a locally exponentially stable equilibrium for $0 < u < u_{N}$.
    The difference between $u_{N}$ and $u^{*}$ given in Theorem~\ref{thm:pitchfork} can be bounded by
    \begin{align}\label{eq:bound_u}
        |u_{N} - u^{*}| = O \Big( \frac{1}{\sqrt{\kappa_{N} N}} \Big) \frac{\gamma (u^{*})^{2}}{\bar{d}}.
    \end{align}
    At $u = u_{N}$, branches of equilibria $\tilde{\bfx}$ of~\eqref{eq:opinion_compact} emerge in a steady-state pitchfork bifurcation off of the origin along a manifold tangent to $\bfv$ that satisfies
    \begin{align}\label{eq:finite_equi_approx}
        \Big \| \bfv - \frac{A \bfv^{\varphi}}{\lambda^{*}_{1} \kappa_{N} \sqrt{N}} \Big \|_{\infty} = O \Big( \frac{1}{\sqrt{N} \log (\kappa_{N} N)} \Big),
    \end{align}
    where $v^{\varphi}_{i}  = \int_{\BN_{i}} \phis(y) dy$, $i \in [N]$. 
\end{thm}
\begin{proof}
    See Appendix~\ref{sec:proof_thm:approximation}.
\end{proof}

\begin{rmk}
    The first result illustrates that the bifurcation threshold of the finite-dimensional system is close to that of the continuum system with high probability.
    Equation~\eqref{eq:finite_equi_approx} further provides a pointwise approximation bound for the opinion vector $\bfv$, which depends on the observed random adjacency matrix and quantities associated to the graphon.
    Since $\bfv$ represents the eigenvector centrality and approximates the equilibria $\tilde{x}$, the pointwise bound is in particular useful here, in contrast to existing average error bounds (e.g.,~\cite{medvedev2014nonlinear,prisant2025opiniona,wang2024final}).
    Deriving a tight bound is left for future investigation.
\end{rmk}

\section{Simulation}\label{sec:simulation}
This section presents numerical experiments illustrating the theoretical results. 
First, we demonstrate the dynamical behaviors of finite-dimensional and continuum dynamics, and the pitchfork bifurcation of the two systems.
Next, an example is provided to show the approximation of eigenvectors of the step graphon and the random graphs.
Finally, we illustrate how the proposed framework can be applied to the design of state-feedback controllers for finite-dimensional dynamics.

To start with, consider an SBM graphon with $W(y, z) = 0.1$ for $0\leq y, z \leq 0.9$, $W(y, z) = 0.5$ for $0.9 < y, z \leq 1$, and $W(y, z) = 0.2$ otherwise, as presented in Fig.~\ref{fig:sbm_graphon}.
The evolution of continuum dynamics~\eqref{eq:opinion_continuum} is shown in Fig.~\ref{fig:pde_evol}, with initial value $g(y) = \sin (30 \pi y)$ and $u = 0.885$. 
The parameters $\bar{d}$, $\alpha$, and $\gamma$ are all set to $1$ in this section.
The trajectories $\theta(y_{i}, t)$ of $500$ nodes in the continuum dynamics are given in Fig.~\ref{fig:pde_sample}, with $y_{1} = 0$, $\dots$, $y_{500} = 1$ evenly sampled from the unit interval~$\mtci$.
The nodes eventually form two clusters corresponding to the two blocks of the graphon.
Now consider a random graph $\mtcg$ generated by $W$ according to Definition~\ref{defn:random_graph} with $\kappa_{N} = 1$.
As shown in Fig.~\ref{fig:sbm_graph}, the network with size $N = 200$ contains two communities.
The trajectories of the agents in finite-dimensional system~\eqref{eq:opinion_compact} are presented in Fig.~\ref{fig:ode_evol}, with initial value $\sin(30\pi(i-1)/(N-1))$ for $1\leq i \leq N$.
It can be observed that agents in the same community have similar opinions in the end.
The final opinions are close to the eigenvector centrality of the network~\cite{bizyaeva2021patterns,xing2024learning}, and can be approximated by those of the continuum system.

\begin{figure*}
    \centering
    \subfigure[\label{fig:bifur_graphon}Pitchfork bifurcation of continuum dynamics~\eqref{eq:opinion_continuum} over the graphon shown in Fig.~\ref{fig:sbm_graphon}.]{
        \qquad\quad \includegraphics[width=0.265\textwidth]{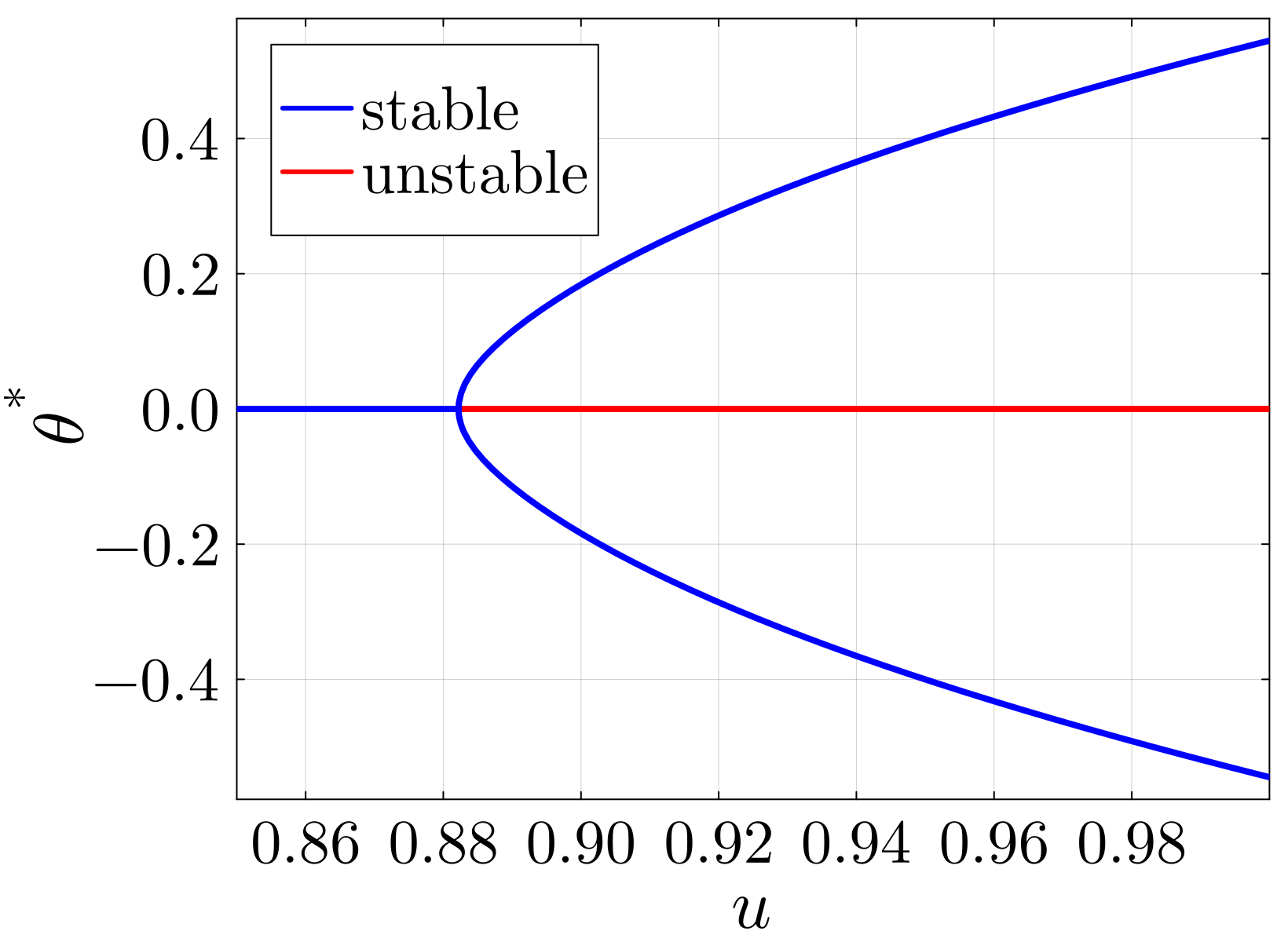} \qquad\quad
        }  
    \hfill
    \subfigure[\label{fig:pitchfork_error}
    The absolute difference between the bifurcation thresholds of the finite-dimensional and continuum systems, with error bars indicating one standard deviation.]{
        \qquad\qquad\qquad~  \includegraphics[width=0.285\textwidth]{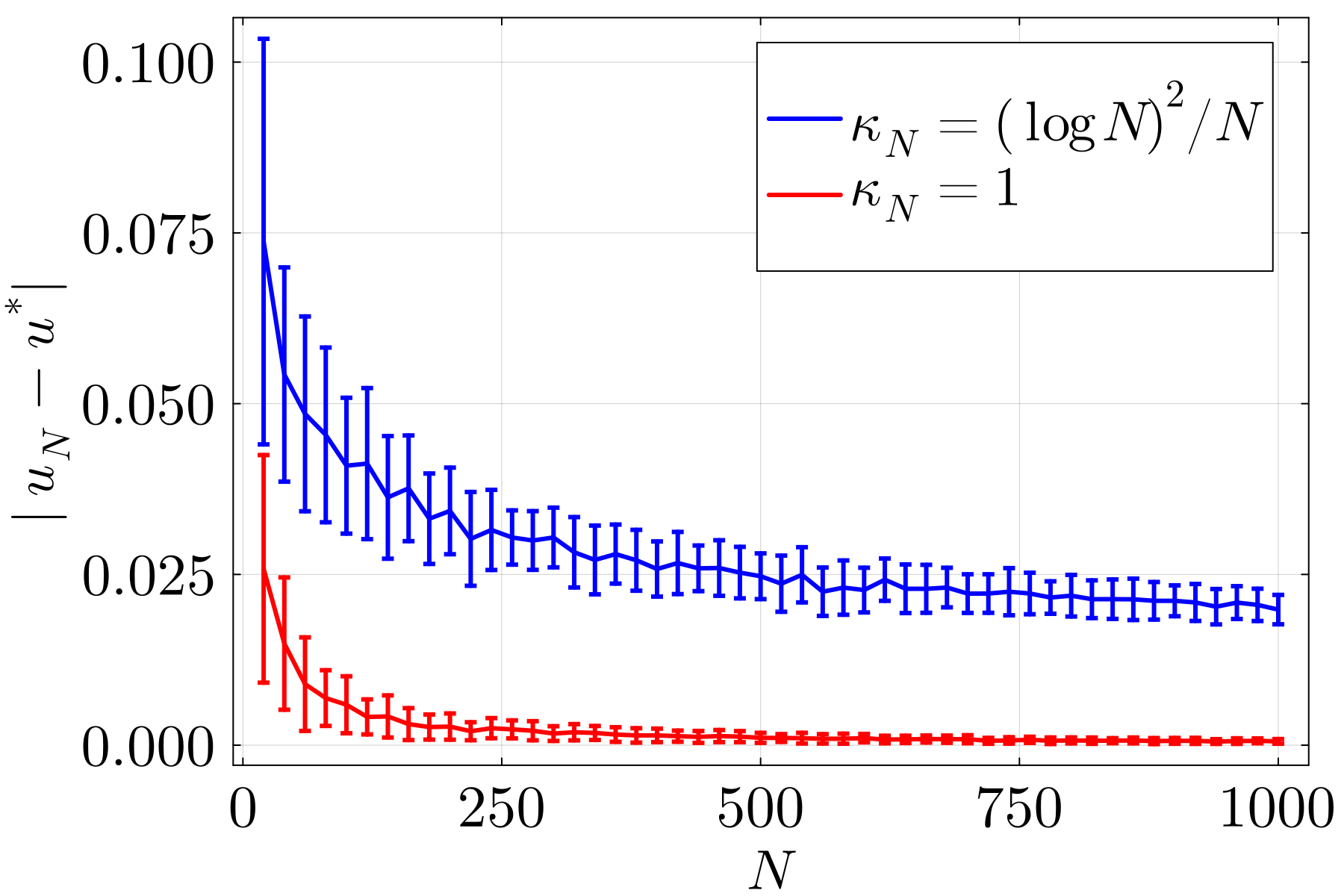} \qquad\qquad\qquad~
        }
    \caption{Pitchfork bifurcation of nonlinear opinion dynamics, computed with the Julia package \texttt{BifurcationKit.jl}~\cite{veltz2020bifurcationkit}.}
\end{figure*}

\begin{figure*}
    \centering
    \subfigure[\label{fig:illust_step_graphon}The step graphon associated with the averaged graph with $N = 15$.]{
        \includegraphics[width=0.25\linewidth]{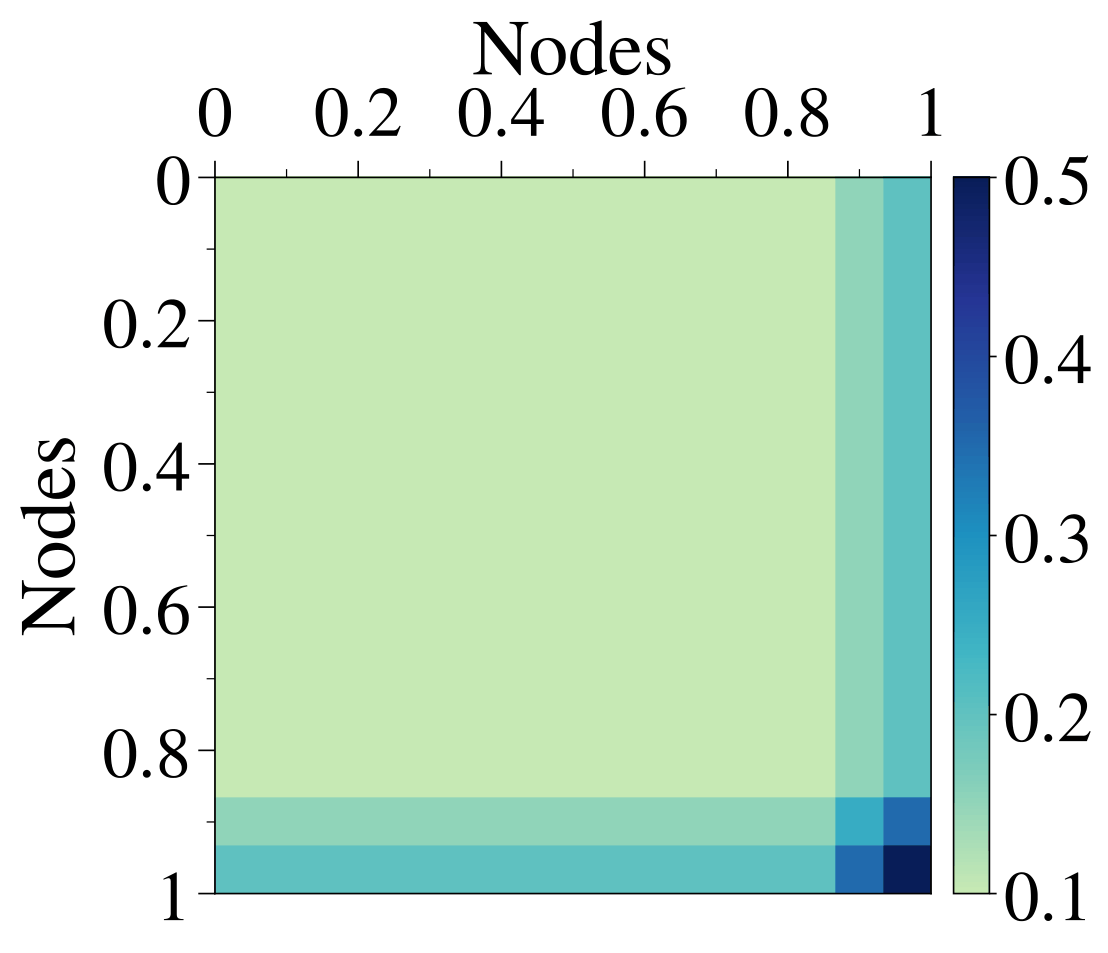}
    }\hfill
    \subfigure[\label{fig:illust_eigenfunction} Principal eigenfunctions of the step graphon and the SBM graphon.]{
        \includegraphics[width=0.24\linewidth]{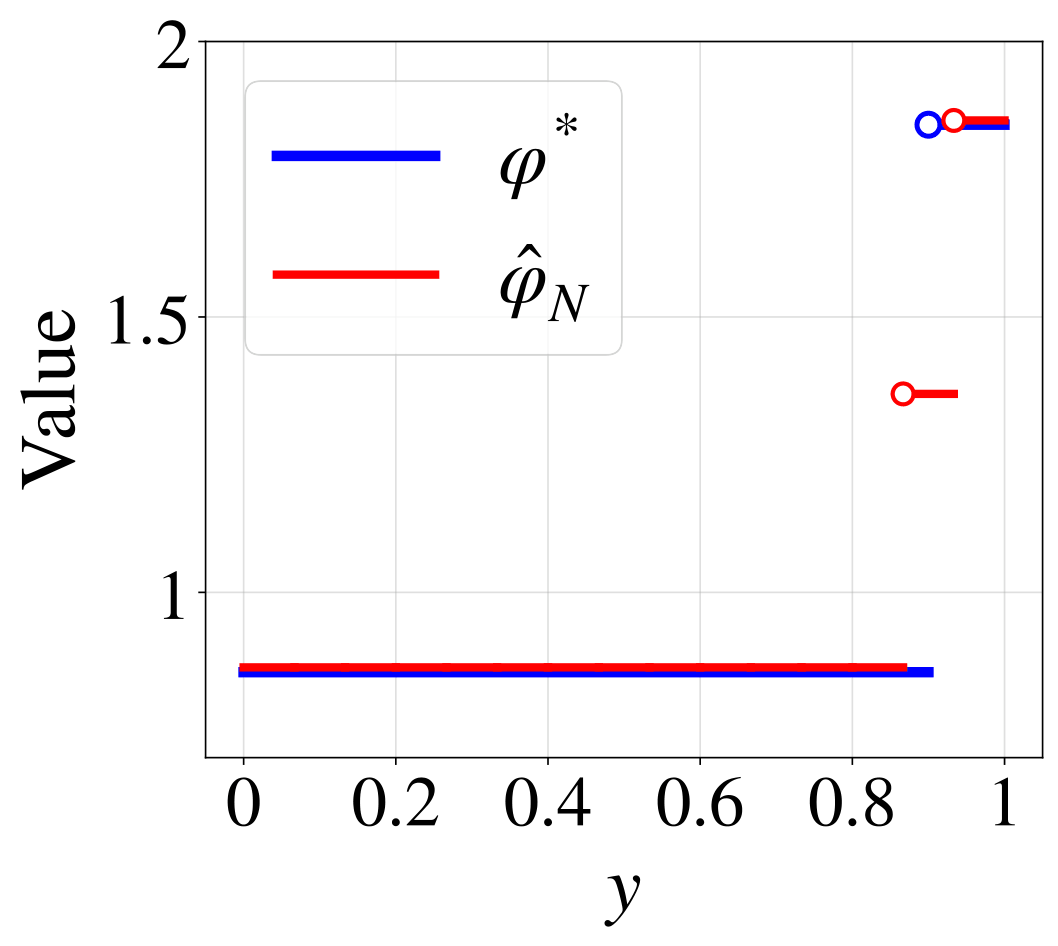}
    }\hfill
    \subfigure[\label{fig:eigen_error}Error between two eigenfunctions.]{
        \includegraphics[width=0.24\linewidth]{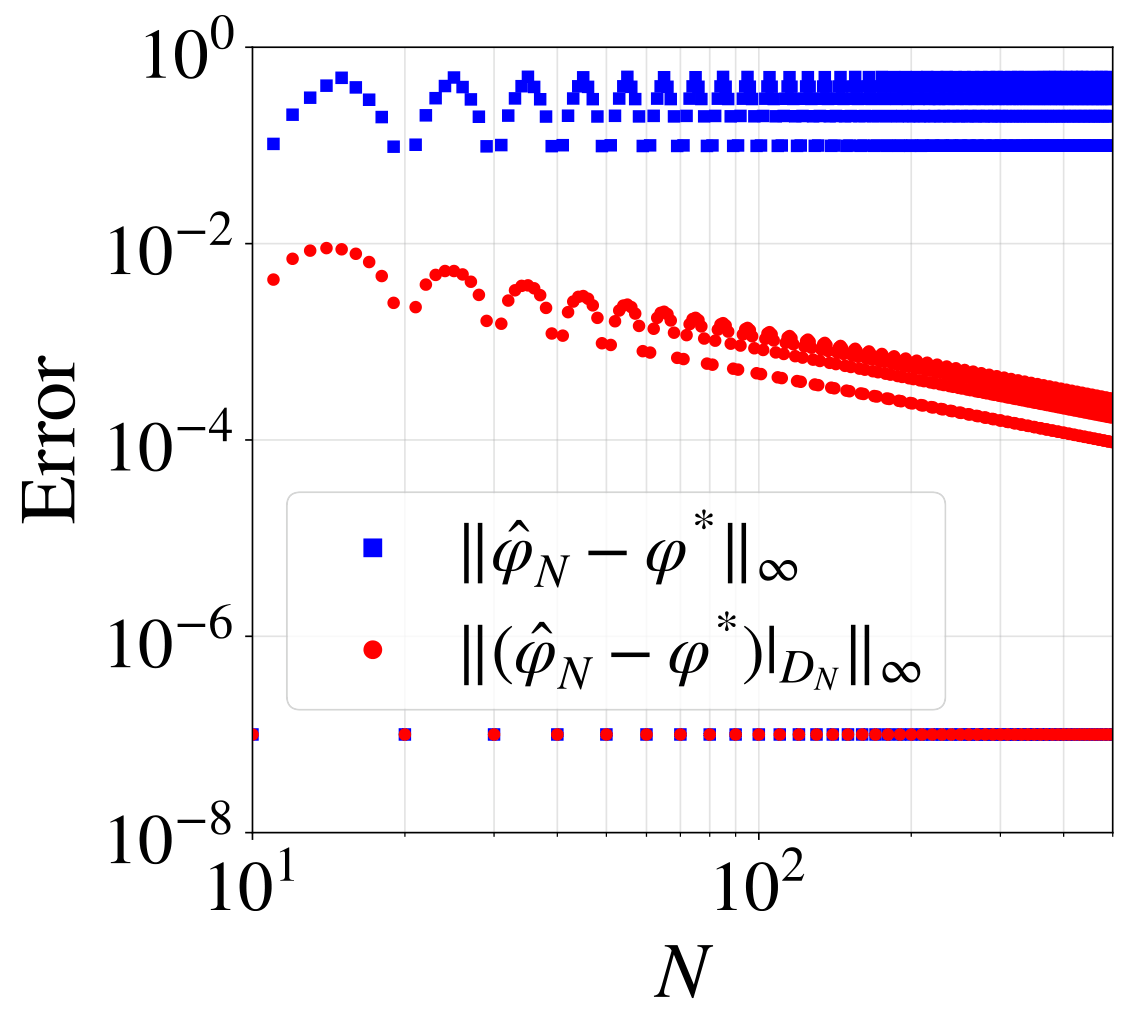}
    }   
    \caption{\label{fig:step_graphon_error} Illustration of a step graphon of the SBM graphon given in Fig.~\ref{fig:sbm_graphon} and the approximation error of eigenvectors.}
\end{figure*}

\begin{figure}
    \centering
    \includegraphics[width=0.55\linewidth]{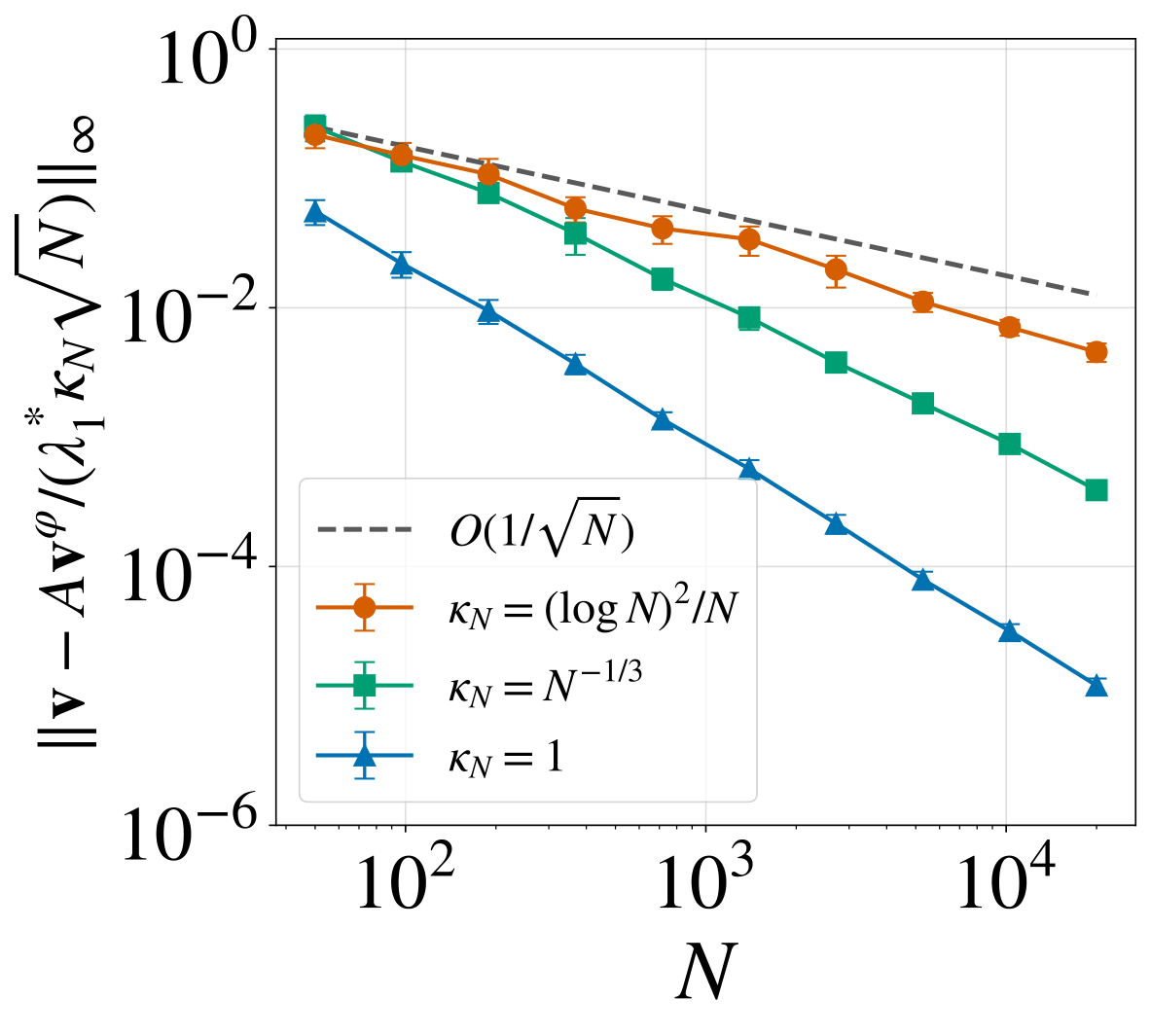}
    \caption{\label{fig:eigen_error_random} Approximation error of the principal eigenvector of random graphs with different $\kappa_{N}$. Error bars indicate one standard deviation.}
\end{figure}

Next we study the pitchfork bifurcation of~\eqref{eq:opinion_continuum} over $\GW$ and~\eqref{eq:opinion_compact} over $\mtcg$.
A pitchfork bifurcation is found for~\eqref{eq:opinion_continuum}, as shown in Fig.~\ref{fig:bifur_graphon}.
To illustrate the concentration error of the bifurcation threshold indicated by Theorem~\ref{thm:approximation}, we sample $50$ graph realizations with $N$ ranging from $20$ to $10^{3}$, and scaling factor $\kappa_{N}$ given by either $(\log N)^{2} / N$ or $1$.
As observed in Fig.~\ref{fig:pitchfork_error}, the error decreases as $N$ grows, and denser graphs have smaller error. 
Now we illustrate the entrywise bounds obtained in Lemma~\ref{lem:TNapproximation}~(ii) and Theorem~\ref{thm:approximation}.
Consider step graphon $\hatWN$ (see~\eqref{eq:step_graphon}) associated with the averaged graph constructed from $W$ according to Definition~\ref{defn:random_graph}~(i), with $N = 15$. 
From Fig.~\ref{fig:illust_step_graphon} we observe that the step graphon consists of three blocks. The first and third blocks correspond to the two blocks of $W$.
The middle block, centered around $0.9$, arises from averaging the distinct values of $W$ on either side of the discontinuity at $0.9$.
This averaging results in a constant concentration error.
The principal eigenfunctions $\phis$ and $\hatphi_{N}$ of the original graphon and the step graphon are shown in Fig.~\ref{fig:illust_eigenfunction}, respectively.
The two functions are close on most of the domain, but $\hatphi_{N}$ has a distinct deviation around $0.9$, which results in a nonvanishing error (Fig.~\ref{fig:eigen_error}).
However, if the interval containing the discontinuity $0.9$ is excluded, the remaining part of $\hatphi_{N}$ converges uniformly to $\phis$.
Fig.~\ref{fig:eigen_error_random} shows that the principal eigenvector of the random graph can be approximated based on~\eqref{eq:finite_equi_approx}.

\begin{figure}
    \centering
    \includegraphics[width=0.48\linewidth]{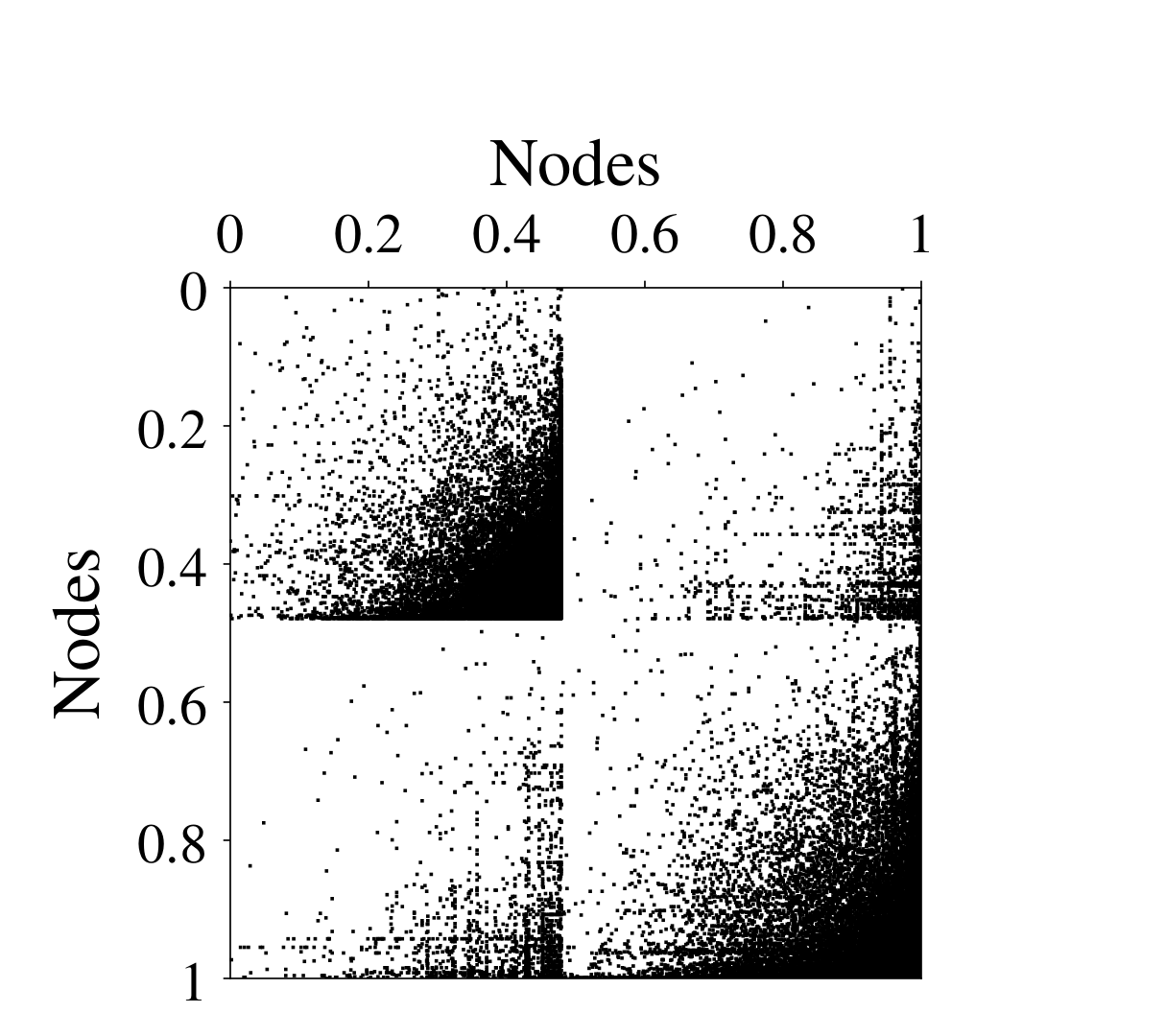}
    \hfill
    \includegraphics[width=0.48\linewidth]{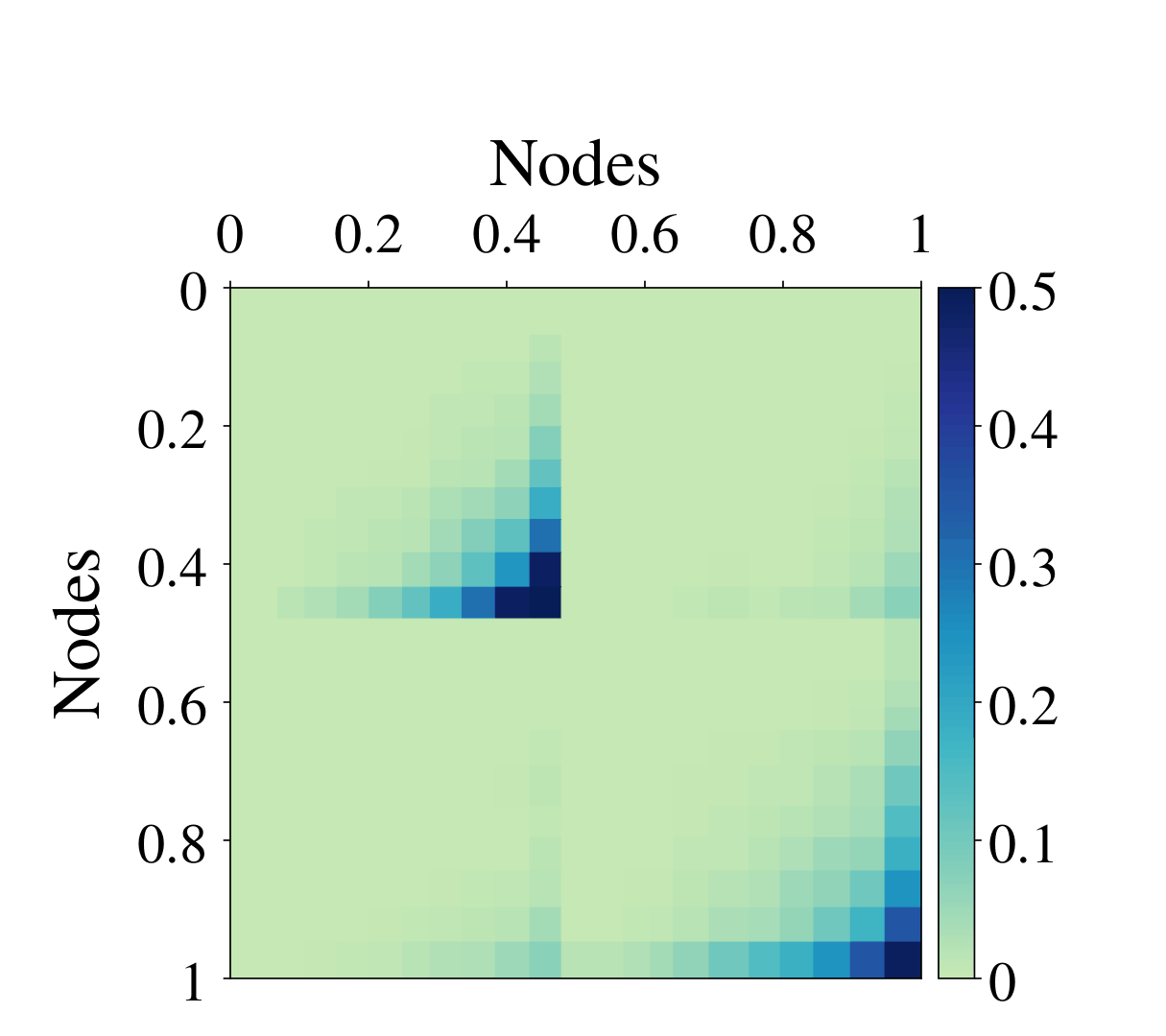}
    \caption{\label{fig:polblogs_graph} The adjacency matrix of the Political Blogs Network and its SBM approximation.}
\end{figure}

\begin{figure*}[!t]
    \centering
    \subfigure[\label{fig:feedback_flow}
        Phase portraits of dynamics over the Political Blog Network (left) and the SBM (right) with equilibria $\bfx^{*}$ and $\bfx^{\prime}$. 
        The black solid lines indicate the projected equilibria of the two systems, respectively obtained from the unfolding of a pitchfork bifurcation given an input in the direction of $\bfv^*$ with the same magnitude, where $\bfv^{*}$ is the eigenvector centrality of the Political Blog Network, and the projection is taken along $\bfv^*$.
        The red dashed lines illustrate the nullcline of feedback law~\eqref{eq:attention_dynamics} with $\tau_{u} = 10^{3}$, $\underline{u} = 0.935$, $\bar{u} = 0.945$, $\varsigma = 2$, and $\tilde{y} = 0.05$.
        Gray arrows show the direction field of the systems.
        Each subfigure shows a trajectory from the initial state with $u(0) = 0.935$ (black circle) to the final state (red square).]{~~~~~~~~~
        \includegraphics[width=0.29\linewidth]{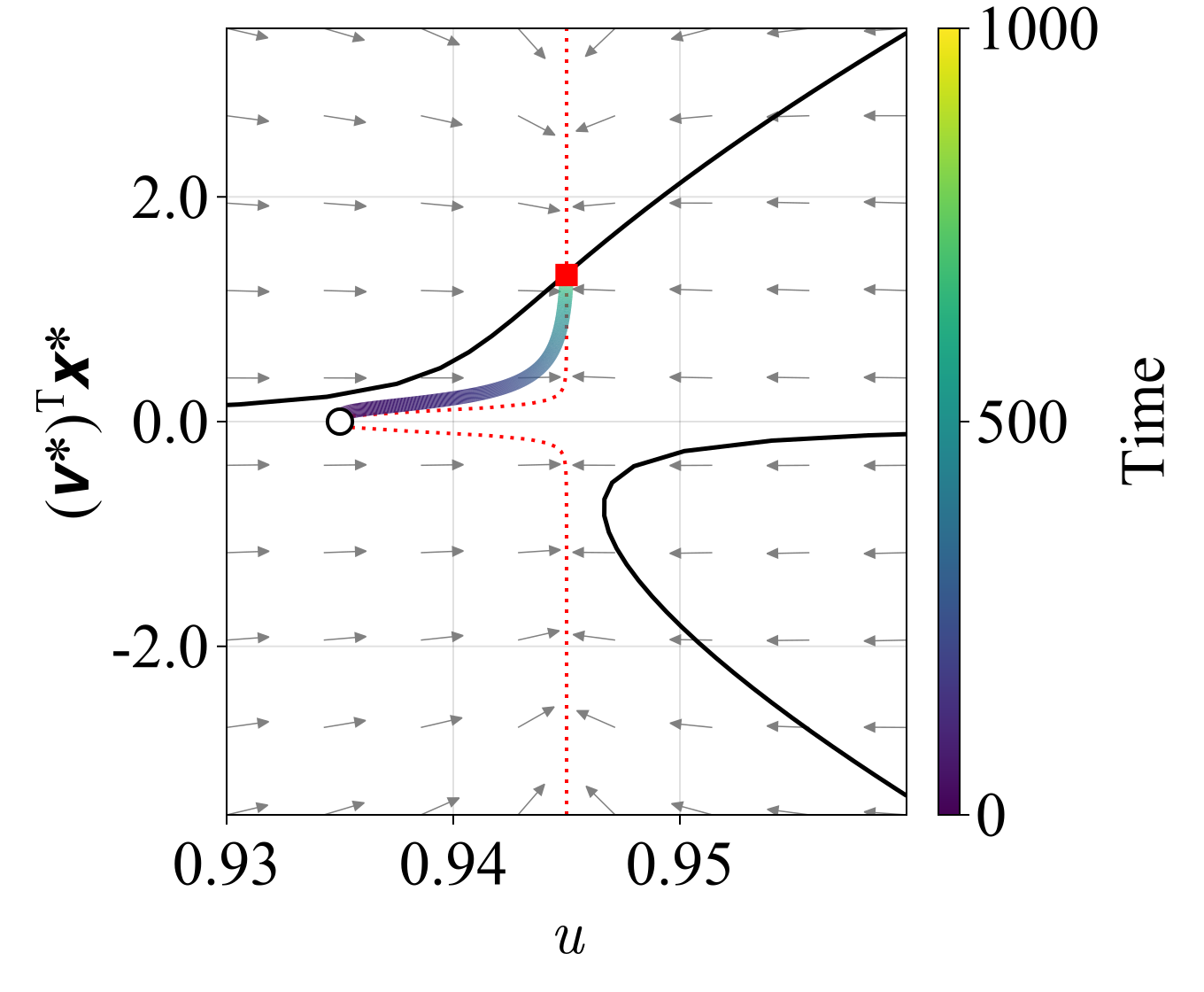}
        \includegraphics[width=0.29\linewidth]{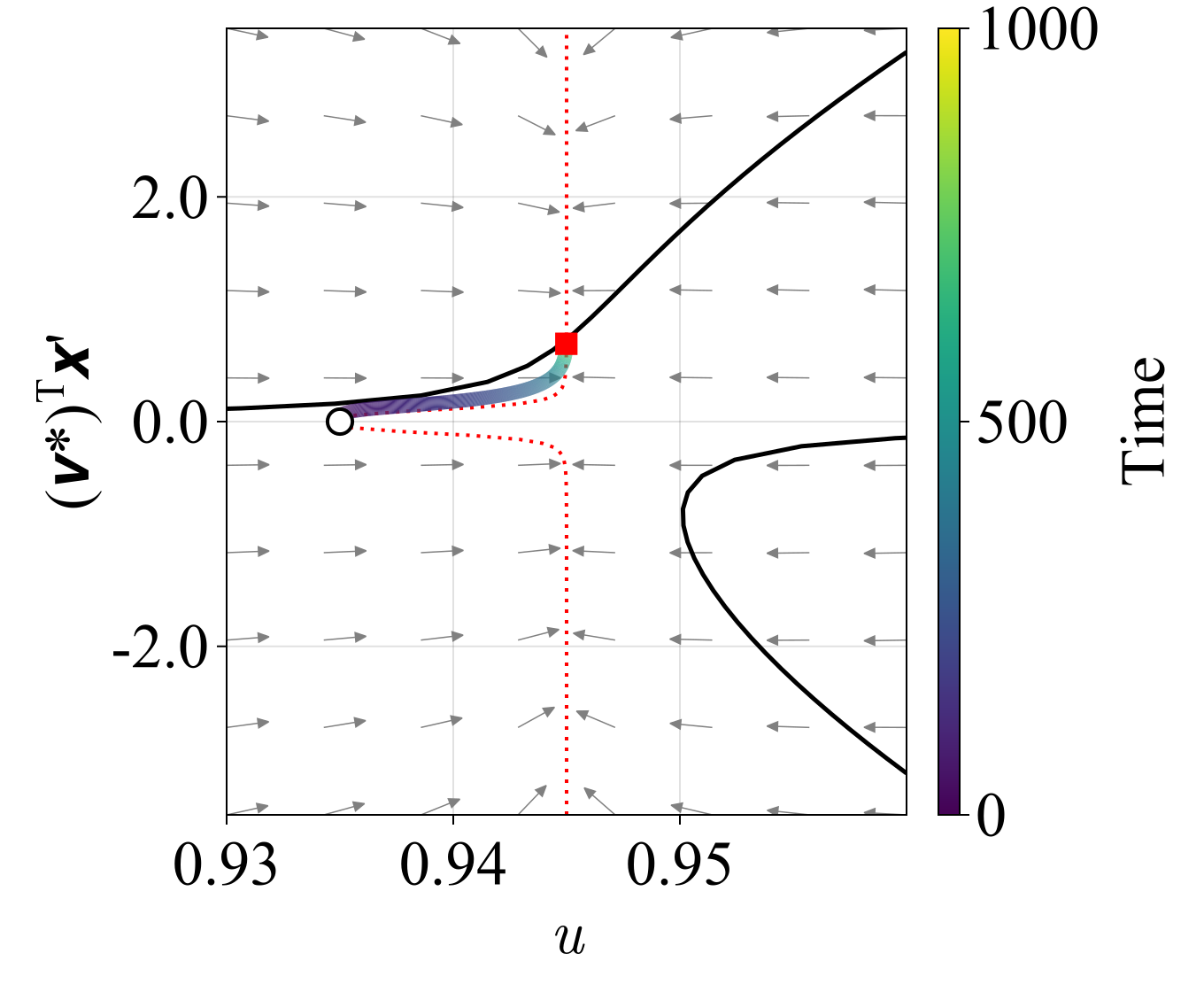}~~~~~~~~~
    }\hfill
    \subfigure[\label{fig:feedback_diff}
        Difference between the equilibria of the systems over the random and averaged graphs defined by the SBM graphon given in Fig.~\ref{fig:sbm_graphon}. The error decreases as the network size grows, with error bars indicating one standard deviation.
    ]{
        \includegraphics[width=0.24\linewidth]{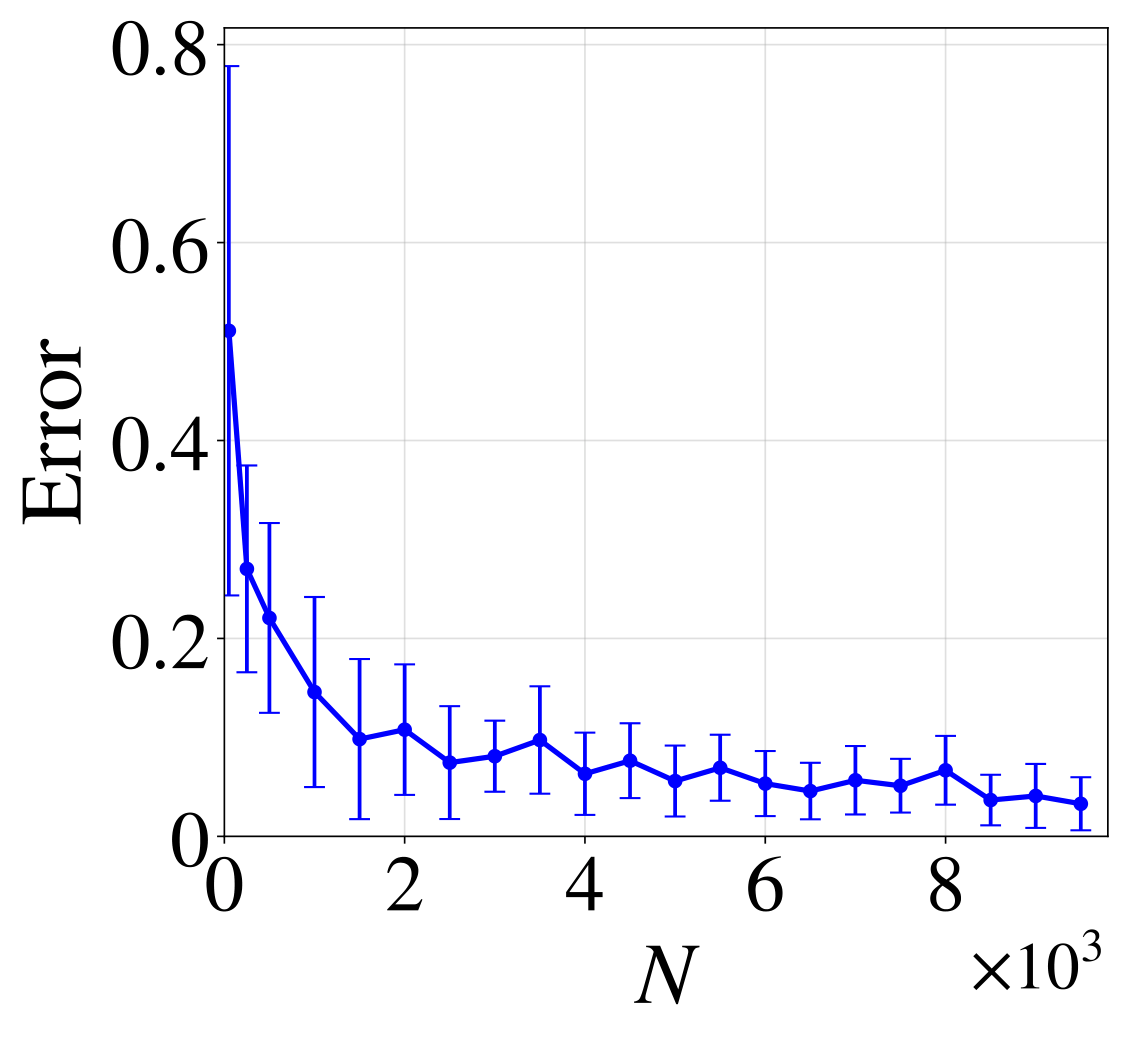}
    }    
    \caption{\label{fig:feedback}Dynamical behaviors of finite-dimensional state-feedback systems over random and averaged graphs.}
\end{figure*}

Finally, we illustrate how the information from the continuum dynamics can help in the design of state-feedback laws.
In the previous part of the paper, the attention parameter $u$ of~\eqref{eq:opinion_compact} is assumed to be fixed.
Now consider a general case, where the attention changes over time and depends on agent opinions.
The attention of agents may increase as they notice their neighbors' opinions become stronger, or it may be strengthened by recommender system mechanisms that highlight opinions from others.
This attention dynamics can be modeled by a state-feedback law~\cite{bizyaeva2022nonlinear}:
\begin{align}\label{eq:attention_dynamics}
    \tau_{u} \dot{u}_i = - u_i + S_{u} \Big( \frac{1}{N \kappa_{N}} \sum_{k = 1}^{N} (a_{ik} x_{k}) ^ 2 \Big),
\end{align}
where $S_{u}(y) = \underline{u} + (\bar{u} - \underline{u}) y ^ \varsigma / (\tilde{y} ^ \varsigma + y ^ \varsigma)$ is the Hill function, with $0 < \underline{u} < u^* < \bar{u}$, $\tilde{y} > 0$, and $\varsigma > 0$.
The~parameters influence the sensitivity and robustness of the dynamics to external inputs~\cite{bizyaeva2022nonlinear}, and can be designed by referring to the continuum system.
For the simulation, the largest connected component of the Political Blogs Network~\cite{adamic2005political} is used, with $1222$ nodes and $16714$ edges (which are directed but considered undirected here).
The network is known to consist of two communities, but unlike the SBM, its nodes have heterogeneous degrees (see Fig.~\ref{fig:polblogs_graph}).
We approximate the network using a degree-corrected SBM~\cite{karrer2011stochastic}, where nodes in each community are divided into $10$ tiers according to the quantiles of the degree distribution.
The link probability between two tier blocks is obtained by dividing the number of edges between the two blocks by the total number of possible edges.
The SBM can be viewed as a finite-dimensional approximation of a graphon.
Fig.~\ref{fig:feedback_flow} shows that the two systems over the real network and the SBM exhibit similar unfolding behaviors.
The parameters of~\eqref{eq:attention_dynamics} are tuned on the SBM, but applying the same feedback law to the original system yields similar asymptotic behavior.
We further run dynamics over the random graph and the averaged graph generated by the previously introduced two-block SBM graphon $W$.
Fig.~\ref{fig:feedback_diff} shows that the difference between the two systems with the same network size and parameter setting decreases as $N$ grows.
This illustrates that investigating continuum dynamics and their finite-dimensional discretizations can facilitate the design of optimization and control strategies for large graphs, which is an important direction for future research.

\section{Conclusion}\label{sec:conclusion}
In this paper we studied bifurcation in nonlinear opinion dynamics over graphons, and derived node-level approximation guarantees for finite graphs. 
We characterized a pitchfork bifurcation and its unfolding for the continuum dynamics, extending existing finite-dimensional results. 
For finite-dimensional dynamics over random graphs, their bifurcation behavior was shown to be approximated by that of the continuum dynamics. 
Future work includes investigating continuum dynamics with antagonistic interactions over signed graphons, with multidimensional opinion spaces, and developing controller design frameworks with analytical guarantees. 

\appendices


\section*{Appendix}
\renewcommand{\thesubsection}{\Alph{subsection}}

\subsection{Proofs for Section~\ref{subsec:wellposedness}}\label{sec:proof_subsec:wellposedness}
This section provides the proofs of Lemma~\ref{lem:graphon_basic_properties} and Theorem~\ref{thm:existence_uniqueness}.

\hspace{1em}\textbf{\emph{Proof of Lemma~\ref{lem:graphon_basic_properties}.}}
To show that the space $(\PCspace, \|\cdot\|_{\infty})$ is Banach, it suffices to show the completeness of the space (i.e., the limit of every Cauchy sequence in $\PCspace$ is also in $\PCspace$)~\cite{conway1994course}. 
Note that, if $\{f_{m}\}_{m \in \NN_{+}} \subset \PCspace$ is Cauchy, the definition of the supremum norm implies that $\{f_{m}\}$ converges uniformly to a limit function $f_{*}$ defined on $\mtci$.
The conclusion $f_{*} \in \PCspace$ follows from an $\eps/3$ argument.
As an illustration, here we show that the right-hand limit of $f_{*}$ at a partition point $\iota_{i}$ exists.
Given $\eps > 0$, the uniform convergence of $\{f_{m}\}$ implies that there exists $M$ such that $|f_{m}(y) - f_{*}(y)| \leq \|f_{m} - f_{*}\|_{\infty} < \eps / 3$ for all $m > M$ and $y \in \mtci$.
For a fixed $m > M$, since $f_{m} \in \PCspace$, $f_{m}(\iota_{i}+)$ exists, which means that there exists $\delta > 0$ such that $|f_{m}(y) - f_{m}(z)| < \eps / 3$ for all $y, z \in (\iota_{i}, \iota_{i} + \delta)$.
Hence, $|f_{*}(y) - f_{*}(z)| \leq |f_{*}(y) - f_{m}(y)| + |f_{m}(y) - f_{m}(z)| + |f_{m}(z) - f_{*}(z)| < \eps$ for all $y, z \in (\iota_{i}, \iota_{i} + \delta)$, implying the existence of $f_{*}(\iota_{i}+)$.

For $f \in L^2(\mtci)$, let $g \Let \TW f$, where $g(y) = \int_{\mtci} \GW(y,z)$ $f(z) dz$. 
Note that $|\GW(y, z) f(z)| \leq |f(z)|$ and $\int_{\mtci} |f(z)| dz \leq \|f\|_2 < \infty$.
So by the dominated convergence theorem, $\lim_{y \to y_{0}} g(y) = \int_{\mtci} \lim_{y \to y_{0}} \GW(y,z) f(z) dz = g(y_{0})$ for all $y_{0} \in \mtci \setminus \{\iota_{1}, \dots, \iota_{k_{W}-1}\}$.
Similarly, $g(\iota_{i} -) = g(\iota_{i})$ for $i = 1, \dots, k_{W} - 1$, and $g(\iota_{j}+)$ exists, $j = 1, \dots, k_{W} - 1$.
That is, $g \in \PCspace$.
Finally, suppose that $\TW \varphi = \lambda \varphi$ with $\lambda \neq 0$ and $\varphi \in L^2(\mtci)$. 
Then $\varphi = (1/\lambda) \TW \varphi \in \PCspace$.
\hfill\QED

The proof of Theorem~\ref{thm:existence_uniqueness} is based on the Banach contractive mapping theorem (see, for example,~\cite[Theorem 3.2]{medvedev2014nonlineara},~\cite[Theorem 1]{prisant2025opiniona}), and it is included here for completeness. 

\hspace{1em}\textbf{\emph{Proof of Theorem~\ref{thm:existence_uniqueness}.}}
For a fixed initial condition $\theta(\cdot, 0)$, denote $g(\cdot) \Let \theta(\cdot, 0)$.
Rewrite~\eqref{eq:opinion_continuum} as the integral equation
\begin{align}\label{eq:integral_eq}
    \theta = \Tint \theta,
\end{align}
where 
\begin{multline*}
    (\Tint \theta)(y,t) \Let g(y) - \bar{d} \int_0^t \theta(y,s) ds \\
    + u \int_0^t S\Big( \alpha \theta(y,s) + \gamma \int_{\mtci} \GW(y,z) \theta(z,s)dz \Big) ds + \int_0^t b(y) ds.
\end{multline*}
Let $\mtcx$ be the space of functions $\theta \in C([0,\tau]; \PCspace)$ with $\theta(\cdot,0) = g(\cdot)$, equipped with the norm $\|\theta\|_{\mtcx} \Let \max_{t\in[0,\tau]} \|\theta(\cdot, t)\|_{\infty}$. 
Then $\Tint\colon \mtcx \to \mtcx$, and for $\theta,\eta \in \mtcx$,
\begin{align*}
    &\|\Tint \theta - \Tint \eta\|_{\mtcx} = \max_{t\in[0,\tau]} \|\Tint \theta(\cdot, t) - \Tint \eta(\cdot, t) \|_{\infty}  \\
    &\leq \max_{t\in[0,\tau]} \Big( \bar{d} \sup_{y\in\mtci} \Big| \int_0^t \theta(y,s) - \eta(y,s) ds \Big| \\
    &\quad\ + u \sup_{y\in\mtci} \Big| \int_0^t \Big(S\Big(\alpha \theta(y,s) + \gamma \int_{\mtci} \GW(y,z)\theta(z,s) dz\Big) \\
    &\quad\ - S\Big(\alpha \eta(y,s) + \gamma \int_{\mtci} \GW(y,z)\eta(z,s) dz\Big) \Big) ds\Big| \Big) \\
    &\leq \max_{t\in[0,\tau]} \Big( \bar{d} t \max_{s\in[0,t]} \|\theta(\cdot,s) - \eta(\cdot,s)\|_{\infty} + u \sup_{y\in\mtci}  \int_0^t \Big| \alpha (\theta(y,s)  \\
    &\quad\ - \eta(y,s)) + \gamma \int_{\mtci} \GW(y,z) (\theta(z,s) - \eta(z,s)) dz  \Big| ds \Big) \\
    &\leq (\bar{d} + u \alpha + u |\gamma|) \tau \|\theta - \eta\|_{\mtcx}.
\end{align*}
Therefore, $\Tint$ is contractive with $\tau = 1/(2 (\bar{d} +u\alpha + u |\gamma|))$. 
From the Banach contractive mapping theorem, there exists a unique solution $\theta \in \mtcx$. 
Iteratively applying the argument to $[k\tau, (k+1)\tau]$ extending the solution to $[0,+\infty)$. 
Furthermore, $\theta$ is continuously differentiable in time, since the integrand in~\eqref{eq:integral_eq} is continuous in time.
\hfill\QED

\subsection{Proofs for Section~\ref{subsec:bifurcation}}\label{sec:proof_subsec:bifurcation}
To prove the results, we first establish the compactness of graphon operator $\TW$ on $\PCspace$. 
Next, we apply a result for positive operators (Proposition~\ref{prop:operator_positive}) to obtain Lemma~\ref{lem:perron}, analogous to Perron--Frobenius theorem for matrices.
Theorem~\ref{thm:perron} then follows from the previous lemma.

We say that a set $\mtcs \subset \PCspace$ is quasi-equicontinuous if for all $\eps>0$ there exists $\delta>0$ such that, for all $f \in \mtcs$ and $y,z\in \mtci_{k}$, $1 \leq k \leq k_{W}$, $|y-z|<\delta$ implies $|f(y) - f(z)| < \eps$. 
The following lemma is a consequence of the Arzela--Ascoli Theorem applied on each interval $\mtci_{k}$.
\begin{lem}\label{lem:quasiequicontinous}\cite[Lemma 2.4]{colao2016existence}
    A set $\mtcs \subset \PCspace$ is relatively compact (i.e., the closure of $\mtcs$ is compact) in $\PCspace$ if and only if $\mtcs$ is bounded and quasi-equicontinuous.
\end{lem}

With the help of the previous lemma, we are able to show that the graphon operator $\TW$ is compact.
\begin{lem}\label{lem:graphon_PCspace_compactness}
    Under Assumption~\ref{asmp:graphon_piecewise+positive}~(i), the graphon operator $\TW \colon \PCspace \to \PCspace$ is a compact linear bounded operator.
\end{lem}
\begin{proof}
    Since the graphon operator is linear and bounded, we only need to show by definition $\TW(\mtcb) \Let \{\TW f: f \in \mtcb\}$ is relatively compact, where $\mtcb = \{f \in \PCspace \colon \|f\|_{\infty} \leq 1\}$ is the unit ball of $\PCspace$. 
    From the definition of a graphon, $\TW(\mtcb)$ is bounded, so from Lemma~\ref{lem:quasiequicontinous} it suffices to show that $\TW(\mtcb)$ is quasi-equicontinuous. 
    For $f \in \TW(\mtcb)$, there exists $g \in \mtcb$ such that $f = \TW g$.
    Then for $y, z \in \mtci_{k}$, $|f(y) - f(z)| = |\int_{\mtci} W(y,s) g(s) d s - \int_{\mtci} W(z,s) g(s) d s| \leq \tx{Lip}_{W} |y - z| \|g\|_{\infty} \leq \tx{Lip}_{W} |y - z|$, from Assumption~\ref{asmp:graphon_piecewise+positive}~(i), and the conclusion follows.
\end{proof}

Then from the Riesz theorem~\cite[Theorem VII.7.1]{conway1994course}, Lemmas~\ref{lem:graphon_compact} and~\ref{lem:graphon_basic_properties}, it follows that
\begin{lem}\label{lem:graphon_PCspace_spectrum}
    The graphon operator $\TW$ on $\PCspace$ has spectrum $\sigma(\TW)$ that consists of $0$ together with at most a countable set of nonzero real eigenvalues of finite multiplicity, and the only possible accumulation point of $\sigma(\TW)$ is $0$.
\end{lem}

Now we introduce the concept of cones in Banach spaces~\cite{deimling1985nonlinear}.
For a real Banach space $\mtcy$, we refer to a closed convex set $\mtck \subset \mtcy$ as a cone if $c\mtck \subset \mtck$ for all $c\geq 0$ and $\mtck \cap (-\mtck) = \{0\}$. 
$\mtck$ is a total cone if $\mtck - \mtck \Let \{f - g \colon f, g \in \mtck\}$ is dense in $\mtcy$. 
Define the dual cone $\mtck^{*} \Let \{ \ell \in \mtcy^{*}: \ell(f) \geq 0 \tx{ on } \mtck\}$, where $\mtcy^{*}$ is the dual space and $\ell \in \mtcy^{*}$ is a bounded linear functional acting on $f$.
To prove Lemma~\ref{lem:perron}, we need the following result implied by Theorem~19.5 of \cite{deimling1985nonlinear}.
\begin{prop}\label{prop:operator_positive}
    Let $\mtcy$ be a Banach space, $\mtck \subset \mtcy$ be a total cone and $T: \mtcy \to \mtcy$ be an operator that is bounded, linear, positive (i.e., $T(\mtck) \subset \mtck$), and compact with $\rho(T) > 0$. Furthermore, for all $f \in \mtck \setminus \{0\}$ there exists $m\in \NN_+$ such that $\ell(T^m f) > 0$ for all $\ell \in \mtck^{*} \setminus \{0\}$.
    Then 
    \begin{enumerate}
        \item $\rho(T)$ is a simple eigenvalue with an eigenvector $f \in \mtck$ such that $\ell(f) > 0$ for all $\ell \in \mtck^{*} \setminus \{0\}$.
        \item $|\lambda| < \rho(T)$ for all $\lambda \neq \rho(T)$ in the spectrum $\sigma(T)$.
    \end{enumerate}
\end{prop}

\hspace{1em}\textbf{\emph{Proof of Lemma~\ref{lem:perron}.}}
Note that the space $\PCspace$ is shown to be Banach in Lemma~\ref{lem:graphon_basic_properties}.
Let $\mtck \Let \{f\in \PCspace \colon f \ge 0\}$.
Then $\mtck$ is a total cone of $\PCspace$ because every $f \in \PCspace$ can be written as $f = (f \vee 0) - (-f \vee 0)$.
From Lemma~\ref{lem:graphon_PCspace_compactness} we know $\TW$ is bounded, linear, and compact.
The assumption of $W \geq 0$ implies that $\TW$ is positive.
From Lemma~\ref{lem:graphon_compact} and Assumption~\ref{asmp:graphon_piecewise+positive}~(ii) it follows that $\rho(\TW) > 0$.
To validate the last condition of Proposition~\ref{prop:operator_positive}, first notice the following facts.
For $f \in \mtck \setminus \{0\}$, there exist $\eps_1 > 0$ and a set $\mtcs \subset \mtci$ with $\mu(\mtcs) > 0$ such that $f(y) \geq \eps_1$ for all $y \in \mtcs$, where $\mu$ is the Lebesgue measure. 
From Assumption~\ref{asmp:graphon_piecewise+positive}~(ii), there exist $\eps_2 > 0$ and $m > 0$ such that $\GW^{\circ m} \geq \eps_2$, so
\begin{multline*}
    (\TW^m f)(y) = \int_{\mtci} \GW^{\circ m}(y,z) f(z) dz \\
    \geq \int_{\mtcs} \GW^{\circ m}(y,z) \eps_1 dz \geq \int_{\mtcs} \eps_2 \eps_1 dz = \eps_1\eps_2 \mu(\mtcs) > 0.
\end{multline*}
This implies $\inf_{\mtci} \TW^m f > 0$.
Then it suffices to show that $\ell(\TW^{m} f) > 0$ for all $\ell \in \mtck^{*} \setminus \{0\}$.

Denote the all-ones function on $\mtci$ by $1_{\mtci}$, i.e., $1_{\mtci}(y) \equiv 1$ for all $y \in \mtci$.
For any $g \in \PCspace$, $\|g\|_{\infty} 1_{\mtci} \pm g \geq 0$.
Then for all $\ell \in \mtck^{*} \setminus \{0\}$, it holds that $\ell(\|g\|_{\infty} 1_{\mtci} \pm g) \geq 0$, and hence $|\ell(g)| \leq \|g\|_{\infty} \ell(1_{\mtci})$.
As a result, $\ell(1_{\mtci}) > 0$. 
Otherwise, $|\ell(g)| = 0$ for all $g \in \mtck \subset \PCspace$, which is a contradiction.
Then for $g$ with $c = \inf_{\mtci} g > 0$, $g - c 1_{\mtci} \in \mtck$, and $\ell(g) \geq c \ell(1_{\mtci}) > 0$.

It follows from this observation that $\ell(\TW^{m} f) > 0$ for all $f \in \mtck \setminus \{0\}$ and $\ell \in \mtck^{*} \setminus \{0\}$.
Therefore, by Proposition~\ref{prop:operator_positive}, $\rho(\TW)$ is a simple eigenvalue with an eigenvector $\phis \geq 0$, and $|\lambda| < \rho(\TW)$ for every other $\lambda \in \sigma(\TW)$.
Furthermore, since $\TW^{m} \phis = (\rho(\TW))^{m} \phis$, $\inf_{\mtci} \phis = \inf_{\mtci} (\TW^{m} \phis) / {(\rho(\TW))}^{m} > 0$.
From Lemma~\ref{lem:graphon_basic_properties} and $\PCspace \subset L^{2}(\mtci)$, the same conclusions hold for $\TW$ on $L^{2}(\mtci)$. 
\hfill\QED

Now we are able to prove Theorem~\ref{thm:perron} using Lemma~\ref{lem:perron}.

\hspace{1em}\textbf{\emph{Proof of Theorem~\ref{thm:perron}.}}
From Lemma~\ref{lem:perron}, $\lambda_1(\TW) = \rho(\TW)$ $ > 0$ is a simple eigenvalue with an eigenfunction $\phis$ with $\inf_{\mtci} \phis > 0$.
Moreover, it holds that $\lambda_1(\TW) > |\lambda_{k}(\TW)|$ for all other eigenvalues with $k \geq 2$.
Now notice that $\TtW = (u\alpha - \bar{d}) I + u \gamma \TW$, implying $\lambda_1(\TtW) = (u\alpha - \bar{d}) + u \gamma \lambda_1(\TW) > (u\alpha - \bar{d}) + u \gamma \lambda_{k}(\TW) = \lambda_k(\TtW)$ for all $k \geq 2$, and the conclusion follows. \hfill\QED

\hspace{1em}\textbf{\emph{Proof of Theorem~\ref{thm:pitchfork}.}}
The local exponential stability of $g_{0}$ for $0 < u < u^{*}$ follows from Theorem~\ref{thm:perron}.
We conduct the Lyapunov--Schmidt reduction~\cite[Chapter VII]{golubitsky1985singularities} to demonstrate the pitchfork bifurcation of the continuum dynamics~\eqref{eq:opinion_continuum}, working with $\TtW$ on $\PCspace$.
Note that for $u$ sufficiently close to $u^{*} = \bar{d} / (\alpha + \gamma \lambda_{1}(\TW))$ $< \bar{d} / \alpha$, $u \alpha - \bar{d} \not = 0$.

By Lemma~\ref{lem:graphon_PCspace_compactness} and the Fredholm alternative~\cite[Theorem~VII.7.9]{conway1994course}, $\dim \ker \TtW$ is finite, $\range \TtW$ is closed, and $\codim \range \TtW = \dim \ker \TtW$ (i.e., the Fredholm index is zero).
Theorem~\ref{thm:perron} guarantees that $\TtW$ with $u=u^*$ has a simple zero eigenvalue (which is the largest eigenvalue) with unit eigenfunction $\phis \in \PCspace$. 
Thus, $\dim \ker \TtW = \codim \range \TtW = 1$.
Define $\ell_{\varphi}(g) \Let \int_{\mtci} \phis(y) g(y) dy$ with $\|\phis\|_{2} = 1$ for $g \in \PCspace$, and $\ell_{\varphi}$ is a bounded linear functional on $\PCspace$.
Since $\TtW$ is self-adjoint on $L^{2}(\mtci)$, $\ell_{\varphi}(\TtW g) = 0$, implying $\range \TtW \subset \ker \ell_{\varphi}$.
Both sets are closed codimension-1 subspaces of $\PCspace$, so $\range \TtW = \ker \ell_{\varphi}$.

We now apply the Lyapunov--Schmidt reduction to $\Phi(g, u)=0$ given in~\eqref{eq:bigphi} near $(0,u^*)$, where $g \in \PCspace$.
For $\TtW\colon \PCspace \to \PCspace$, we have the decomposition $\mtsx = \mtsy = \PCspace = \ker \TtW \oplus \range \TtW$. 
Let $\mtcm \Let \range \TtW$ and $\mtcn \Let \ker \TtW$.
Split $\Phi(g ,u)=0$ into a pair of equations
\begin{equation*}
    \begin{aligned}
        E\Phi(g ,u) &=0,\\
        (I-E)\Phi(g ,u) &=0,
    \end{aligned}
\end{equation*}
where $E\colon \mtsy \to \mtcm$ is defined as $E \Let I - \ell_{\varphi}(\cdot) \phis$, with $\|\phis\|_{2} = 1$.
Let $g =\xi + \eta$, where $\xi \in \mtcn$ and $\eta \in \mtcm$. 
So we can write $F(\xi, \eta, u) \Let E \Phi(\xi + \eta, u)$. 
The differential of $F$ with respect to $\eta$ at the origin is $E\TtW = \TtW$. 
In addition, $\TtW\colon \mtcm \to \mtcm$ is invertible because $\mtcm$ is closed. 
Hence, the implicit function theorem guarantees $\eta$ as a smooth function of $\xi$ and $u$, i.e., $\eta = \eta(\xi, u)$ such that $E \Phi(\xi + \eta(\xi,u), u) \equiv 0$.

Now use $\phis$ as the basis for $\mtcn$, and define 
\begin{align*}
    \tilde{f}(x,u) &\Let \ell_{\varphi}( (I-E) \Phi(x \phis + \eta(x \phis,u), u)) \\
    &= \ell_{\varphi}(\Phi(x \phis + \eta(x \phis,u), u)).
\end{align*}

Compute the derivatives of $\tilde{f}$, with $\tilde{f}(0, u^*) = \tilde{f}_x(0, u^*) = 0$, as follows. 
Since $\Phi(g ,u)$ is odd with respect to $g$, $(d^2 \Phi)_{0,u} = \Phi_{u} = 0$. 
So $\tilde{f}_{xx} = \tilde{f}_{u} = 0$ at $(0, u^*)$, and we only need to calculate $\tilde{f}_{xxx} = \ell_{\varphi}(d^3 \Phi(\phis,\phis,\phis))$ and $\tilde{f}_{ux} = \ell_{\varphi}(d\Phi_{u} \cdot \phis)$. 
Define $L = \alpha I + \gamma T_W$. Note at $(0,u^*)$
\begin{align*}
     &d^3 \Phi(g_1,g _2,g _3) = \frac{\partial}{\partial t_1}  \frac{\partial}{\partial t_2} \frac{\partial}{\partial t_3} \Phi(t_1 g _1 + t_2 g _2 + t_3 g _3) \Big|_{t=0} \\
     &= \frac{\partial}{\partial t_1}  \frac{\partial}{\partial t_2} \big(-\bar{d} g _3 + u^* (L g _3) S^{\prime}(L(t_1 g _1 + t_2 g _2 + t_3 g _3)) \big) \Big|_{t=0} \\
     &= u^* (L g _1) (L g _2) (L g _3) S^{\prime\prime\prime}(0), \\
     &d^3 \Phi(\phis,\phis,\phis) = u^* S^{\prime\prime\prime}(0) ((\alpha + \gamma \lambda_{1}(\TW) )\phis)^3\\
     &= -2 u^* ((\alpha + \gamma \lambda_{1}(\TW)) \phis)^3 = - 2 \bar{d} (\alpha + \gamma \lambda_{1}(\TW))^{2} (\phis)^3 ,\\
     &\tilde{f}_{xxx} = - 2 \bar{d} (\alpha + \gamma \lambda_{1}(\TW))^{2} \int_{\mtci} (\phis)^{4} dy < 0.
\end{align*} 
In addition, $d\Phi_{u}\cdot \phis = S^{\prime}(0) L \phis = (\alpha + \gamma \lambda_{1}(\TW)) \phis$, so $\tilde{f}_{ux} = (\alpha + \gamma \lambda_{1}(\TW)) \int_{\mtci} (\phis)^{2} dy > 0$. 
Therefore, the system undergoes a supercritical pitchfork bifurcation. 
Finally, $\phis > 0$ implies that $\tilde{g}$ has constant sign for sufficiently small $|u-u^*|$ since the center manifold of the bifurcation is approximated to first order by the span of $\phis$. 
\hfill\QED

\subsection{Proof of Theorem~\ref{thm:unfolding}}\label{sec:proof_thm:unfolding}
Let $B = \|b\|_{\infty} > 0$ and $\psi_b(y) = b(y)/B \neq 0$. 
To compute a Lyapunov--Schmidt reduction of~\eqref{eq:bigphi_b} around the bifurcation point $(g, u, B) = (0,u^*,0)$, in addition to the terms computed in the proof of Theorem~\ref{thm:pitchfork}, we must compute the term $g_b = \ell_{\varphi}(\Phi^b_B) = \ell_{\varphi}(\psi_b)$.
Note that $\Phi_{Bx}^b = 0$. 
All other low order terms in a Lyapunov--Schmidt reduction expansion coincide with those computed in the proof of Theorem~\ref{thm:pitchfork}. 
The theorem statement follows by the mapping of the computed expansion to the universal unfolding of a pitchfork bifurcation normal form \cite[Section I.1]{golubitsky1985singularities}. 
\hfill\QED

\subsection{Proof of Lemma~\ref{lem:TNapproximation}}\label{sec:proof_lem:TNapproximation}
\textbf{\emph{Proof of~(i).}} For $f \in L^2(\mtci)$ with $\|f\|_{2} = 1$, compute
\begin{align}\notag
    &\quad\ \|(\hatTWN - \TW) f\|_2^2 \\\notag
    &= \int_{\mtci} \Big( \int_{\mtci} (\hatWN(y,z) - \GW(y,z)) f(z) dz \Big)^2 dy \\\notag
    &\leq \int_{\mtci} \Big( \int_{\mtci} (\hatWN(y,z) - \GW(y,z))^2 dz \Big) \Big( \int_{\mtci} f(z)^2 dz \Big) dy \\\notag
    &= \sum_{i=1}^{N} \sum_{j=1}^{N} \int_{\BN_{i} \times \BN_{j}} (\hatWN(y,z) - \GW(y,z))^2 dz dy \\ \notag
    &= \Big( \sum_{(i,j) \in \mtcs} + \sum_{(i,j) \in ([N] \times [N]) \setminus \mtcs} \Big) \\\label{eq:TN_TW_diff}
    &\quad\ \int_{\BN_{i} \times \BN_{j}} (\hatWN(y,z) - \GW(y,z))^2 dz dy,
\end{align}
where the inequality follows from the H{\"o}lder inequality, and in the last equation $\mtcs \Let \{(i,j) \in [N] \times [N]\colon \tx{at least}$ $\tx{one of } \BN_{i} \tx{ and } \BN_{j} \tx{ is not a subset of } \mtci_{k}, \forall k \in [k_W]\}$.
Note that $|\mtcs| \leq 2 k_W N$. In addition, for $(i,j) \notin \mtcs$, $\BN_{i} \times \BN_{j} \subset \mtci_{k} \times \mtci_{q}$ for some $k,q \in [k_W]$, where $\mtci_{k}$ is given in Assumption~\ref{asmp:graphon_piecewise+positive}~(i).
Hence, for any $(y,z) \in \BN_{i} \times \BN_{j}$ it follows from Assumption~\ref{asmp:graphon_piecewise+positive}~(i) that
\begin{align}\notag
    &\quad\ |\hatWN(y,z) - \GW(y,z)|\\\notag
    &= \Big| N^2 \int_{\BN_{i} \times \BN_{j}} (\GW(w_1, w_2) - \GW(y,z)) dw_1 dw_2  \Big| \\\notag 
    &\leq N^2 \int_{\BN_{i} \times \BN_{j}} |\GW(w_1, w_2) - \GW(y,z)| dw_1 dw_2 \leq \frac{2\tx{Lip}_{W}}{N}.
\end{align}
Thus, we have that
\begin{align*}
    \eqref{eq:TN_TW_diff} &\leq \Big( 2 k_{W} N \frac{1}{N^2} + N^2 \int_{\BN_{i} \times \BN_{j}} \Big( \frac{4\tx{Lip}_{W}^2}{N^2} \Big) dz dy \Big) \\
    &= \frac{2k_{W} + 4 \tx{Lip}_{W}^2 / N}{N} \leq \frac{2k_{W} + 4 \tx{Lip}_{W}^{2}}{N},
\end{align*}
and $\|\hatTWN - \TW\|_2 \leq \dfrac{\sqrt{2k_{W} + 4 \tx{Lip}_{W}^2}}{\sqrt{N}} \teL c_{W}/\sqrt{N}$.
\QED

To prove~(ii), we first use the following variant of the Davis--Kahan theorem 
to bound the perturbation of linear operators in $L^{2}$-norm (see e.g.,~\cite[Appendix B, Lemma 8]{avella2018centrality}).
\begin{prop}\label{prop:perturbation}
    Consider two linear integral operators $T^{*}$ and $\hat{T}$ on $L^{2}(\mtci)$, with ordered eigenvalues $\{\lambda^{*}_{k}\}_{k \geq 1}$, $\{\hat{\lambda}_{k}\}_{k \geq 1}$. 
    Let $\phis$ and $\hat{\varphi}$ be the unit eigenfunctions associated with the dominant eigenvalues $\lambda^{*}_{1}$ and $\hat{\lambda}_{1}$, and suppose that $|\lambda^{*}_{1} - \lambda^{*}_{2}| > |\hat{\lambda}_{1} - \lambda^{*}_{1}|$.
    Then for some $\varsigma \in \{-1,1\}$
    \begin{align*}
        \| \hat{\varphi} - \varsigma \phis \|_{2} \leq \frac{\sqrt{2} \| \hat{T} - T^{*} \|_{2}}{|\lambda^{*}_{1} - \lambda^{*}_{2}| - |\hat{\lambda}_{1} - \lambda^{*}_{1}|}.
    \end{align*}
\end{prop}

To improve the $L^2$-norm bound of eigenvector distance to a uniform-norm bound, we state the following result.

\begin{lem}\label{lem:two_to_infty_norm}
    For any kernel $W\colon \mtci^{2} \to \RR$, its operator $\TW$, and any set $\mtcs \subset \mtci$, it holds that 
    \begin{align*}
        \sup_{\|f\|_2 = 1} \|(\TW f)|_{\mtcs}\|_{\infty} \leq \sup_{y\in\mtcs} \|W(y,\cdot)\|_2.
    \end{align*}
    If $W$ further satisfies Assumption~\ref{asmp:graphon_piecewise+positive}, then the inequality becomes an equality.
\end{lem}

\begin{proof}
    For any $f \in L^{2}(\mtci)$ with $\|f\|_{2} = 1$ and $y \in \mtcs$, it holds that $| (\TW f)(y) | \leq \|W(y, \cdot)\|_{2} \|f\|_{2} = \|W(y, \cdot)\|_{2}$, which implies 
    \begin{align*}
        \| (\TW f) |_{\mtcs} \|_{\infty} = \sup_{y \in \mtcs} | (\TW f)(y) | \leq \sup_{y \in \mtcs} \|W(y, \cdot)\|_{2}.
    \end{align*}
    Hence, $\sup_{\|f\|_2 = 1} \|(\TW f)|_{\mtcs}\|_{\infty} \leq \sup_{y\in\mtcs} \|W(y,\cdot)\|_2$.
    On the other hand, for any $y \in \mtcs$, denote $g_{y}(z) = W(y, z) / \|W(y, \cdot)\|_{2}$.
    Note that $\|W(y, \cdot)\|_{2} \not = 0$, so $g_{y}$ is well-defined, $g_{y} \in L^{2}(\mtci)$, and $\|g_{y}\|_{2} = 1$.
    Otherwise, $W(y, z) = 0$ for all $z \in \mtci$, and $W^{\circ m}(y, z) = 0$ for all $m \in \NN_{+}$, contradicting Assumption~\ref{asmp:graphon_piecewise+positive}~(ii).
    Hence,
    \begin{align*}
        |(\TW g_{y})(y)| = \|W(y, \cdot)\|_{2} \leq \| (\TW g_{y}) |_{\mtcs}\|_{\infty},
    \end{align*}
    implying $\sup_{y\in\mtcs} \|W(y,\cdot)\|_2 \leq \sup_{\|f\|_2 = 1} \|(\TW f)|_{\mtcs}\|_{\infty}$.
\end{proof}

\hspace{1em}\textbf{\emph{Proof of~(ii).}}
For simplicity, denote the graphon operator by $T^{*} \Let \TW$ and $\hat{T} \Let \hatTWN$, and drop the subscripts of $\lambda^{*}_{1}$ and $\hat{\lambda}_{1}$ (see Table~\ref{tab1}). 
First we show that $\hat{\lambda}$ is simple, and obtain a bound for $\|\phis - \hat{\varphi}\|_2$ using Proposition~\ref{prop:perturbation}, where $\phis$ and $\hat{\varphi}$ are positive. 
Then we improve the bound to $\|(\phis - \hat{\varphi})|_{\mtcd_{N}}\|_{\infty}$.

From Definition~\ref{defn:random_graph} and Assumption~\ref{asmp:graphon_piecewise+positive}~(ii), it follows that $[\hatA^{m}]_{ij} > 0$ for all $i, j \in [N]$.
Otherwise, suppose that, for some $i, j \in [N]$, in all $m$-length walks from $i$ to $j$, there exists an edge $\{k, \ell\}$ such that $\hatA_{k\ell} = 0$.
Then $W = 0$ a.e. on the corresponding partition block $\BN_{k} \times \BN_{\ell}$, implying $W^{\circ m} = 0$ a.e. on $\BN_{i} \times \BN_{j}$ and contradicting the assumption.
Hence, $\hatA$ is primitive, and both $\hatA$ and $\hatTWN$ have a unique largest eigenvalue.
Moreover, from the Weyl inequality,
\begin{align}\label{eq:lambda_bound}
    |\lambda^{*} - \hat{\lambda}| &\leq \frac{c_{W}}{\sqrt{N}}.
\end{align}
Therefore, Proposition~\ref{prop:perturbation} implies that, for $N > 4 c_{W}^{2} / (\zeta^{*})^{2}$,
\begin{align*}
    \|\phis - \hat{\varphi}\|_2 &\leq \frac{2 \sqrt{2} c_{W}}{\zeta^{*} \sqrt{N}}.
\end{align*}
To improve the $L^{2}$-norm bound to a pointwise one, note that
\begin{align*}
    &\sup_{y \in \mtcd_{N}} \|\GW(y,\cdot)\|_2 \leq \sup_{y \in \mtci} \|\GW(y,\cdot)\|_2 \leq 1,\\ 
    &\sup_{y \in \mtcd_{N}} \| \GW(y,\cdot) - \hatWN(y,\cdot)\|_2 \leq \frac{c_{W}}{\sqrt{N}}.
\end{align*}
The latter follows from a similar argument for bounding~\eqref{eq:TN_TW_diff}.

Consider decomposition
\begin{align*}
    &\phis - \hat{\varphi} = \frac{1}{\lambda^{*}} T^{*} \phis - \frac{1}{\hat{\lambda}} \hat{T} \hat{\varphi}  \\
    &= \Big( \frac{1}{\lambda^{*}} - \frac{1}{\hat{\lambda}} \Big) \lambda^{*} \phis + \frac{1}{\hat{\lambda}} T^{*} (\phis - \hat{\varphi}) + \frac{1}{\hat{\lambda}} (T^{*} - \hat{T}) \hat{\varphi} \\
    &= \Big( 1 - \frac{\lambda^{*}}{\hat{\lambda}} \Big)  \phis + \frac{1}{\hat{\lambda}} T^{*} (\phis - \hat{\varphi}) + \frac{1}{\hat{\lambda}} (T^{*} - \hat{T}) (\hat{\varphi} - \phis) \\
    &\quad\ + \frac{1}{\hat{\lambda}} (T^{*} - \hat{T}) \phis.
\end{align*}
For $N > 4 c_{W}^{2} / (\lambda^{*})^{2}$, it holds that $|\lambda^{*} - \hat{\lambda}| < \lambda^{*} / 2$. For the first term, it follows from~\eqref{eq:lambda_bound} that
\begin{align*}
    \Big\| \Big( \frac{1}{\lambda^{*}} - \frac{1}{\hat{\lambda}} \Big) \lambda^{*} \phis \Big\|_{\infty} 
    \leq \frac{|\hat{\lambda} - \lambda| \|\phis\|_{\infty} }{\lambda^{*} - |\hat{\lambda} - \lambda^{*}|} \leq \frac{2 c_{W}}{\lambda^{*} \sqrt{N}} \|\phis\|_{\infty}.
\end{align*}
As for the second term, from Lemma~\ref{lem:two_to_infty_norm},
\begin{align*}
    &\Big\| \frac{1}{\hat{\lambda}} (T^{*} (\phis - \hat{\varphi}))|_{\mtcd_{N}} \Big\|_{\infty}  \\
    &\leq \frac{1}{\lambda^{*} - |\lambda^{*} - \hat{\lambda}|} ~ \sup_{y \in \mtcd_{N}} \|\GW(y,\cdot)\|_2~ \|\phis - \hat{\varphi}\|_2 \leq \frac{4 \sqrt{2} c_{W}}{\zeta^{*} \lambda^{*} \sqrt{N}}.
\end{align*}
Similarly, we have for the last two terms
\begin{align*}
    &\Big\| \Big( \frac{1}{\hat{\lambda}} (T^{*} - \hat{T}) (\hat{\varphi} - \phis) \Big) \Big|_{\mtcd_{N}} \Big\|_{\infty} \\
    &\leq \frac{2}{\lambda^{*}} \sup_{y \in \mtcd_{N}} \| \GW(y,\cdot) - \hatWN(y,\cdot)\|_2 \|\phis - \hat{\varphi}\|_2 \leq \frac{4 \sqrt{2} c_{W}^{2}}{ \zeta^{*} \lambda^{*} N},\\
    &\Big\| \Big( \frac{1}{\hat{\lambda}} (T^{*} - \hat{T}) \phis \Big) \Big|_{\mtcd_{N}} \Big\|_{\infty} \\
    &\leq \frac{2}{\lambda^{*}} \sup_{y \in \mtcd_{N}} \| \GW(y,\cdot) - \hatWN(y,\cdot)\|_2 \|\phis\|_2 \\
    &\leq \frac{2}{\lambda^{*}} \sup_{y \in \mtcd_{N}} \| \GW(y,\cdot) - \hatWN(y,\cdot)\|_2
    \leq \frac{2 c_{W}}{\lambda^{*} \sqrt{N}}.
\end{align*}
Combining the above four bounds yields the conclusion.
\hfill\QED

\subsection{Proof of Lemma~\ref{lem:matrix_concentration}}\label{sec:proof_lem:matrix_concentration}
Recall that $A$ is a random adjacency matrix with expectation $\bar{A}$.
The inequality~\eqref{eq:eigenvalue_perturb} is implied by the following result controlling the deviation of $A$ from its expectation $\bar{A}$.
\begin{prop}\cite[Theorem 5.2]{lei2015consistency}\label{prop:matrix_concentration}
    Assume $N \max_{i,j} \{\bar{A}_{ij}\}$ $ \leq d_{0}$ for $d_{0} \geq c_{0} \log N$ with $c_{0} > 0$. 
    Then for any $r > 0$, there exists a constant $C = C(r,c_{0})$ such that $\| A - \bar{A} \|_{2} \leq C \sqrt{d_{0}}$ holds with probability at least $1 - N^{-r}$. \hfill\QED
\end{prop}

Since $\barA = \kappa_{N} (\hatA - \diag(\hatA))$ and $\|\diag(\hatA)\|_{2} \leq 1$, the Weyl inequality implies
\begin{align}\label{eq:bound_bar_lambda_prime}
    | \bar{\lambda}^{\prime}_{1} - \kappa_{N} \hat{\lambda}^{\prime}_{1} | \leq \kappa_{N}.
\end{align}
From Proposition~\ref{prop:matrix_concentration} and $N \max_{i,j} \{\bar{A}_{ij}\} \leq N \kappa_{N}$, it follows that $\| A - \bar{A} \|_{2} \leq C \sqrt{N \kappa_{N}}$ when $\kappa_{N} \geq c \log N / N$, and~\eqref{eq:eigenvalue_perturb} follows from the Weyl inequality.
Following the notational conventions in Table~\ref{tab1}, we use $\lambda^{*}_{2}$, $\hat{\lambda}_{2}$, $\bar{\lambda}^{\prime}_{2}$, $\lambda^{\prime}_{2}$ to represent the second largest eigenvalue of $\TW$, $\hatTWN$, $\barA$, and $A$.
The deviation of the spectral gap $\bar{\zeta}^{\prime}_{N} \Let \bar{\lambda}^{\prime}_{1} - \bar{\lambda}^{\prime}_{2}$ of $\bar{A}$ from that of graphon operator $\TW$ can be bounded by
\begin{align*}
    &|\bar{\zeta}^{\prime}_{N} - \kappa_{N} N \zeta^{*}| = |\bar{\lambda}^{\prime}_{1} - \bar{\lambda}^{\prime}_{2} - \kappa_{N} N (\lambda^{*}_{1}  - \lambda^{*}_{2})| \\
    &\leq \kappa_{N} (N |\hat{\lambda}_{1} - \hat{\lambda}_{2} - (\lambda^{*}_{1} - \lambda^{*}_{2})| + 2)
    \leq 4 (c_{W} \vee 1) \kappa_{N} \sqrt{N}.
\end{align*}
Hence, if $\sqrt{\kappa_{N}} (\zeta^{*} \sqrt{N} - 4 (c_{W} \vee 1)) > 2 C_{1}$ holds, then $\bar{\zeta}^{\prime}_{N} \geq \kappa_{N} N \zeta^{*} - 4 (c_{W} \vee 1) \kappa_{N} \sqrt{N} > 2 C_{1} \sqrt{\kappa_{N} N} > 0$, and $\lambda^{\prime}_{1}$ and $\bar{\lambda}^{\prime}_{1}$ are the unique largest eigenvalues of $A$ and $\barA$, respectively.
Note that $(1 / \eps_{W}) \int_{\mtci} W(y,z) dz \geq W^{\circ m}(y,z) / \eps_{W} \geq 1$, so the random graph is connected and $A$ is irreducible with high probability~\cite{devroye2014connectivity}, implying $\bfv > 0$.

To prove~(ii), we introduce the following result for random graphs implied by Theorem~2.1 and Lemma~7 of~\cite{abbe2020entrywise}.
\begin{prop}\label{prop:entrywise}
    Denote $p_{i} \Let \max_{j} \bar{A}_{ij}$ for $i \in [N]$.
    Then for any $w \in \RR^{N}$ and $c_{1} > 1 / (N p_{i})$, with probability at most $2 e^{-c_{1} N p_{i}}$, it holds that
    \[
        \Big|\sum_{j = 1}^{N} w_{j} (A_{ij} - \bar{A}_{ij})\Big| \geq \frac{(2 + c_{1}) N p_{i} \|w\|_{\infty}}{c_{2}} g_{c_{2}}\Big(\frac{\|w\|_{2}}{\sqrt{N} \|w\|_{\infty}}\Big) ,
    \]
    where $g_{c_{2}}(x) = c_{2} / (1 \vee \log(1 / x))$.
    Consider the $s$-th largest eigenvalues $\lambda^{\prime}_{s}$ and $\bar{\lambda}^{\prime}_{s}$ of $A$ and $\bar{A}$, with associated unit eigenvector $\bfv$ and $\bar{\bfv}$, respectively.
    Denote the eigen gap $\Delta^{*} \Let (\bar{\lambda}^{\prime}_{s-1} - \bar{\lambda}^{\prime}_{s}) \wedge (\bar{\lambda}^{\prime}_{s} - \bar{\lambda}^{\prime}_{s+1}) \wedge |\bar{\lambda}^{\prime}_{s}|$, and $\chi \Let |\bar{\lambda}^{\prime}_{s}| / \Delta^{*}$.
    Suppose that there exists $\eta$ such that $\|\bar{A}\|_{2 \to \infty} \leq \eta \Delta^{*}$, $32 \chi \max\{\eta, g_{c_{2}}(\eta)\} \leq 1$, and $\PP\{\|A - \bar{A}\|_{2} \leq \eta \Delta^{*}\} \geq 1 - \delta_{1}$ for some $\delta_{1}$.
    In addition, $(2 + c_{1}) N p_{i} / c_{2} \leq \Delta^{*}$.
    Then with probability at least $1 - \delta_{1} - 2 N e^{-c_{1} N p_{i}}$, for some $\varsigma \in \{-1,1\}$,
    \begin{multline*}
        \|\varsigma \bfv - A \bar{\bfv} / \bar{\lambda}^{\prime}_{s}\|_{\infty} \leq \chi (\chi + g_{c_{2}}(1)) (\eta + g_{c_{2}}(\eta)) \|\bar{\bfv}\|_{\infty}\\ + \eta \|\bar{A}\|_{2 \to \infty} / \Delta^{*}. \tag*{\QED}
    \end{multline*}
\end{prop}

First, from the definition of our random graphs, $p_{i} = \kappa_{N}$ for all $i$, and we can set large enough $c_{1} > 1 / (\kappa_{N} N)$.
We consider only the largest eigenvalues $\lambda^{\prime}_{1}$ and $\bar{\lambda}^{\prime}_{1}$, so $\Delta^{*} = \bar{\lambda}^{\prime}_{1} \wedge \bar{\zeta}^{\prime}_{N}$, and $\chi = \bar{\lambda}^{\prime}_{1} / \Delta^{*}$.
Then set $c_{2} = 2 (2 + c_{1}) / (\lambda^{*}_{1} \wedge \zeta^{*})$, and from the proof of~(i), $(2 + c_{1}) N p_{i} / c_{2} = \kappa_{N} N (\lambda^{*}_{1} \wedge \zeta^{*}) / 2 \leq \Delta^{*}$, if $\sqrt{\kappa_{N}} (\zeta^{*} \sqrt{N} - 4 (c_{W} \vee 1)) > 2 C_{1}$ holds.
Note that 
\begin{align*}
    \|\bar{A}\|_{2 \to \infty} / \Delta^{*} \leq \frac{2 \kappa_{N} \sqrt{N}}{\kappa_{N} N (\lambda^{*}_{1} \wedge \zeta^{*})} \leq \frac{2 C_{1}}{\sqrt{\kappa_{N} N} (\lambda^{*}_{1} \wedge \zeta^{*})} \teL \eta,
\end{align*}
where $C_{1}$ is given in~(i), and with probability at least $1 - \delta_{1}$ with $\delta_{1} = N^{-r_{1}}$, $\|A - \bar{A}\|_{2} \leq C_{1} \sqrt{\kappa_{N} N} \leq \eta \Delta^{*}$.
In addition, we know $\chi \leq 2 (\lambda^{*}_{1} + o(1)) / (\lambda^{*}_{1} \wedge \zeta^{*})$, so for large enough $N$, $32 \chi \max\{\eta, g_{c_{2}}(\eta)\} \leq 1$ holds.
Therefore, 
\begin{align*}
    \Big\|\bfv - \frac{A \bar{\bfv}}{\bar{\lambda}^{\prime}_{1}} \Big\|_{\infty} &\leq C_{2} \Big( (g_{c_2}(\eta) \|\bar{\bfv}\|_{\infty}) \vee \Big(\frac{\eta}{\sqrt{N}}\Big)\Big) \\
    &= O \Big( \frac{\|\bar{\bfv}\|_{\infty}}{\log (\kappa_{N} N)} \vee \frac{1}{\sqrt{\kappa_{N}} N} \Big)
\end{align*}
holds with probability $1 - N^{-r_{1}} - 2 N e^{-c_{1} N p_{i}} = 1 - O(N^{-r_{2}})$.
From $\bar{\lambda}^{\prime}_{1} \bar{\bfv} = \barA \bar{\bfv}$ it follows that $\bar{\lambda}^{\prime}_{1} |\bar{\bfv}_{i}| = |\sum_{j} \barA_{ij} \bar{\bfv}_{j}| \leq (\sum_{j} \barA_{ij}^{2})^{1/2}$ $\|\bar{\bfv}\|_{2} \leq \kappa_{N} \sqrt{N}$.
Hence, $\|\bar{\bfv}\|_{\infty} = O(1/\sqrt{N})$, and the conclusion follows.
\hfill\QED

\subsection{Proof of Theorem~\ref{thm:approximation}}
\label{sec:proof_thm:approximation}

The Jacobian of the finite-dimensional system~\eqref{eq:opinion_compact} at the origin is $(u \alpha - \bar d) I + u \gamma A / (N \kappa_N)$.
By Lemmas~\ref{lem:TNapproximation} and~\ref{lem:matrix_concentration}, for sufficiently large $N$, the matrix $A$ has a unique largest eigenvalue $\lambda^{\prime}_{1}$ with a corresponding positive eigenvector $\bfv$, where we follow the notation given in Table~\ref{tab1}.
Consequently, the finite-dimensional system undergoes a pitchfork bifurcation at $u_{N} = \bar d / (\alpha + \gamma \lambda^{\prime}_{1} / (N \kappa_N))$.

We first establish the bound~\eqref{eq:bound_u}. 
By Lemma~\ref{lem:matrix_concentration}~(i), $|\lambda^{\prime}_{1} - \bar{\lambda}^{\prime}_{1}| = O(\sqrt{\kappa_N N})$ with high probability. 
Lemma~\ref{lem:TNapproximation}~(ii) and~\eqref{eq:bound_bar_lambda_prime} yield
\begin{align*}
    \Big | \frac{\lambda^{\prime}_{1}}{\kappa_{N} N} - \lambda^{*}_{1} \Big |
    & \leq \frac{|\lambda^{\prime}_{1} - \bar{\lambda}^{\prime}_{1}| + |\bar{\lambda}^{\prime}_{1} - \kappa_{N} \hat{\lambda}^{\prime}_{1}|}{\kappa_{N} N} + |\hat{\lambda}_{1} - \lambda^{*}_{1}|\\
    &=O ((\kappa_{N} N)^{-1/2}).
\end{align*}
Note that $u^{*} = \bar{d} / (\alpha + \gamma \lambda^{*})$, so
\begin{align*}
    |u_{N} - u^{*}| &= \frac{\bar{d} \gamma |\lambda^{\prime}_{1} / (\kappa_{N} N) - \lambda^{*}_{1}|}{(\alpha + \gamma \lambda^{\prime}_{1} / (\kappa_{N} N)) (\alpha + \gamma \lambda^{*}_{1})} \\
    &= O \Big( \frac{1}{\sqrt{\kappa_{N} N}} \Big) \frac{\gamma (u^{*})^{2}}{\bar{d}}.
\end{align*}

Next, we prove~\eqref{eq:finite_equi_approx}. 
Decompose the error as
\begin{multline*}
    \Big \| \bfv - \frac{A \bfv^{\varphi}}{\lambda^{*}_{1} \kappa_{N}} \Big\|_{\infty}
    \leq \Big \| \bfv - \frac{A \bar{\bfv}}{\bar{\lambda}^{\prime}_{1}} \Big\|_{\infty} 
    + \Big \| A \Big( \frac{\bar{\bfv}}{\bar{\lambda}^{\prime}_{1}} - \frac{\hat{\bfv}}{\hat{\lambda}^{\prime}_{1} \kappa_{N}} \Big) \Big\|_{\infty} \\
    + \frac{1}{\kappa_{N}} \Big \| A \Big (\frac{\hat{\bfv}}{\hat{\lambda}^{\prime}_{1}} - \frac{\bfv^{\varphi}}{\lambda^{*}_{1} \sqrt{N}} \Big) \Big \|_{\infty} \teL I_{1} + I_{2} + I_{3}.
\end{multline*}
The first term is directly bounded by~\eqref{eq:bound_eigenvector_finite}. 
To bound $I_{2}$, recall~\eqref{eq:bound_bar_lambda_prime} and note that the Davis--Kahan theorem implies
\begin{align*}
    \|\bar{\bfv} - \hat{\bfv}\|_{2} = O(N^{-1}),
\end{align*}
where we used that the spectral gap of $\kappa_{N} \hatA$ is of order $\kappa_{N} N$. 
Notice $\bar{\lambda}^{\prime}_{1}$ and $\hat{\lambda}^{\prime}_{1}$ are of order $\kappa_{N} N$ and $N$, respectively, so
\begin{align*}
    \Big \| \frac{\bar{\bfv}}{\bar{\lambda}^{\prime}_{1}} - \frac{\hat{\bfv}}{ \hat{\lambda}^{\prime}_{1} \kappa_{N} } \Big\|_{2}
    &\leq \frac{\| \bar{\bfv} - \hat{\bfv} \|_{2}}{\bar{\lambda}^{\prime}_{1}} + \Big |\frac{1}{\bar{\lambda}^{\prime}_{1}} - \frac{1}{\hat{\lambda}^{\prime}_{1} \kappa_{N}} \Big| \\
    &= O(\kappa_{N}^{-1} N^{-2}).
\end{align*}
It follows from $\|A\|_2 = O(\kappa_{N} N)$ with high probability that
\begin{align*}
    I_{2} \leq \Big \| A \Big( \frac{\bar{\bfv}}{\bar{\lambda}^{\prime}_{1}} - \frac{\hat{\bfv}}{\hat{\lambda}^{\prime}_{1} \kappa_{N}} \Big) \Big\|_{2} = O(N^{-1}).
\end{align*}

Now we bound $I_3$. 
From the definition of $\bfv^{\varphi}$, we have that
\begin{align*}
    |\hat{v}_{i} - \sqrt{N} v^{\varphi}_{i}| &= \sqrt{N} \Big| \Big( \int_{\BN_{i}} \hatphi_{N}(y) dy - \int_{\BN_{i}} \phis(y) dy \Big) \Big | \\ 
    &\leq \sqrt{N} \int_{\BN_{i}} |\hatphi_{N}(y) - \phis(y)| dy  \\
    &\leq \sqrt{N} \frac{1}{N} O\Big(\frac{1}{\sqrt{N}} \Big) = O( N^{-1} ),
\end{align*}
for $i \in \mtcj_{N}$, where $\mtcj_{N}$ is given in~\eqref{eq:mtcd} and the last inequality follows from Lemma~\ref{lem:TNapproximation}~(ii).
Note that $\|\hatphi\|_{\infty}$ is uniformly bounded from the eigenfunction equation $\hatphi_{N} = \hatTWN \hatphi_{N} / \hat{\lambda}_{1}$, $\|\hatphi_{N}\|_{2} = 1$, and $\sup_{y,z\in\mtci} |\hatWN(y, z)| \leq 1$.
Hence, $\|\hatphi_{N} - \phis\|_{\infty}$ is uniformly bounded, as $\|\phis\|_{\infty} < \infty$.
As a result, $|\hat{v}_{i} - \sqrt{N} v^{\varphi}_{i}| = O(N^{-1/2})$ for $i \notin \mtcj_{N}$.
Therefore,
\begin{align*}
    \eta_{i} &\Let \Big| \frac{\hat{v}_{i}}{\hat{\lambda}^{\prime}_{1}} - \frac{v^{\varphi}_{i}}{\lambda^{*}_{1} \sqrt{N}} \Big|
    \leq \frac{|\hat{v}_{i} - \sqrt{N} v^{\varphi}_{i}|}{\lambda^{*}_{1} N} + |\hat{v}_{i}| \Big| \frac{1}{\hat{\lambda}_{1} N} - \frac{1}{\lambda^{*}_{1} N} \Big| \\
    &=
    \begin{cases}
        O (N^{-2}), & j \in \mtcj_{N},\\
        O (N^{-3/2}), & j\notin \mtcj_{N}.
    \end{cases}
\end{align*}

Let $d_{\max} \Let \max_{i} \sum_{j=1}^{N} A_{ij}$ be the maximum degree of the random graph. 
Since $\barA_{ij} \leq \kappa_{N}$ and $\kappa_{N} N > c \log N$ with $c > 4$, the Chernoff inequality~\cite[Theorem 2.21]{van2017random} implies $d_{\max} \leq 2 \kappa_{N} N$ with probability at least $1 - N^{-1/3}$. 
Thus, for every $i\in[N]$,
\begin{align*}
    &\frac{1}{\kappa_{N}} \Big|\sum_{j \in [N]} A_{ij} \Big( \frac{\hat{v}_{i}}{\hat{\lambda}^{\prime}_{1}} - \frac{v^{\varphi}_{i}}{\lambda^{*}_{1} \sqrt{N}} \Big) \Big| \\
    &\leq \sum_{j\in \mtcj_{N}} A_{ij} |\eta_{j}| + \sum_{j \notin \mtcj_{N}} A_{ij} |\eta_{j}|\\
    &\leq \frac{1}{\kappa_{N}} (d_{\max} O(N^{-2}) + k_{W} O(N^{-3/2}) ) \\
    &= O\Big(\frac{1}{N} + \frac{1}{\kappa_{N} N^{3/2}} \Big) .
\end{align*}
The conclusion follows from $I_{3} = o ( 1 / (\sqrt{N} \log(\kappa_{N} N)))$.
\hfill\QED


\section*{References}
\vspace{-1.5em}
\bibliographystyle{ieeetr}
\bibliography{bibliography}

@article{abbe2020entrywise,
  title={Entrywise eigenvector analysis of random matrices with low expected rank},
  author={Abbe, Emmanuel and Fan, Jianqing and Wang, Kaizheng and Zhong, Yiqiao},
  journal={Annals of Statistics},
  volume={48},
  number={3},
  pages={1452},
  year={2020}
}

@inproceedings{adamic2005political,
  title={The political blogosphere and the 2004 {US} election: {D}ivided they blog},
  author={Adamic, Lada A and Glance, Natalie},
  booktitle={Proceedings of the 3rd International Workshop on Link Discovery},
  pages={36--43},
  year={2005}
}

@article{avella2018centrality,
  title={Centrality measures for graphons: Accounting for uncertainty in networks},
  author={Avella-Medina, Marco and Parise, Francesca and Schaub, Michael T. and Segarra, Santiago},
  journal={IEEE Transactions on Network Science and Engineering},
  volume={7},
  number={1},
  pages={520--537},
  year={2018}
}

@article{barabasi1999emergence,
  title={Emergence of scaling in random networks},
  author={Barab{\'a}si, Albert-L{\'a}szl{\'o} and Albert, R{\'e}ka},
  journal={Science},
  volume={286},
  number={5439},
  pages={509--512},
  year={1999}
}

@article{baumann2020modeling,
  title={Modeling echo chambers and polarization dynamics in social networks},
  author={Baumann, Fabian and Lorenz-Spreen, Philipp and Sokolov, Igor M and Starnini, Michele},
  journal={Physical Review Letters},
  volume={124},
  number={4},
  pages={048301},
  year={2020},
  publisher={APS}
}

@article{bayraktar2022stationarity,
  title={Stationarity and uniform in time convergence for the graphon particle system},
  author={Bayraktar, Erhan and Wu, Ruoyu},
  journal={Stochastic Processes and their Applications},
  volume={150},
  pages={532--568},
  year={2022}
}

@article{bayraktar2023graphon,
  title = {Graphon particle system: {U}niform-in-time concentration bounds},
  shorttitle = {Graphon particle system},
  author = {Bayraktar, Erhan and Wu, Ruoyu},
  year = 2023,
  journal = {Stochastic Processes and their Applications},
  volume = {156},
  pages = {196--225}
}

@article{belabbas2023geometric,
  title = {Geometric {{Characterization}} of the {{H}} -Property for {{Step-graphons}}},
  author = {Belabbas, Mohamed-Ali and Chen, Xudong},
  year = 2023,
  journal = {IEEE Transactions on Automatic Control},
  volume = {69},
  number = {6},
  pages = {3849--3864}
}

@inproceedings{bizyaeva2021patterns,
  title={Patterns of nonlinear opinion formation on networks},
  author={Bizyaeva, Anastasia and Matthews, Ayanna and Franci, Alessio and Leonard, Naomi Ehrich},
  booktitle={American Control Conference},
  pages={2739--2744},
  year={2021}
}

@article{bizyaeva2022nonlinear,
  title={Nonlinear opinion dynamics with tunable sensitivity},
  author={Bizyaeva, Anastasia and Franci, Alessio and Leonard, Naomi Ehrich},
  journal={IEEE Transactions on Automatic Control},
  volume={68},
  number={3},
  pages={1415--1430},
  year={2022},
  publisher={IEEE}
}

@article{bizyaeva2025multi,
  title={Multi-topic belief formation through bifurcations over signed social networks},
  author={Bizyaeva, Anastasia and Franci, Alessio and Leonard, Naomi E},
  journal={IEEE Transactions on Automatic Control},
  year={2025},
  publisher={IEEE}
}

@article{bogacz2007extending,
  title={Extending a biologically inspired model of choice: Multi-alternatives, nonlinearity and value-based multidimensional choice},
  author={Bogacz, Rafal and Usher, Marius and Zhang, Jiaxiang and McClelland, James L},
  journal={Philosophical Transactions of the Royal Society B: Biological Sciences},
  volume={362},
  number={1485},
  pages={1655--1670},
  year={2007}
}

@article{bonnet2022consensus,
  title={Consensus formation in first-order graphon models with time-varying topologies},
  author={Bonnet, Beno{\^\i}t and Duteil, Nastassia Pouradier and Sigalotti, Mario},
  journal={Mathematical Models and Methods in Applied Sciences},
  volume={32},
  number={11},
  pages={2121--2188},
  year={2022},
  publisher={World Scientific}
}

@article{borgs2008convergent,
  title = {Convergent Sequences of Dense Graphs {{I}}: {{Subgraph}} Frequencies, Metric Properties and Testing},
  shorttitle = {Convergent Sequences of Dense Graphs {{I}}},
  author = {Borgs, Christian and Chayes, Jennifer T. and Lov{\'a}sz, L{\'a}szl{\'o} and S{\'o}s, Vera T. and Vesztergombi, Katalin},
  year = 2008,
  journal = {Advances in Mathematics},
  volume = {219},
  number = {6},
  pages = {1801--1851}
}

@article{borgs2017convergent,
  title = {Convergent Sequences of Sparse Graphs: {{A}} Large Deviations Approach},
  shorttitle = {Convergent Sequences of Sparse Graphs},
  author = {Borgs, Christian and Chayes, Jennifer and Gamarnik, David},
  year = 2017,
  journal = {Random Structures \& Algorithms},
  volume = {51},
  number = {1},
  pages = {52--89}
}

@article{borgs2019theory,
  title = {An {{$L$}}\textasciicircum\textbraceleft{$p$}\textbraceright{} Theory of Sparse Graph Convergence {{I}}: {{Limits}}, Sparse Random Graph Models, and Power Law Distributions},
  shorttitle = {An {{$L$}}\textasciicircum\textbraceleft{$p$}\textbraceright{} Theory of Sparse Graph Convergence {{I}}},
  author = {Borgs, Christian and Chayes, Jennifer and Cohn, Henry and Zhao, Yufei},
  year = 2019,
  journal = {Transactions of the American Mathematical Society},
  volume = {372},
  number = {5},
  pages = {3019--3062}
}

@article{bramburger2023pattern,
  title={Pattern formation in random networks using graphons},
  author={Bramburger, Jason and Holzer, Matt},
  journal={SIAM Journal on Mathematical Analysis},
  volume={55},
  number={3},
  pages={2150--2185},
  year={2023},
  publisher={SIAM}
}

@article{bressloff2012spatiotemporal,
  title = {Spatiotemporal dynamics of continuum neural fields},
  author = {Bressloff, Paul C.},
  year = 2012,
  journal = {Journal of Physics A: Mathematical and Theoretical},
  volume = {45},
  number = {3},
  pages = {033001}
}

@article{caines2021graphon,
  title = {Graphon Mean Field Games and Their Equations},
  author = {Caines, Peter E. and Huang, Minyi},
  year = 2021,
  journal = {SIAM Journal on Control and Optimization},
  volume = {59},
  number = {6},
  pages = {4373--4399}
}

@article{chiba2019mean,
  title = {The mean field analysis of the {K}uramoto model on graphs {II}. {A}symptotic stability of the incoherent state, center manifold reduction, and bifurcations},
  author = {Chiba, Hayato and Medvedev, Georgi S.},
  year = 2019,
  journal = {Discrete and Continuous Dynamical Systems},
  volume = {39},
  number = {7},
  pages = {3897--3921}
}

@article{cinelli2021echo,
  title={The echo chamber effect on social media},
  author={Cinelli, Matteo and De Francisci Morales, Gianmarco and Galeazzi, Alessandro and Quattrociocchi, Walter and Starnini, Michele},
  journal={Proceedings of the National Academy of Sciences},
  volume={118},
  number={9},
  pages={e2023301118},
  year={2021}
}

@article{colao2016existence,
  title = {Existence of Solutions for a Second-Order Differential Equation with Non-Instantaneous Impulses and Delay},
  author = {Colao, Vittorio and Muglia, Luigi and Xu, Hong-Kun},
  year = 2016,
  journal = {Annali di Matematica},
  volume = {195},
  number = {3},
  pages = {697--716}
}

@book{conway1994course,
  title={A Course in Functional Analysis},
  author={Conway, John B},
  year={1994},
  publisher={Springer Science \& Business Media}
}

@article{degroot1974reaching,
  title={Reaching a consensus},
  author={DeGroot, Morris H},
  journal={Journal of the American Statistical Association},
  volume={69},
  number={345},
  pages={118--121},
  year={1974},
  publisher={Taylor \& Francis}
}

@book{deimling1985nonlinear,
  title={Nonlinear Functional Analysis},
  author={Deimling, K},
  year={1985},
  publisher={Springer-Verlag}
}

@article{delmas2024individual,
  title = {Individual based {SIS} models on (not so) dense large random networks},
  author = {Delmas, Jean-Fran{\c c}ois and Frasca, Paolo and Garin, Federica and Tran, Viet Chi and Velleret, Aur{\'e}lien and Zitt, Pierre-Andr{\'e}},
  year = 2024,
  journal = {Latin American Journal of Probability and Mathematical Statistics},
  volume = {21},
  number = {2},
  pages = {1375},
  doi = {10.30757/ALEA.v21-52}
}

@article{devroye2014connectivity,
  author = {Devroye, Luc and Fraiman, Nicolas},
  title = {Connectivity of inhomogeneous random graphs},
  journal = {Random Structures \& Algorithms},
  volume = {45},
  number = {3},
  pages = {408-420},
  year = {2014}
}

@article{effrosynidis2022climate,
  title={The climate change {T}witter dataset},
  author={Effrosynidis, Dimitrios and Karasakalidis, Alexandros I and Sylaios, Georgios and Arampatzis, Avi},
  journal={Expert Systems with Applications},
  volume={204},
  pages={117541},
  year={2022}
}

@article{eldar2013effects,
  title={The effects of neural gain on attention and learning},
  author={Eldar, Eran and Cohen, Jonathan D and Niv, Yael},
  journal={Nature Neuroscience},
  volume={16},
  number={8},
  pages={1146--1153},
  year={2013}
}

@article{fontan2021signed,
  title={A signed network perspective on the government formation process in parliamentary democracies},
  author={Fontan, Angela and Altafini, Claudio},
  journal={Scientific Reports},
  volume={11},
  number={1},
  pages={5134},
  year={2021},
  publisher={Nature Publishing Group UK London}
}

@article{fontan2017multiequilibria,
  title={Multiequilibria analysis for a class of collective decision-making networked systems},
  author={Fontan, Angela and Altafini, Claudio},
  journal={IEEE Transactions on Control of Network Systems},
  volume={5},
  number={4},
  pages={1931--1940},
  year={2017},
  publisher={IEEE}
}

@article{friedkin1990social,
  title={Social influence and opinions},
  author={Friedkin, Noah E and Johnsen, Eugene C},
  journal={Journal of Mathematical Sociology},
  volume={15},
  number={3-4},
  pages={193--206},
  year={1990},
  publisher={Taylor \& Francis}
}

@inproceedings{garimella2018political,
  title={Political discourse on social media: {E}cho chambers, gatekeepers, and the price of bipartisanship},
  author={Garimella, Kiran and De Francisci Morales, Gianmarco and Gionis, Aristides and Mathioudakis, Michael},
  booktitle={Proceedings of the 2018 World Wide Web Conference},
  pages={913--922},
  year={2018}
}

@inproceedings{garin2026some,
  title={Some properties and characterizations of connected graphons},
  author={Garin, Federica},
  booktitle={European Control Conference},
  pages={2825--2830},
  year={2026}
}

@article{gkogkas2022continuum,
  title = {Continuum Limits for Adaptive Network Dynamics},
  author = {Gkogkas, Marios Antonios and Kuehn, Christian and Xu, Chuang},
  year = 2022,
  journal = {Communications in Mathematical Sciences},
  volume = {21},
  number = {1},
  pages = {83--106}
}

@book{golubitsky1985singularities,
  title={Singularities and Groups in Bifurcation Theory: Volume {I}},
  author={Golubitsky, Martin and Schaeffer, David G and Stewart, Ian},
  year={1985},
  publisher={Springer}
}

@article{gray2018multiagent,
  title={Multiagent decision-making dynamics inspired by honeybees},
  author={Gray, Rebecca and Franci, Alessio and Srivastava, Vaibhav and Leonard, Naomi Ehrich},
  journal={IEEE Transactions on Control of Network Systems},
  volume={5},
  number={2},
  pages={793--806},
  year={2018},
  publisher={IEEE}
}

@article{hegselmann2002opinion,
  title={Opinion dynamics and bounded confidence models, analysis, and simulation},
  author={Hegselmann, Rainer and Krause, Ulrich},
  journal={Journal of Artificial Societies and Social Simulation},
  volume={5},
  number={3},
  year={2002}
}

@article{holland1983stochastic,
  title={Stochastic blockmodels: {F}irst steps},
  author={Holland, Paul W and Laskey, Kathryn Blackmond and Leinhardt, Samuel},
  journal={Social Networks},
  volume={5},
  number={2},
  pages={109--137},
  year={1983}
}

@article{karrer2011stochastic,
  title={Stochastic blockmodels and community structure in networks},
  author={Karrer, Brian and Newman, Mark EJ},
  journal={Physical Review E},
  volume={83},
  number={1},
  pages={016107},
  year={2011}
}

@inproceedings{khetan2024cheeger,
  title = {Cheeger Inequalities for Graph Limits},
  booktitle = {Annales de l'{{Institut Fourier}}},
  author = {Khetan, Abhishek and Mj, Mahan},
  year = 2024,
  volume = {74},
  pages = {257--305}
}

@article{kohler2025exploiting,
  title={Exploiting Graph Convergence for Accelerated Optimization in Optimal Control of Large-Scale Networks},
  author={K{\"o}hler, Martin T and Makarow, Artemi and Kirches, Christian},
  journal={IEEE Control Systems Letters},
  volume={9},
  pages={2747--2752},
  year={2025},
  publisher={IEEE}
}

@article{lei2015consistency,
  title={CONSISTENCY OF SPECTRAL CLUSTERING IN STOCHASTIC BLOCK MODELS},
  author={Lei, Jing and Rinaldo, Alessandro},
  journal={The Annals of Statistics},
  pages={215--237},
  year={2015},
  publisher={JSTOR}
}

@article{leonard2021nonlinear,
  title={The nonlinear feedback dynamics of asymmetric political polarization},
  author={Leonard, Naomi Ehrich and Lipsitz, Keena and Bizyaeva, Anastasia and Franci, Alessio and Lelkes, Yphtach},
  journal={Proceedings of the National Academy of Sciences},
  volume={118},
  number={50},
  pages={e2102149118},
  year={2021}
}

@article{lovasz2006limits,
  title = {Limits of Dense Graph Sequences},
  author = {Lov{\'a}sz, L{\'a}szl{\'o} and Szegedy, Bal{\'a}zs},
  year = 2006,
  journal = {Journal of Combinatorial Theory, Series B},
  volume = {96},
  number = {6},
  pages = {933--957}
}

@book{lovasz2012large,
  title={Large Networks and Graph Limits},
  author={Lov{\'a}sz, L{\'a}szl{\'o}},
  year={2012},
  publisher={American Mathematical Society}
}

@article{macy2019opinion,
  title={Opinion cascades and the unpredictability of partisan polarization},
  author={Macy, Michael and Deri, Sebastian and Ruch, Alexander and Tong, Natalie},
  journal={Science Advances},
  volume={5},
  number={8},
  pages={eaax0754},
  year={2019}
}

@article{medvedev2014nonlinear,
  title={The nonlinear heat equation on {W}-random graphs},
  author={Medvedev, Georgi S},
  journal={Archive for Rational Mechanics and Analysis},
  volume={212},
  number={3},
  pages={781--803},
  year={2014}
}

@article{medvedev2014nonlineara,
  title = {The Nonlinear Heat Equation on Dense Graphs and Graph Limits},
  author = {Medvedev, Georgi S.},
  year = 2014,
  journal = {SIAM Journal on Mathematical Analysis},
  volume = {46},
  number = {4},
  pages = {2743--2766},
  doi = {10.1137/130943741}
}

@article{medvedev2019continuum,
  title = {The Continuum Limit of the {{Kuramoto}} Model on Sparse Random Graphs},
  author = {Medvedev, Georgi S.},
  year = 2019,
  journal = {Communications in Mathematical Sciences},
  volume = {17},
  number = {4}
}

@article{nagpal2024synchronization,
  title={Synchronization in random networks of identical phase oscillators: A graphon approach},
  author={Nagpal, Shriya V and Nair, Gokul G and Strogatz, Steven H and Parise, Francesca},
  journal={arXiv preprint arXiv:2403.13998},
  year={2024}
}

@article{petit2021random,
  title = {Random Walks on Dense Graphs and Graphons},
  author = {Petit, Julien and Lambiotte, Renaud and Carletti, Timoteo},
  year = 2021,
  journal = {SIAM Journal on Applied Mathematics},
  volume = {81},
  number = {6},
  pages = {2323--2345},
  doi = {10.1137/20M1339246}
}

@inproceedings{prisant2025asymptotic,
  title={The asymptotic behavior of the {A}ltafini model on signed graphons},
  author={Prisant, Raoul and Garin, Federica and Frasca, Paolo},
  booktitle={European Control Conference},
  pages={540--545},
  year={2025}
}

@article{prisant2025opiniona,
  title = {Opinion Dynamics on Signed Graphs and Graphons},
  author = {Prisant, Raoul and Garin, Federica and Frasca, Paolo},
  year = 2025,
  journal = {IEEE Transactions on Control of Network Systems},
  volume={13},
  number={1},
  pages={91--103}
}

@article{proskurnikov2017tutorial,
  title={A tutorial on modeling and analysis of dynamic social networks. {P}art {I}},
  author={Proskurnikov, Anton V and Tempo, Roberto},
  journal={Annual Reviews in Control},
  volume={43},
  pages={65--79},
  year={2017},
  publisher={Elsevier}
}

@article{qiao2025consensus,
  title = {Consensus and bipartite consensus in graphon models for opinion dynamics on the sphere},
  author = {Qiao, Zhengyang and Liu, Yicheng and Wang, Xiao},
  year = 2025,
  journal = {Physica D: Nonlinear Phenomena},
  volume = {472},
  pages = {134503}
}

@article{shi2019dynamics,
  title={Dynamics over signed networks},
  author={Shi, Guodong and Altafini, Claudio and Baras, John S},
  journal={SIAM Review},
  volume={61},
  number={2},
  pages={229--257},
  year={2019}
}

@article{starnini2026opinion,
  title = {Opinion Dynamics: {{Statistical}} Physics and Beyond},
  author = {Starnini, Michele and Baumann, Fabian and Galla, Tobias and Garcia, David and I{\~n}iguez, Gerardo and Karsai, M{\'a}rton and Lorenz, Jan and {Sznajd-Weron}, Katarzyna},
  volume={98},
  number={3},
  pages={035004},
  year={2026},
  journal = {Reviews of Modern Physics}
}

@book{van2017random,
  title={Random Graphs and Complex Networks},
  author={Van Der Hofstad, Remco},
  volume={1},
  year={2017},
  publisher={Cambridge University Press}
}

@phdthesis{veltz2020bifurcationkit,
  title={BifurcationKit. jl},
  author={Veltz, Romain},
  year={2020},
  school={Inria Sophia-Antipolis}
}

@article{vizuete2021laplacian,
  title = {The {{Laplacian}} Spectrum of Large Graphs Sampled from Graphons},
  author = {Vizuete, Renato and Garin, Federica and Frasca, Paolo},
  year = 2021,
  journal = {IEEE Transactions on Network Science and Engineering},
  volume = {8},
  number = {2},
  pages = {1711--1721}
}

@inproceedings{wang2024final,
  title={On final opinions of the {F}riedkin-{J}ohnsen model over random graphs with partially stubborn community},
  author={Wang, Lingfei and Xing, Yu and Johansson, Karl H},
  booktitle={IEEE Conference on Decision and Control},
  pages={4562--4567},
  year={2024}
}

@article{wiley2006size,
  title = {The size of the sync basin},
  author = {Wiley, Daniel A. and Strogatz, Steven H. and Girvan, Michelle},
  year = 2006,
  journal = {Chaos: An Interdisciplinary Journal of Nonlinear Science},
  volume = {16},
  number = {1}
}

@article{xing2024concentration,
  title={Concentration in gossip opinion dynamics over random graphs},
  author={Xing, Yu and Johansson, Karl H},
  journal={SIAM Journal on Control and Optimization},
  volume={62},
  number={3},
  pages={1521--1545},
  year={2024}
}

@INPROCEEDINGS{xing2024learning,
  author={Xing, Yu and Bizyaeva, Anastasia and Johansson, Karl H.},
  booktitle={IEEE Conference on Decision and Control}, 
  title={Learning Communities from Equilibria of Nonlinear Opinion Dynamics}, 
  year={2024},
  pages={2325-2330}}

@article{xing2024transient,
  title={Transient behavior of gossip opinion dynamics with community structure},
  author={Xing, Yu and Johansson, Karl H},
  journal={Automatica},
  volume={164},
  pages={111627},
  year={2024},
  publisher={Elsevier}
}

@article{xing2026behavior,
  title={Behavior of nonlinear opinion dynamics over large networks},
  author={Xing, Yu and Bizyaeva, Anastasia and Johansson, Karl H},
  journal={accepted by the IEEE Conference on Decision and Control},
  year={2026}
}

@article{zha2020opinion,
  title={Opinion dynamics in finance and business: A literature review and research opportunities},
  author={Zha, Quanbo and Kou, Gang and Zhang, Hengjie and Liang, Haiming and Chen, Xia and Li, Cong-Cong and Dong, Yucheng},
  journal={Financial Innovation},
  volume={6},
  number={1},
  pages={1--22},
  year={2020},
  publisher={Springer}
}

\end{document}